\documentclass{amsart}
\usepackage{geometry}
\usepackage{fullpage,graphicx,mathpazo}
\usepackage{amsthm,amsmath,mathrsfs,amssymb}
\usepackage[title]{appendix}
\usepackage{indentfirst}
\numberwithin{equation}{section}
\newcommand{\ii}{\mathrm{i}}
\newcommand{\ee}{\mathrm{e}}
\newcommand{\dd}{\mathrm{d}}
\newcommand{\R}{\mathbb{R}}
\newcommand{\C}{\mathbb{C}}
\newcommand{\Z}{\mathbb{Z}}
\newtheorem{theorem}{Theorem}
\newtheorem{corollary}{Corollary}
\newtheorem{lemma}{Lemma}
\newtheorem{prop}{Proposition}
\newtheorem{definition}{Definition}

\newtheorem*{DT}{Darboux transformation}
\usepackage{titlesec}
\titleformat{\section}{\centering\LARGE\bfseries}{\thesection}{1em}{}
\titleformat{\subsection}{\Large\bfseries}{\thesubsection}{1em}{}
\numberwithin{figure}{section}
\usepackage[english]{babel}
\usepackage{cite}
\usepackage{fontenc}
\usepackage[noblocks]{authblk}

\newcommand{\affiliation}[2][]{\affil[#1]{#2}}
\usepackage{subfigure}
\usepackage{caption}
\usepackage[hidelinks,linktoc=section,pdfpagelabels,bookmarksnumbered,bookmarksopen]{hyperref}
\makeatletter
\renewcommand{\authors}{\@author}
\renewcommand{\@settitle}{\begin{center}\normalfont\Large\bfseries
		\@title
		\end{center}\vspace{\baselineskip}}
\renewcommand{\@setauthors}{\begin{center}\normalfont\normalsize
		\authors\par
		
	\end{center}}
\makeatother
\allowdisplaybreaks
\usepackage{xcolor}
\usepackage{overpic}
\begin{document}
	\title{W-shaped and periodic Hirota waves: spectral versus orbital stability}
	
	\author[1]{Liming Ling}
	\email{linglm@scut.edu.cn}
	\author[2]{Q. P. Liu}
	\email{qpl@cumtb.edu.cn}
	\author[3]{Zhong Wang}
	\email{wangzh79@fosu.edu.cn}
	\author[2,*]{Shengxiong Yang}
	\email{Yashexiong99@163.com}
	\affiliation[1]{School of Mathematics, South China University of Technology, Guangzhou 510641, China}
	\affiliation[2]{Department of Mathematics, China University of Mining and Technology, Beijing 100083, China}
	\affiliation[3]{School of Mathematics, Foshan University, Foshan 528000, China}
	\renewcommand{\shortauthors}{Liming Ling, Q. P. Liu, Zhong Wang, and Shengxiong Yang}
	\thanks{\textsuperscript{*}Corresponding author: Shengxiong Yang.}
	
	\begin{abstract}
		We use the integrable structure of the Hirota equation to construct stationary variational functionals for waves on a background of amplitude $a>0$. For each profile obtained by Darboux transformation, the dressing parameters and the background dispersion relation determine an explicit linear combination of conserved quantities whose first variation vanishes at that profile. At resonance, each W-shaped soliton has linearized spectrum $\ii\R$; its only eigenvalue is zero, whose eigenspace is spanned by the translation and shape derivatives. Nevertheless, a known rational Gardner trajectory gives orbital instability in $a+H^s(\R;\C)$, $s\ge4$ an integer, relative to the full translation and shape family. A relative virial identity yields exit in a recentered weighted norm for a sequence of compactly supported, tail-preserving perturbations. Throughout the range $0<\eta_{1I}<\pi/2$ of the period parameter, the periodic waves are spectrally stable on the line and on all integer multiples of their basic period. For $0<\eta_{1I}<\pi/3$ we prove co-periodic $H^2$ orbital stability. Near the constant profiles, where quadratic control fails, tracking the exact wave branches in the neutral Fourier modes yields a sharp quartic lower bound for the penalized action in terms of distance to the full family.
		
	\end{abstract}
	
	\maketitle

	\section{Introduction}
	An algebraically decaying W-shaped soliton arises as the infinite-period
	limit of a family of periodic traveling waves of the Hirota equation.
	On a resonant nonzero background both families have purely imaginary
	linearized spectra. Their nonlinear behavior differs: solutions starting
	arbitrarily close to a W-shaped soliton can leave a fixed neighborhood of
	the entire family, whereas the periodic family is orbitally stable under co-periodic
	perturbations for a range of finite periods. In our normalization the
	equation is
	\begin{equation}\label{eq:hirota}
	\ii q_t+\alpha\left(q_{xx}+2|q|^2q\right)
	+\ii\beta\left(q_{xxx}+6|q|^2q_x\right)=0,\quad
	q:\R^2\to\C,\quad \alpha,\beta\in\R\setminus\{0\}.
	\end{equation}
	The two flows in \eqref{eq:hirota} belong to the
	Ablowitz--Kaup--Newell--Segur (AKNS) hierarchy: they are the focusing
	nonlinear Schr\"odinger (NLS) flow and the complex modified Korteweg--de Vries
	(mKdV) flow \cite{Hirota_1973,Hirota_1985,Hirota_1987}.
	Away from resonance ($b\ne\alpha/(3\beta)$), the standard Darboux transformation yields Hirota analogues of the Akhmediev and Kuznetsov--Ma
	breathers and their Peregrine-type limit \cite{Solution_2010,Solution_2012,Solution_2015}.
	The plane-wave background is modulationally unstable, as in focusing NLS
	(see \cite{breather_2017,breather_2019,breather_2021_2,breather_2022} for related
	instability results). To study these nonresonant profiles, one can adapt
	the variational analysis of the NLS Kuznetsov--Ma and Peregrine waves
	by Alejo, Fanelli, and Mu\~noz \cite{breather_2021}: identify a conserved
	functional for which the profile is a critical point and examine its second variation.
	By contrast, at the carrier wavenumber $b=\alpha/(3\beta)$, a gauge and a
	moving frame reduce \eqref{eq:hirota} to complex mKdV up to time rescaling:
	no background Fourier mode grows exponentially. The stability question is
	then about the nonconstant wave itself.

	Integrability connects the spectral and variational parts of this question.
	The spectral parameters determine a conserved functional for which the wave is a
	critical point, while squared eigenfunctions of the same Lax pair give
	solutions of the linearized equation. Neither criticality nor a purely
	imaginary spectrum, however, decides orbital stability. For the W-shaped
	soliton, an exact rational trajectory allows us to prove separation from the
	entire wave family. For the periodic waves, the exact branches of critical
	points identify where the reduced action vanishes and allow us to prove a
	sharp quartic lower bound near the constant profiles.

	Two limits of the periodic family play different roles. Increasing the
	period at fixed shape gives the W-shaped profile locally in space. Keeping
	the period fixed and varying the real shape parameter $c_{0I}$ instead takes
	the wave to a constant, up to phase. The nonlinear estimate is uniform
	in shape, including near the constant profiles, at each fixed basic period
	in $(\pi/a,2\pi/a)$. It does not cover the infinite-period limit.

	\subsection[Stationary actions and orbital dynamics]{Stationary actions and orbital dynamics}

	Given a wave obtained by Darboux transformation, which linear combination
	of the conserved quantities has this wave as a critical point? For stationary
	AKNS systems, Gesztesy and Holden \cite[Theorem~3.3]{GesztesyHoldenDarboux}
	describe how a single Darboux transformation changes the spectral curve: depending on the
	data, the spectral polynomial gains a squared factor, stays unchanged, or
	loses a squared factor.
	Ling and Su \cite{Stability_vector_soliton_2027} obtain stationary
	combinations for vector multi-solitons of coupled NLS and mKdV
	equations on zero background. In the scalar nonzero-background problem,
	the discrete spectral parameters alone do not give the coefficients:
	the background amplitude $a$ enters through $k(\Lambda)=\sqrt{\Lambda^2+a^2}$.

	We multiply the dressed AKNS resolvent by a scalar factor that cancels
	both the poles introduced by conjugation with the Darboux matrix, counted with multiplicity, and the background
	denominator $k(\Lambda)$. The product is a matrix polynomial. The expansion
	of the scalar factor at infinity determines the coefficients of a stationary
	action, without requiring a minimal spectral polynomial.
	Theorem~\ref{thm:variational-characteristics} gives the resulting identity
	for periodic profiles and, when the renormalized densities are integrable,
	for compactly supported variations on the line. This determines which
	action is stationary, not whether it controls distance to the wave family.
	Such control is a separate step in classical variational stability theory
	\cite{Stability_1972,Stability_1975,Stability_1982,Stability_1986,Stability_1987,Stability_1990}.
	Higher-order actions have been used for mKdV and Gardner breathers
	\cite{Stability_soliton_2013,Alejo_2018_Gardner_breathers,Alejo_2023_Gardner_hierarchy}
	and for black solitons on a nonzero background
	\cite{GP_2015_3}; see also \cite{GP_2008,GP_2015}.
	For traveling bubbles of the one-dimensional
	NLS equation with competing nonlinearities and nonzero background,
	Lin~\cite{Lin2002Bubbles} distinguished stable and unstable waves by
	the sign of the momentum derivative with respect to speed. In the
	W-shaped family studied here, the shape varies at fixed speed.

	Liu et al.~\cite{LiuYangZhaoYang2015} relate the transition from a
	Peregrine wave to a W-shaped traveling wave to the modulation spectrum
	of the plane wave. Qiao
	\cite{Qiao2006WM,Qiao2007Hierarchy} constructed M- and W-shaped peaked
	traveling waves for integrable water-wave equations. There the real profile
	is only piecewise smooth; here the W shape describes the modulus of a
	smooth, algebraically localized Hirota wave.
	For the positive single peakon of the
	Degasperis--Procesi equation, Lin and Liu~\cite{LinLiu2009Peakons}
	used a Lyapunov functional to prove orbital stability under the
	sign condition $u_0-\partial_x^2u_0\ge0$ on the initial momentum.
	For algebraic
	solitons of mKdV and Gardner type
	\cite{Ono1976,AblowitzSatsuma1978,Pelinovsky_Grimshaw_1997}, Klaus,
	Pelinovsky, and Rothos study the bifurcation of eigenvalues of the
	auxiliary Lax operator. They also numerically evolve the real Gardner
	equation \eqref{eq:gardner-reduced-equation} with $A=1$ and initial
	datum $-4(1+\varepsilon)/(1+4x^2)$, observing a traveling soliton for
	positive $\varepsilon$ and a breather for negative $\varepsilon$
	\cite[Eq.~(5.31) and Fig.~2]{Klaus_Pelinovsky_Rothos_2006}.
	Our spectral question concerns a different operator: the Hirota
	evolution linearized at the nonconstant wave, for complex perturbations
	and every shape. Its spectrum is $\ii\R$; the only eigenvalue is the
	embedded zero, with precisely the translation and shape modes
	(Theorem~\ref{thm:w-shaped-spectral-stability}).

	The nonlinear question is whether a small perturbation can leave all
	translates of all W-shaped profiles. Pelinovsky and Grimshaw
	\cite[Eq.~(20)]{Pelinovsky_Grimshaw_1997} analyze the amplitude excursion
	of a rational Gardner solution, crediting the solution to Ablowitz and
	Satsuma \cite{AblowitzSatsuma1978}. Its relation to a resonant long-wave
	shelf is described in \cite[Example~5.4]{Pelinovsky_1998_rational};
	Pelinovsky \cite[p.~10]{PelinovskyGranada2025} also compares it with the
	fixed first-order profile. Departure from one profile gives no lower
	bound on the distance to its entire family. On the affine Sobolev space
	with fixed background (cf.~\cite{Gallo_2008_affine,Gerard_2006_energy,Chiron_2013_energy}),
	we prove both closeness in $H^s(\R)$ to a prescribed W-wave at the initial
	time and a later $L^2$ separation uniform over all translates and shapes
	(Theorem~\ref{thm:unweighted-orbital-instability}). This trajectory changes
	the leading algebraic tail. For compactly supported perturbations preserving
	that tail, a relative virial identity gives exit in a recentered weighted
	norm (Theorem~\ref{thm:weighted-orbital-instability}), not unweighted
	exit for the same data.

	For periodic waves, the difficulty occurs when a nonconstant profile
	becomes constant: translation no longer changes the limiting profile.
	Higher conserved energies have yielded orbital stability results for
	periodic mKdV and NLS waves
	\cite{Stability_soliton_2011,Bottman_Deconinck_Nivala_2011,Gallay_Pelinovsky_2015_periodic};
	for focusing NLS, Deconinck and Segal \cite{Deconinck_Segal_2017} describe
	the elliptic-wave spectrum, and Deconinck and Upsal \cite{Deconinck_Upsal_2020}
	prove subharmonic orbital stability for spectrally stable classes.
	Results closer to the present setting concern elliptic mKdV waves
	\cite{Stability_soliton_2023_3}, periodic complex mKdV and Hirota waves
	\cite{complex_mKdV_periodic_stability,Stability_soliton_2025_2}, and
	localized Hirota waves \cite{Stability_soliton_2023,Stability_soliton_2025}.
	Ling, Pelinovsky, and Su
	\cite{Stability_vector_soliton_2026} combine squared eigenfunctions
	with a Lyapunov argument for a whole family of coupled NLS breathers.

	For the periodic profiles at
	issue here, Alejo, Fanelli, and Mu\~noz
	\cite[Theorem~1.2]{breather_2019} proved that every time slice of the NLS
	Akhmediev breather is a critical point of a fourth-order action. This is
	the one-node action recovered in Subsection~\ref{subsec:variational-characteristics}.
	Their instability result compares solutions with the breather at the
	same time, up to phase and translation. Grinevich and Santini
	\cite{breather_2021_2} also relate recurrence of NLS breathers to
	orbital stability under a different comparison. For the resonant Hirota
	flow, we instead control distance to the entire one-node periodic family at
	fixed period, allowing phase, translation, and shape to vary even
	near the constant profiles. In the interior, the constrained Hessian gives quadratic
	control. At the endpoints, extra first Fourier modes become neutral.
	The reduced quartic form vanishes on two circles of directions, so
	its Taylor remainder alone gives no lower bound near those circles.
	At every small radius, the exact waves trace two circles
	on which both the reduced action difference and its first variation vanish.
	Positive curvature normal to these circles gives a lower bound
	proportional to the fourth power of the $H^2$ distance to the family;
	a perturbation supported on one Fourier
	mode shows that no smaller exponent works uniformly
	(Corollary~\ref{cor:endpoint-sharpness}). The resulting orbital stability
	is co-periodic (Theorem~\ref{thm:complex-interior-orbital-control});
	the spectral conclusion also holds on the line and on integer multiples
	of the basic period (Theorem~\ref{thm:periodic-spectral-stability}).

	\subsection{Variational construction on a nonzero background}
	\label{subsec:main-results}
	Fix $a>0$ and $b\in\R$. The plane wave is
	$q^{[0]}=a\ee^{\ii\Theta_0}$, where
	\[
	\Theta_0=bx+\left(\alpha(2a^2-b^2)+\beta(b^3-6a^2b)\right)t.
	\]
	The gauge $u=q\ee^{-\ii\Theta_0}$ makes the reference background
	constant and transforms \eqref{eq:hirota} into
	\begin{equation} \label{eq:hirotau}
		\begin{aligned}
			\ii u_{t}&+\alpha\left(u_{xx}+2\ii bu_x+2\left(|u|^{2}-a^2\right)u\right)\\
			&+\ii\beta\left(u_{xxx}+3\ii bu_{xx}-3b^2u_x+6\ii b\left(|u|^{2}-a^2\right)u+6|u|^2u_x\right)=0.
		\end{aligned}
	\end{equation}

	Let $\mathcal H_n$ and $\widetilde{\mathcal H}_n$ denote the
	renormalized AKNS conserved quantities on the real line and on a
	periodic domain, respectively, with the normalization in
	\eqref{eq:hn-conserved-quantities}. Their local densities and
	integrability requirements are given in
	Subsection~\ref{subsec:variational-characteristics}.
	For the periodic notation, $\mathbb T_P=[-PX,PX]$ has its endpoints
	identified, where $X>0$ and $P\in\Z_+$; the basic half-period $X$
	will be specified for the periodic waves below.
	We use the real pairings
	$\langle f,g\rangle=\operatorname{Re}\int_{\mathbb D}fg^*\,\dd x$
	and $\langle\mathbf f,\mathbf g\rangle
	=\operatorname{Re}\int_{\mathbb D}\mathbf f^\dagger\mathbf g\,\dd x$,
	where $\mathbb D=\R$ or $\mathbb T_P$.
	We write $z^*$ for the complex conjugate of a scalar, use $*$ entrywise
	on vectors and matrices, and write $M^\dagger=(M^*)^\top$ for the
	conjugate transpose. In the block Hessian formulas, a star on a scalar
	differential expression conjugates its coefficients only; $A^*$ for a
	realized generator $A$ denotes its Hilbert-space adjoint.
	Variations are normalized by
	$\delta\mathcal F(u)[v]=\langle\mathcal F'(u),v\rangle$ and
	$\delta(\mathcal F')(u)[v]=\mathcal F''(u)v$.

	Write $k(\Lambda)=\sqrt{\Lambda^2+a^2}\sim\Lambda$ at infinity.
	Starting from $u=a$, an $\ell$-step dressing uses the first $\ell$
	nodes $\Lambda_1,\ldots,\Lambda_\ell$. We allow the distinct-node
	formula \eqref{eq:darboux-matrix}--\eqref{eq:bt}, or successive
	one-fold transformations at nonreal nodes, using a nonzero Lax
	solution for the potential at each step; these nodes may repeat.
	A constant phase rotation of the resulting profile is also allowed.
	\begin{theorem} \label{thm:variational-characteristics}
	Fix $1\le\ell\le N$ and $m\ge 2N+1$. At a fixed time, let
	$u^{[\ell]}$ be a smooth profile given by such a dressing, or a
	$C^m_{\rm loc}(\R)$ limit of such profiles with convergent nodes.
	Use the limiting nodes in the latter case. The remaining $N-\ell$
	nodes enter only the coefficients \eqref{eq:variational-coefficients}.
	On $\mathbb T_P$, assume $u^{[\ell]}$ is $2PX$-periodic; on $\R$
	assume $u^{[\ell]}-a\in H^m(\R)$ and the renormalized densities
	in \eqref{eq:hn-conserved-quantities} defining $\mathcal H_0,\ldots,
	\mathcal H_m$ are integrable. Then, respectively,
	\begin{align}
	\sum_{n=0}^{m}\kappa_{m,n}^{(N)}
	  \widetilde{\mathcal H}_n'(u^{[\ell]})=0
	  &\quad\text{on smooth periodic variations},
	  \label{eq:periodic-variational-characteristics}\\
	\sum_{n=0}^{m}\kappa_{m,n}^{(N)}
	  \mathcal H_n'(u^{[\ell]})=0
	  &\quad\text{on }C_c^\infty(\R;\C).
	  \label{eq:variational-characteristics}
	\end{align}
	\end{theorem}

	The test class on the line matters: already
	$\delta\mathcal H_0(a)[v]=a\int_\R\operatorname{Re}v\,\dd x$
	need not exist for a general $H^s$ variation.

	\subsection{W-shaped solitons: spectral and orbital stability}
	\label{subsec:intro-w-results}
	We now restrict to the resonant regime $b=\alpha/(3\beta)$.
	The W-shaped and periodic traveling waves are constructed in
	Subsection~\ref{subsec:solution-construction}.
	Pass to the moving coordinates
	\begin{equation}\label{eq:w-shaped-coordinate-transform}
	(\zeta,\tau)=(x-ct,\beta t),\quad c=\alpha^2/(3\beta)+6\beta a^2,
	\end{equation}
	and relabel $(\zeta,\tau)$ as $(x,t)$. Parametrize the real
	parameter $c_{0I}$ by $\tan\theta=2ac_{0I}$, where $\theta$ is the shape parameter.
	The wave \eqref{eq:w-shaped-soliton} then has the stationary profile
	\begin{equation}\label{eq:w-shaped-stationary-profile}
	\check u_\theta(x)=a+\ee^{\ii\theta}m_{a\cos\theta}(x),\quad
	m_A(x)=-\frac{4A}{1+4A^2x^2},\quad |\theta|<\pi/2.
	\end{equation}
	The normalized equation is
	\begin{equation}\label{eq:hirota-comoving}
	u_t+u_{xxx}+6(|u|^2-a^2)u_x=0.
	\end{equation}
	We compare solutions with all translates of all W-shaped profiles
	in \eqref{eq:w-shaped-stationary-profile}, that is, with the family
	\begin{equation}\label{eq:w-shaped-soliton-orbit}
	\mathcal M_{\rm Ws}
	=\{\mathcal T(\gamma)\check u_\theta:|\theta|<\pi/2,\ \gamma\in\R\},
	\quad \mathcal T(\gamma)f(x)=f(x-\gamma).
	\end{equation}

	The background is fixed at $a$, so an independent constant phase
	rotation is not included in $\mathcal M_{\rm Ws}$.
	Let $\mathcal J\mathcal L$ be the complexified linearized generator
	of \eqref{eq:hirota-comoving} at $\check u_\theta$, acting on
	$L^2(\R;\C^2)$ with domain $H^3(\R;\C^2)$.
	Here $\mathcal J=-\ii\operatorname{diag}(1,-1)$; the explicit
	coefficients are given in \eqref{eq:jl-spectral-problem}.
	\begin{definition}\label{def:w-shaped-spectral-stability}
		For any $|\theta|<\frac{\pi}{2}$, the W-shaped soliton $\check u_\theta$ for the Hirota equation \eqref{eq:hirota-comoving} is spectrally stable if $\sigma\left(\mathcal J\mathcal L\right)\subset\ii\R$, where $\sigma\left(\mathcal J\mathcal L\right):=\left\{\Omega\in\C:\mathcal J\mathcal L-\Omega\mathbb I\text{ is not boundedly invertible}\right\}$.
	\end{definition}
	\begin{theorem} \label{thm:w-shaped-spectral-stability}
		For every $|\theta|<\pi/2$, the complexified generator at $\check u_\theta$ satisfies
		\[
		\sigma(\mathcal J\mathcal L)=\sigma_{\rm ess}(\mathcal J\mathcal L)=\ii\R,
		\quad \sigma_{\rm point}(\mathcal J\mathcal L)=\{0\}.
		\]
		Its only eigenvalue is embedded, with eigenspace
		\[
		\ker(\mathcal J\mathcal L)=\operatorname{span}_{\C}
		\{\iota(\partial_x\check u_\theta),\,\iota(\partial_\theta\check u_\theta)\},
		\quad \iota(v)=(v,v^*)^\top .
		\]
		Thus the wave is spectrally stable, and its zero eigenspace has complex dimension two.
	\end{theorem}

	The squared-eigenfunction construction determines the full
	linearized spectrum, not merely the background dispersion relation.
	To assess the associated variational structure, specialize the
	coefficients $\kappa_{m,n}^{(N)}$ of
	Theorem~\ref{thm:variational-characteristics} to
	$\Lambda_1=\cdots=\Lambda_N=\ii a$ and write them as
	$\kappa_{m,n}$. The resulting hierarchy actions have the following
	critical-point and essential-spectrum properties.
	Here criticality is understood with respect to compactly supported smooth variations. The space $H^n$ in the theorem is the operator domain of the Hessian.
	\begin{theorem} \label{thm:w-shaped-hierarchy-criticality}
		For every $|\theta|<\frac{\pi}{2}$, the W-shaped soliton $\check u_{\theta}$ is a critical point of the combined conserved functionals
		\begin{equation*}
			\mathcal{I}_{2N+1}:=\sum_{n=0}^{N}\kappa_{2N+1,2n+1}\mathcal{H}_{2n+1},\quad \mathcal{I}_{2N+2}:=\sum_{n=0}^{N+1}\kappa_{2N+2,2n}\mathcal{H}_{2n},\quad  N\in\Z_+.
		\end{equation*}
		Define the operators
		\begin{equation*}
			\mathcal L_n:=\mathcal I_n''\left(\check u_\theta\right),\quad \mathcal{D}\left(\mathcal{L}_n\right)=H^n\left(\R;\mathbb{C}\right),\quad n=2N+1,2N+2.
		\end{equation*}
		Their essential spectra are
		\begin{equation} \label{eq:hierarchy-essential-spectra}
			\sigma_{\mathrm{ess}}\left(\mathcal{L}_{2N+1}\right)=\R,\quad \sigma_{\mathrm{ess}}\left(\mathcal{L}_{2N+2}\right)=\left[-\frac{4^{N+1}N^N}{\left(N+1\right)^{N+1}}a^{2N+2},+\infty\right).
		\end{equation}
	\end{theorem}

	The negative essential spectra exclude the usual finite-index coercivity
	argument for these actions; they do not imply dynamical instability.
	We prove orbital exit separately in the following two topologies.

	All profiles lie in $a+H^s(\R;\C)$. For $s\ge0$, set
	\[
	d^s(u,\mathcal M_{\rm Ws})
	=\inf_{|\vartheta|<\pi/2,\ \gamma\in\R}
	\|u-\mathcal T(\gamma)\check u_\vartheta\|_{H^s}.
	\]
	The family is not closed because $\check u_\vartheta\to a$ as
	$|\vartheta|\to\pi/2$; its distance equals the distance to its closure.
	\begin{definition}\label{def:unweighted-orbital-stability}
	Fix an integer $s\ge4$ and $|\theta|<\pi/2$.
	The profile $\check u_\theta$ is orbitally stable if for each
	$\varepsilon>0$ there is $\delta>0$ such that
	$\|u_0-\check u_\theta\|_{H^s}<\delta$ implies global forward
	existence and $\sup_{t\ge0}d^s(u(t),\mathcal M_{\rm Ws})<\varepsilon$.
	\end{definition}
	\begin{theorem}\label{thm:unweighted-orbital-instability}
	For every integer $s\ge4$ and $|\theta|<\pi/2$, $\check u_\theta$
	is orbitally unstable in $a+H^s(\R;\C)$: there are global smooth
	solutions $u_n$, times $t_n>0$, and $c_{\rm sep}(\theta)>0$ such that
	\begin{equation}\label{eq:unweighted-orbital-exit}
	\|u_n(0)-\check u_\theta\|_{H^s}\to0,\quad
	d^s(u_n(t_n),\mathcal M_{\rm Ws})\ge c_{\rm sep}(\theta).
	\end{equation}
	\end{theorem}

	The rational trajectory is taken from
	\cite{Pelinovsky_Grimshaw_1997,Pelinovsky_1998_rational}; it is not
	an exponentially localized Gardner soliton or breather
	\cite{Alejo_2012,Alejo_2018_Gardner_breathers}. The proof gives an
	initial $H^s$ error at most $C_{s,\theta}T^{-1/6}$ for fixed $a,\theta$
	and large $T$, and an $L^2$ separation at time $T$ bounded below by
	$c_{\rm sep}(\theta)>0$ independently of $T$, even after minimizing
	over all translations and complex shapes. No optimal rate in $T$ is claimed.

	For integers $s\ge4$, write
	$H^{s,2}=\{v\in H^s:\langle x\rangle^2v\in L^2\}$ with
	$\|v\|_{H^{s,2}}=\|v\|_{H^s}+\|\langle x\rangle^2v\|_2$.

	Here $\langle x\rangle=(1+x^2)^{1/2}$, and all spaces in this
	paragraph are over $\R$ with complex values.
	The leading tail of $\check u_\theta$ is
	$-(1+\ii\tan\theta)/(ax^2)$ relative to $a$.
	It is unchanged by translation but depends on $\theta$.
	Consequently, the affine fibers
	$\mathfrak F_\theta:=\check u_\theta+H^{s,2}$ are pairwise
	disjoint, and each contains every translate of its reference
	profile; see \eqref{eq:profile-tail-separation}.
	The weight fixes the tail in the $L^2$ sense. If $x^2(u(x)-a)$ has a limit at either end of the line, membership in $\mathfrak F_\theta$ forces that limit to be $-(1+\ii\tan\theta)/a$.
	For $u\in\mathfrak F_\theta$, define the recentered distance
	\begin{equation}\label{eq:weighted-orbit-distance}
	d^{s,2}(u,\mathcal M_{\rm Ws})
	=\inf_{\gamma\in\R}
	\|\mathcal T(-\gamma)u-\check u_\theta\|_{H^{s,2}},
	\quad u\in\mathfrak F_\theta.
	\end{equation}

	Recentring is necessary because the weighted norm is not
	translation invariant. The second spatial weight controls the
	linear and quadratic first moments in the relative virial;
	its persistence under the third-order flow uses four
	unweighted derivatives
	\cite{Carvajal_Neves_2010_weighted,Nahas_Ponce_2011_weighted}.
	\begin{definition}\label{def:weighted-orbital-stability}
	Fix an integer $s\ge4$ and $|\theta_0|<\pi/2$.
	The profile is stable on $\mathfrak F_{\theta_0}$ if for every
	$\varepsilon>0$ there is $\delta>0$ such that
	$\|u_0-\check u_{\theta_0}\|_{H^{s,2}}<\delta$ implies global
	forward existence and
	$\sup_{t\ge0}d^{s,2}(u(t),\mathcal M_{\rm Ws})<\varepsilon$.
	\end{definition}

	On each fixed fiber, the relevant conserved quantities are
	\[
	\mathcal H_0(u)=\frac12\int_\R(|u|^2-a^2)\,\dd x,\quad
	\mathcal G(u)=\mathcal H_2(u)+2a^2\mathcal H_0(u)
	=\frac12\int_\R\bigl(|u_x|^2-(|u|^2-a^2)^2\bigr)\,\dd x.
	\]
	Their conservation in the fixed-fiber flow is proved in
	Lemma~\ref{lem:weighted-conservation-and-flux}.
	\begin{theorem}\label{thm:weighted-orbital-instability}
	For every integer $s\ge4$ and $|\theta_0|<\pi/2$,
	$\check u_{\theta_0}$ is orbitally unstable on $\mathfrak F_{\theta_0}$.
	There exist $\varepsilon_*>0$ and even
	$h_{n,\theta_0}\in C_c^\infty(\R;\C)$ tending to zero in $H^{s,2}$,
	such that $u_{n,0}=\check u_{\theta_0}+h_{n,\theta_0}$ satisfies
	$\mathcal H_0(u_{n,0})=0$ and $\mathcal G(u_{n,0})<0$.
	Each maximal solution $u_n$ has a time $0\le t_n<T_{+,n}$ at which
	$d^{s,2}(u_n(t_n),\mathcal M_{\rm Ws})\ge\varepsilon_*$.
	\end{theorem}

	On the zero-mass constraint, the relative virial has constant
	positive slope $-3\mathcal G(u_0)$ but remains bounded while the
	recentered orbit stays close. The rational trajectory in the preceding
	theorem changes the leading tail and is not admissible here. Conversely,
	the weighted norm detects perturbations transported away from the wave:
	for these compact initial perturbations, the weighted exit alone implies
	neither unweighted departure nor breakup of the local wave core.

	After the moving-coordinate changes, original time is normalized
	by $\tau=\beta t$. If $\beta<0$, forward original time corresponds
	to backward normalized time. The symmetry
	$u(x,t)\mapsto u(-x,-t)$ of \eqref{eq:hirota-comoving}, evenness
	of the profiles, and reflection invariance of both orbital
	distances convert the exits to either time direction.
	In the original variables, these are exits from the image of the same
	fixed-background family. Indeed, for $M_bf(x)=\ee^{\ii bx}f(x)$, one has
	$M_b\mathcal T(\gamma)=\ee^{\ii b\gamma}\mathcal T(\gamma)M_b$:
	the phase compensates the translation of the carrier. On differences in
	the recentered frame $M_b$ and $M_{-b}$ are bounded on $H^s$ by the
	product rule and preserve the weighted $L^2$ norm. Thus the two exit
	estimates transfer to forward original time with equivalent norms.

	\subsection{Periodic waves: spectral and orbital stability}
	\label{subsec:intro-periodic-results}
	Return to the gauged variables of \eqref{eq:hirotau}, fix
	$0<\eta_{1I}<\pi/2$, and introduce the moving coordinates
	\begin{equation}\label{eq:coordinate-transformation-xi}
	(\xi,\tau)=(x-\tilde c t,\beta t),\quad
	\tilde c=\frac{\alpha^2}{3\beta}+2\beta a^2(1+2\sin^2\eta_{1I}).
	\end{equation}
	After relabelling these coordinates as $(x,t)$, the periodic wave
	\eqref{eq:periodic-wave} becomes stationary. Set
	$\tan\theta=\sinh(2ac_{0I}\cos\eta_{1I})/\cos\eta_{1I}$,
	$\Delta_{\eta_{1I},\theta}=\sqrt{1-\sin^2\eta_{1I}\sin^2\theta}$,
	and $|\theta|<\pi/2$. Then
	\begin{equation} \label{eq:periodic-stationary-profile}
		\tilde u_{\theta}=\tilde u_{\eta_{1I},\theta}(x)
		:=a-\frac{2a\cos^2\eta_{1I}\left(\Delta_{\eta_{1I},\theta}+\ii\sin\eta_{1I}\sin\theta\right)} {\Delta_{\eta_{1I},\theta}-\sin\eta_{1I}\cos\theta\cos\left(2a\cos\eta_{1I}x\right)},\quad\eta_{1I}\in\left(0,\frac{\pi}{2}\right).
	\end{equation}
	For every $|\theta|<\frac{\pi}{2}$, the parameter relation implies $2ac_{0I}\to\tan\theta$ as $\eta_{1I}\to\frac{\pi}{2}$, and $\tilde u_\theta(x)\to\check u_\theta(x)$. The Hirota equation \eqref{eq:hirotau} takes the form
	\begin{equation} \label{eq:hirotau-xi}
		u_{t}+u_{xxx}+2\left(3|u|^{2}-a^2\left(1+2\sin^2\eta_{1I}\right)\right)u_{x}=0,\quad  u=u\left(x,t\right):\R^{2}\to\mathbb{C}.
	\end{equation}
	The basic period is $2X=\pi/(a\cos\eta_{1I})$.
	Periodicity refers to the gauged variable $u$. In the original variable $q$, a $2PX$-periodic perturbation of $u$ satisfies the boundary condition $\delta q(x+2PX,t)=\ee^{2\ii PXb}\delta q(x,t)$ after multiplication by $\ee^{\ii\Theta_0}$.
	For $\mathbb T_P=[-PX,PX]$ with periodic endpoints, use
	$\|u\|_{H^s_{\rm per}}^2=\sum_{j=0}^s\|\partial_x^ju\|_2^2$
	for integers $s\ge0$, and the dual spaces for negative integers.

	The generator $\mathcal J\widetilde{\mathcal L}$ is the
	complexified linearization of \eqref{eq:hirotau-xi} at
	$\tilde u_\theta$; its coefficients are recorded in
	\eqref{eq:jltilde-spectral-problem}.
	\begin{definition}\label{def:periodic-spectral-stability}
	Realize $\mathcal J\widetilde{\mathcal L}$ on $L^2(\R;\C^2)$ with domain $H^3(\R;\C^2)$. The wave is spectrally stable if $\sigma(\mathcal J\widetilde{\mathcal L})\subset\ii\R$.
	\end{definition}
	\begin{definition}\label{def:subharmonic-spectral-stability}
	For $P\in\Z_+$, a $2PX$-periodic perturbation is $P$-subharmonic.
	The wave is $P$-subharmonically spectrally stable if
	\[
	\sigma_P(\mathcal J\widetilde{\mathcal L})
	=\{\widetilde\Omega:\exists\,0\ne\mathbf P\in
	H^3_{\rm per}(\mathbb T_P;\C^2),\
	\mathcal J\widetilde{\mathcal L}\mathbf P=\widetilde\Omega\mathbf P\}
	\subset\ii\R.
	\]
	The periodic realization has compact resolvent.
	\end{definition}
	For comparison, Guo and Lin~\cite{GuoLin2017BGK}
	constructed small-amplitude Bernstein--Greene--Kruskal waves of the
	Vlasov--Poisson system that are spectrally stable under co-periodic
	perturbations. For the Hirota waves below, spectral stability holds
	on every integer multiple of the basic period.
	\begin{theorem}\label{thm:periodic-spectral-stability}
	For $0<\eta_{1I}<\pi/2$ and $|\theta|<\pi/2$, the periodic wave
	$\tilde u_\theta$ is spectrally stable (i) on the line and (ii) on
	$\mathbb T_P$ for every integer $P\ge1$.
	\end{theorem}

	The nonlinear result concerns co-periodic perturbations only.
	At fixed $\eta_{1I}$, compare with the full shape, phase, and
	translation family
	\[
	\mathcal M_{\rm Pw}^{(\eta_{1I})}
	=\{\ee^{\ii\varphi}\mathcal T(\gamma)\tilde u_\theta:
	|\theta|<\pi/2,\ \gamma\in\R/(2X\Z),\
	\varphi\in\R/(2\pi\Z)\},
	\]
	and let $d^s_{\rm per}(u,\mathcal M_{\rm Pw}^{(\eta_{1I})})
	=\inf_{w\in\mathcal M_{\rm Pw}^{(\eta_{1I})}}
	\|u-w\|_{H^s_{\rm per}(\mathbb T_P)}$.
	\begin{definition}\label{def:periodic-orbital-stability}
	A profile $\tilde u_\theta$ is orbitally stable in
	$H^2_{\rm per}(\mathbb T_P)$ if for every $\varepsilon>0$
	there is $\delta>0$ such that
	$\|u_0-\tilde u_\theta\|_{H^2_{\rm per}}<\delta$ implies existence
	for all $t\in\R$ and
	$\sup_{t\in\R}d^2_{\rm per}(u(t),\mathcal M_{\rm Pw}^{(\eta_{1I})})
	<\varepsilon$.
	\end{definition}
	\begin{theorem}\label{thm:complex-interior-orbital-control}
		Fix $0<\eta_{1I}<\pi/3$ and let
		$d(u)=d^2_{\rm per}(u,\mathcal M_{\rm Pw}^{(\eta_{1I})})$ denote the
		$H^2_{\rm per}(\mathbb T_1)$ distance. There exist
		$\mu_0,\mu_1,c,C,\delta>0$ such that the conserved functional
		$\mathscr F=\widetilde{\mathcal I}_4+
		\mu_0(\widetilde{\mathcal H}_0)^2+\mu_1(\widetilde{\mathcal H}_1)^2$,
		with $\widetilde{\mathcal I}_4$ as in \eqref{eq:tildekappa34}, satisfies
		\[
		c\,d(u)^4\ \le\ \mathscr F(u)-\mathscr F(a)\
		\le\ C\,d(u)^2\quad\text{whenever }d(u)<\delta .
		\]
		In particular, every $\tilde u_\theta$, $|\theta|<\pi/2$, is
		orbitally stable in $H^2_{\rm per}(\mathbb T_1)$ relative to this family.
	\end{theorem}

	The constants are uniform in the shape parameter $\theta$, not
	in $\eta_{1I}$. At the constant profiles $|\theta|=\pi/2$, the lower
	bound has optimal exponent four for this action and distance. A separate
	degeneracy occurs at $\eta_{1I}=\pi/3$, where the real second harmonics
	enter the endpoint Hessian kernel; beyond it this action is not locally
	minimizing (Corollary~\ref{cor:endpoint-sharpness}). Neither statement
	classifies orbital stability for $\eta_{1I}\ge\pi/3$.

	Section~\ref{sec:wave-construction-and-variational-characteristics}
	constructs the waves and proves the variational identities.
	Sections~\ref{sec:w-shaped-soliton-stability}
	and~\ref{sec:periodic-wave-stability} treat the W-shaped and periodic
	families, respectively. The hierarchy spectra and the affine Cauchy theory
	are detailed in Appendix~\ref{app:hierarchy-variational-calculations}
	and~Appendix~\ref{app:affine-flow-results}. The periodic Evans multiplicity proof
	and the endpoint Fourier calculation are in Appendix~\ref{app:periodic-calculations}.

	\section{Construction of solutions and variational characteristics} \label{sec:wave-construction-and-variational-characteristics}

	We use squared eigenfunctions of the Lax pair to identify the resonance
	condition $b=\alpha/(3\beta)$ under which the plane-wave background is
	modulationally stable. In this regime, the Darboux transformation yields
	periodic traveling waves. As the spectral parameter approaches the
	branch point $\Lambda=\ii a$, the period tends to infinity and the
	profile converges to an algebraically localized W-shaped soliton.
	More generally, we show how the spectral parameters used in the Darboux transformation select linear
	combinations of renormalized AKNS conserved quantities for which the
	transformed wave is a critical point. The Hessians of these functionals
	enter the stability analysis of both wave families.

	\subsection{Spectral setup and wave families}
\begin{figure}
		\centering
		\subfigure{
			\begin{overpic}[scale=0.53]{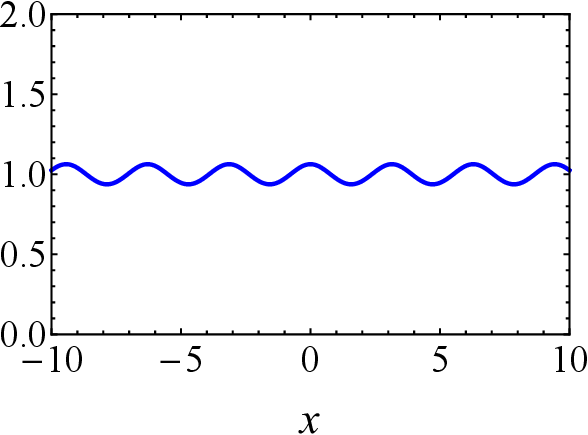}\put(11,63){\color{black}(a)}\put(77,60){\color{black}$|u^{[1]}_{\mathrm{Pw}}|$}
		\end{overpic}}
		\subfigure{
			\begin{overpic}[scale=0.53]{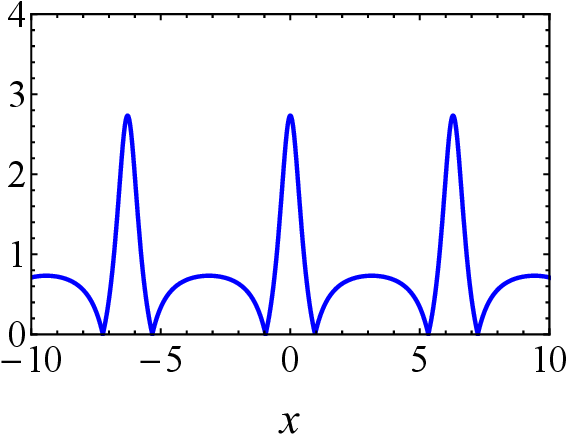}\put(8,65){\color{black}(b)}\put(76,62){\color{black}$|u^{[1]}_{\mathrm{Pw}}|$}
		\end{overpic}}
		\subfigure{
			\begin{overpic}[scale=0.53]{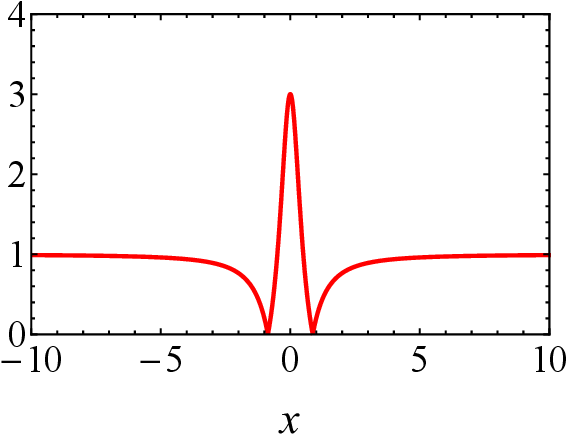}\put(7,66){\color{black}(c)}\put(76,62){\color{black}$|u^{[1]}_{\mathrm{Ws}}|$}
		\end{overpic}}
		\caption{\small{The amplitude profiles of waves at $t=0$. The parameters in \eqref{eq:periodic-wave} and \eqref{eq:w-shaped-soliton} are $\alpha=\beta=1$, $a=1$, $c_{0I}=0$. (a) The periodic wave with one peak and one valley per period when $\eta_{1I}=\frac{\pi}{100}$. (b) The W-shaped periodic wave when $\eta_{1I}=\frac{\pi}{3}$. (c) The W-shaped soliton.}}
		\label{fig:solution}
	\end{figure}

	The gauged equation \eqref{eq:hirotau} admits the following Lax pair with spectral parameter $\Lambda\in\C$:
	\begin{equation} \label{eq:laxxt}
		\begin{aligned}
			\mathbf{\Psi}_{x}&=\mathbf{X} \mathbf{\Psi},\quad \mathbf{X}\left(\Lambda;\boldsymbol{\mathcal{U}}\right)=-\ii\Lambda\boldsymbol{\sigma}_{3}+\boldsymbol{\mathcal{U}},\quad \boldsymbol{\mathcal{U}}=\left(
			\begin{array}{cc}
				0 & u\\
				-u^{*} & 0\\
			\end{array} \right),\\
			\mathbf{\Psi}_{t}&=\mathbf{T} \mathbf{\Psi},\quad \mathbf{T}\left(\Lambda;\boldsymbol{\mathcal{U}}\right)=\sum_{n=0}^{3}\kappa_{n}\mathbf{T}_n,\quad \mathbf{T}_n=-\ii\sum_{j=0}^{n}\mathbf{L}_j\Lambda^{n-j},\\
			\kappa_{0}&=a^2\left(\alpha-3\beta b\right),\quad\kappa_{1}=-b\left(2\alpha-3\beta b\right),\quad\kappa_{2}=2\left(\alpha-3\beta b\right),\quad\kappa_{3}=4\beta.
		\end{aligned}
	\end{equation}
	Here $\boldsymbol\sigma_3=\operatorname{diag}(1,-1)$.
	The normalized hierarchy coefficients $\mathbf L_j$ are defined below.
	The standard Darboux transformation \cite{DT_2000,DT_2012} is as follows.
	\begin{DT}
		Let $\mathbf{\Psi}^{[0]}\left(\Lambda;x,t\right)$ be the fundamental matrix solution (FMS) of the Lax pair \eqref{eq:laxxt} corresponding to $\boldsymbol{\mathcal{U}}^{[0]}(x,t)$. For the simple-pole formula, take distinct spectral parameters with $\Lambda_j\ne\Lambda_i^*$ for every $i,j$ and assume that the matrix $\mathbf N$ below is invertible. One does not substitute coincident nodes into this formula. For successive one-fold dressings, including repeated nodes, see the pole calculation in Subsection~\ref{subsec:variational-characteristics}; a two-fold confluent profile is constructed separately in Subsection~\ref{subsec:solution-construction}. The $N$-fold Darboux matrix is given by
		\begin{equation} \label{eq:darboux-matrix}
			\mathbf{D}^{[N]}\left(\Lambda;x,t\right)=\mathbb{I}-\sum_{i=1}^{N}\frac{\Lambda_{i}-\Lambda_{i}^{*}}{\Lambda-\Lambda_{i}^{*}}|\mathbf{x}_i\rangle\langle\mathbf{y}_i|,
		\end{equation}
		where
		\begin{equation*}
			\left(|\mathbf{y}_1\rangle,|\mathbf{y}_2\rangle,\dots,|\mathbf{y}_N\rangle\right)=\left(|\mathbf{x}_1\rangle,|\mathbf{x}_2\rangle,\dots,|\mathbf{x}_N\rangle\right)\mathbf{N},\quad \mathbf{N}=\left(\frac{\Lambda_i^*-\Lambda_i}{\Lambda_i^*-\Lambda_j}\langle\mathbf{y}_i|\mathbf{y}_j\rangle\right)_{1\leq i,j\leq N},
		\end{equation*}
		and
		\begin{equation*}
			|\mathbf{y}_i\rangle=\mathbf{\Psi}^{[0]}\left(\Lambda_{i};x,t\right)\left(\mathbf{\Psi}^{[0]}\left(\Lambda_{i};0,0\right)\right)^{-1}\mathbf{c}_{i},\quad \langle\mathbf{y}_i|=\left(|\mathbf{y}_i\rangle\right)^{\dagger},
		\end{equation*}
		where $\mathbf{c}_{i}=(c_{i1},c_{i2})^{\top}$ is a constant nonzero vector. The Darboux matrix \eqref{eq:darboux-matrix} admits the symmetry
		\begin{equation*}
			\left(\mathbf{D}^{[N]}\left(\Lambda^*;x,t\right)\right)^{\dagger}\mathbf{D}^{[N]}\left(\Lambda;x,t\right)=\mathbb{I},
		\end{equation*}
		and the determinant is $\mathrm{det}(\mathbf{D}^{[N]})=\prod_{i=1}^{N}\frac{\Lambda-\Lambda_i}{\Lambda-\Lambda_i^*}$. The new wave function is given by
		\begin{equation*}
			\mathbf{\Psi}^{[N]}\left(\Lambda;x,t\right)=\mathbf{D}^{[N]}\left(\Lambda;x,t\right)\mathbf{\Psi}^{[0]}\left(\Lambda;x,t\right),
		\end{equation*}
		which satisfies the Lax pair \eqref{eq:laxxt} associated with $\boldsymbol{\mathcal{U}}^{[N]}(x,t)$. The relationship between new and old potential functions is
		\begin{equation} \label{eq:bt}
			\boldsymbol{\mathcal{U}}^{[N]}=\boldsymbol{\mathcal{U}}^{[0]}-2\ii\boldsymbol{\sigma}_{3}\sum_{i=1}^{N}\left(\Lambda_{i}-\Lambda_{i}^{*}\right)\left(|\mathbf{x}_i\rangle\langle\mathbf{y}_i|\right)^{\mathrm{off}}.
		\end{equation}
	\end{DT}
	In the resonant regime $b=\alpha/(3\beta)$, it yields
	\begin{equation} \label{eq:w-shaped-soliton}
		u^{[1]}_{\mathrm{Ws}}=a\left(1-\frac{4\left(1+2\ii ac_{0I}\right)}{1+4a^2\left(x-ct\right)^2+4a^2c_{0I}^2}\right),\quad c=\frac{\alpha^2}{3\beta}+6\beta a^2,\quad c_{0I}\in\R,
	\end{equation}
	and the periodic wave
	\begin{equation} \label{eq:periodic-wave}
		\begin{aligned}
			u^{[1]}_{\mathrm{Pw}}&=a\left(1-\frac{2\cos\eta_{1I}\cos\left(\eta_{1I}-2\ii ac_{0I}\cos\eta_{1I}\right)}{\cosh\left(2ac_{0I}\cos\eta_{1I}\right)-\sin\eta_{1I}\cos\left(2a\left(x-\tilde{c}t\right)\cos\eta_{1I}\right)}\right),\\
			\tilde{c}&=\frac{\alpha^2}{3\beta}+2\beta a^2\left(1+2\sin^2\eta_{1I}\right),\quad\eta_{1I}\in\left(0,\frac{\pi}{2}\right),\quad c_{0I}\in\R.
		\end{aligned}
	\end{equation}
	The basic period is $2X=\pi/(a\cos\eta_{1I})$ and
	$\Lambda_1=\ii a\sin\eta_{1I}$. Subscripts $R,I$ denote real and
	imaginary parts. At $c_{0I}=0$, the periodic amplitude is W-shaped
	for $\pi/6<\eta_{1I}<\pi/2$ and has one peak and one valley per
	period for $0<\eta_{1I}\le\pi/6$. At fixed $c_{0I}$, as $\eta_{1I}\uparrow\pi/2$ the period diverges and the periodic profiles converge to \eqref{eq:w-shaped-soliton} in $C^\infty_{\mathrm{loc}}(\R)$ at each fixed time. Figure~\ref{fig:solution} illustrates the profiles.

	We first recall the AKNS hierarchy recursion used in the Lax pair \eqref{eq:laxxt}. For a fundamental matrix normalized at $\Lambda=\infty$ so that $\mathbf L_0=\boldsymbol\sigma_3$, set $\mathbf L=\mathbf\Psi\boldsymbol\sigma_3\mathbf\Psi^{-1}=\sum_{n=0}^{\infty}\mathbf L_n\Lambda^{-n}$, where the expansion is understood formally at $\Lambda=\infty$. Then $\mathbf L_x=[\mathbf X,\mathbf L]$ and $\mathbf L^2=\mathbb I$, where $[\mathbf A,\mathbf B]:=\mathbf A\mathbf B-\mathbf B\mathbf A$ denotes the matrix commutator. These identities give $\mathbf L_1=\ii\boldsymbol{\mathcal U}$ and
	\begin{equation} \label{eq:ln-matrix}
		\mathbf{L}_{n+1}^{\mathrm{off}}=\frac{\ii\boldsymbol{\sigma}_{3}}{2}\left(\partial_x\mathbf{L}_{n}^{\mathrm{off}}-\mathrm{ad}_{\boldsymbol{\mathcal{U}}}\mathbf{L}_n^{\mathrm{diag}}\right),\quad \partial_x\mathbf{L}_{n+1}^{\mathrm{diag}}=\mathrm{ad}_{\boldsymbol{\mathcal{U}}}\mathbf{L}_{n+1}^{\mathrm{off}},\quad  n\geq1,
	\end{equation}
	where $\mathrm{ad}_{\boldsymbol{\mathcal{U}}}=\left[\boldsymbol{\mathcal{U}},\cdot\right]$, and the superscripts $^\mathrm{off}$ and $^\mathrm{diag}$ denote the off-diagonal and diagonal parts of the matrix, respectively. Since $\mathbf{L}^2=\mathbb{I}$, we obtain $\mathbf{L}_{n+1}^{\mathrm{diag}}=-\frac{\boldsymbol{\sigma}_{3}}{2}\sum_{j=1}^{n}\left(\mathbf{L}_j\mathbf{L}_{n+1-j}\right)^{\mathrm{diag}}$ for $n\geq1$. For example,
	\[
	\mathbf L_2^{\mathrm{off}}=-\frac{\boldsymbol\sigma_3}{2}\boldsymbol{\mathcal U}_x,
	\quad
	\mathbf L_3^{\mathrm{off}}=-\frac{\ii}{4}
	\left(\boldsymbol{\mathcal U}_{xx}-2\boldsymbol{\mathcal U}^3\right);
	\]
	all higher coefficients follow from the same recursion.
		If $\mathbf{L}=\mathbf{L}(\Lambda;x,t_n)$ also satisfies $\mathbf{L}_{t_n}=\left[\mathbf{T}_n,\mathbf{L}\right]$, where $\mathbf{T}_n=-\ii\sum_{j=0}^{n}\mathbf{L}_j\Lambda^{n-j}$ for $n\geq0$, the compatibility condition for the Lax pair $\mathbf{\Psi}_x=\mathbf{X}\mathbf{\Psi}$ and $\mathbf{\Psi}_{t_n}=\mathbf{T}_n\mathbf{\Psi}$ implies the related $n$th flow equation $\boldsymbol{\mathcal{U}}_{t_n}=-2\boldsymbol{\sigma}_{3}\mathbf{L}_{n+1}^{\mathrm{off}}$. For the commuting AKNS hierarchy flows, define the combined evolution by  $\partial_{\widetilde t_m}:=\sum_{n=0}^{m}\kappa_{m,n}\gamma_n\partial_{t_n}$, and take $\widetilde{\mathbf T}_m=\sum_{n=0}^m \kappa_{m,n}\gamma_n\mathbf T_n$, with $\kappa_{m,n},\gamma_n\in\C$. The resulting mixed-flow equation is $\boldsymbol{\mathcal U}_{\tilde t_m}=-2\boldsymbol\sigma_3\sum_{n=0}^m \kappa_{m,n}\gamma_n\mathbf L_{n+1}^{\mathrm{off}}$.

	We next use the squared-eigenfunction construction to relate the AKNS hierarchy to the linearized Hirota equation, study the modulational instability (MI) of the plane-wave background, and construct solutions on a nonzero background by the Darboux transformation. MI, also known as the Benjamin--Feir instability, describes the growth of small plane-wave perturbations \cite{MI_2012,MI_2009}. Linear stability analysis relates the MI spectrum to the resulting localized waves \cite{MI_2016,MI_2019}. Let $\mathbf\Psi$ be an FMS of \eqref{eq:laxxt}, written as
	\begin{equation*} 
		\mathbf{\Psi}\left(\Lambda;x,t\right)= \left(\psi_{ij}(\Lambda)\right)_{i,j=1,2}=\left(\mathbf{\Psi}_1(\Lambda),\mathbf{\Psi}_2(\Lambda) \right).
	\end{equation*}
	Set $\mathbf G=\mathbf\Psi^\dagger(\Lambda^*)\mathbf\Psi(\Lambda)$. Differentiation gives $\mathbf G_x=\mathbf G_t=0$ by the reduction symmetries of the two Lax matrices, $\mathbf X^\dagger(\Lambda^*)=-\mathbf X(\Lambda)$ and $\mathbf T^\dagger(\Lambda^*)=-\mathbf T(\Lambda)$.
		Since $\mathbf{X}$ and $\mathbf{T}$ are traceless, $\mathrm{det}~\mathbf{\Psi}\left(\Lambda;x,t\right)=\mathrm{det}~\mathbf{\Psi}\left(\Lambda;0,0\right)$ by the Abel theorem. We choose the FMS so that its initial matrix satisfies
	\begin{equation} \label{initial matrix condition}
		\mathbf{\Psi}^{\dagger}\left(\Lambda^*;0,0\right)\mathbf{\Psi}\left(\Lambda;0,0\right)=\left(\mathrm{det}~\mathbf{\Psi}\left(\Lambda;0,0\right)\right)\mathbb{I}.
	\end{equation}
	With this choice, $\psi_{21}(\Lambda)=-\psi_{12}^*(\Lambda^*),~\psi_{22}(\Lambda)=\psi_{11}^*(\Lambda^*)$. The squared eigenfunction matrices are defined as
	\begin{equation*}
		\mathbf{F}_1\left(\mathbf{\Psi}\right)(\Lambda)=\mathbf{\Psi}_1(\Lambda)\mathbf{\Psi}_2^{\dagger}\left(\Lambda^*\right),\quad \mathbf{F}_{-1}\left(\mathbf{\Psi}\right)(\Lambda)=\mathbf{\Psi}_2(\Lambda)\mathbf{\Psi}_1^{\dagger}\left(\Lambda^*\right).
	\end{equation*}
	These matrices satisfy the symmetry $\mathbf{F}_1\left(\mathbf{\Psi}\right)(\Lambda)=\left(\mathbf{F}_{-1}\left(\mathbf{\Psi}\right)\left(\Lambda^*\right)\right)^{\dagger}$ and the stationary zero-curvature equations
	\begin{equation} \label{eq:stationary-zero-curvature-eq}
		\mathbf{F}_{x}=\left[\mathbf{X}\left(\Lambda;\boldsymbol{\mathcal{U}}\right),\mathbf{F}\right],\quad \mathbf{F}_{t}=\left[\mathbf{T}\left(\Lambda;\boldsymbol{\mathcal{U}}\right),\mathbf{F}\right],\quad \mathbf{F}=\mathbf{F}\left(\Lambda;x,t\right)=\left(f_{ij}\right)_{i,j=1,2}.
	\end{equation}
	By Lemma~1 of \cite{Stability_vector_soliton_2027}, if $\mathbf{F}=\mathbf{F}(\Lambda;x,t)$ satisfies the stationary zero-curvature equation $\mathbf{F}_{x}=\left[\mathbf{X},\mathbf{F}\right]$, then
	\begin{equation} \label{eq:tnf}
		\left[\mathbf{T}_n,\mathbf{F}\right]=-\frac{\delta\mathbf{L}_{n+1}}{\delta\boldsymbol{\mathcal{U}}}\left(\mathrm{ad}_{\boldsymbol{\sigma}_{3}}\mathbf{F}\right),\quad  n\geq0,
	\end{equation}
	where $\mathbf{T}_n=-\ii\sum_{j=0}^{n}\mathbf{L}_j\Lambda^{n-j}$. The variation of the matrix-valued function $\mathbf{L}_{n}$ is the operator
	\begin{equation} \label{eq:variation-ln-uv}
		\frac{\dd}{\dd\varepsilon}\mathbf{L}_{n}\left(\boldsymbol{\mathcal{U}}+\varepsilon\boldsymbol{\mathcal{W}}\right)\bigg|_{\varepsilon=0}=\frac{\delta\mathbf{L}_{n}}{\delta\boldsymbol{\mathcal{U}}}\boldsymbol{\mathcal{W}},\quad \boldsymbol{\mathcal{W}}=\left(
		\begin{array}{cc}
			0 & w_1\\
			w_2 & 0\\
		\end{array} \right).
	\end{equation}
	From \eqref{eq:tnf}, we have
	\begin{equation*}
		\mathbf{F}_t=\left[\mathbf{T},\mathbf{F}\right]=\sum_{n=0}^{3}\kappa_{n}\left[\mathbf{T}_n,\mathbf{F}\right]=-\sum_{n=0}^{3}\kappa_{n}\frac{\delta\mathbf{L}_{n+1}}{\delta\boldsymbol{\mathcal{U}}}\left(\mathrm{ad}_{\boldsymbol{\sigma}_{3}}\mathbf{F}\right).
	\end{equation*}
	Applying $\mathrm{ad}_{\boldsymbol{\sigma}_{3}}$ to both sides shows that $\boldsymbol{\sigma}_{3}\mathbf{F}^{\mathrm{off}}$ solves the following linearized problem associated with the Hirota equation \eqref{eq:hirotau}:
	\begin{equation} \label{eq:linearized-problem-eq}
		\partial_t\left(\boldsymbol{\sigma}_{3}\mathbf{F}^{\mathrm{off}}\right)=-2\boldsymbol{\sigma}_{3}\sum_{n=0}^{3}\kappa_{n}\frac{\delta\mathbf{L}_{n+1}^{\mathrm{off}}}{\delta\boldsymbol{\mathcal{U}}}\left(\boldsymbol{\sigma}_{3}\mathbf{F}^{\mathrm{off}}\right).
	\end{equation}
	Define the squared eigenfunctions as
	\begin{equation*}
		\begin{aligned}
			\mathbf{f}_1\left(\mathbf{\Psi}\right)(\Lambda)=\begin{pmatrix}
				\psi_{11}(\Lambda)\psi_{22}^*\left(\Lambda^*\right)\\
				\psi_{21}(\Lambda)\psi_{12}^*\left(\Lambda^*\right)\\
			\end{pmatrix},\quad \mathbf{f}_{-1}\left(\mathbf{\Psi}\right)(\Lambda)=\begin{pmatrix}
				\psi_{12}(\Lambda)\psi_{21}^*\left(\Lambda^*\right)\\
				\psi_{22}(\Lambda)\psi_{11}^*\left(\Lambda^*\right)\\
			\end{pmatrix},
		\end{aligned}
	\end{equation*}
	with the symmetry $\mathbf{f}_1\left(\mathbf{\Psi}\right)(\Lambda)=\boldsymbol{\sigma}_{1}\left(\mathbf{f}_{-1}\left(\mathbf{\Psi}\right)(\Lambda^*)\right)^*$, where $\boldsymbol{\sigma}_{1}$ is the first Pauli matrix.
	
	\subsection{Construction of W-shaped solitons and periodic waves} \label{subsec:solution-construction}

	For $u=a$, system \eqref{eq:laxxt} has the FMS
	\begin{equation} \label{eq:fmsxt}
		\mathbf{\Psi}^{[0]}\left(\Lambda;x,t\right)=\mathbf{Z}(\Lambda)\ee^{\ii\,\Theta\left(\Lambda;x,t\right)\boldsymbol{\sigma}_{3}},
	\end{equation}
	where
	\begin{equation} \label{eq:background-spectral-quantities}
		\begin{aligned}
			\mathbf{Z}(\Lambda)&=\left(
			\begin{array}{cc}
				z & -\frac{\ii a}{z}\\
				-\frac{\ii a}{z} & z\\
			\end{array} \right),\quad z=\sqrt{k+\Lambda},\quad k= k(\Lambda)=\sqrt{\Lambda^2+a^2},\\
			\Theta\left(\Lambda;x,t\right)&=-k\left(x+\left(2\alpha\left(\Lambda-b\right)+\beta\left(4\Lambda^2-6b\Lambda+3b^2-2a^2\right)\right)t\right).
		\end{aligned}
	\end{equation}
	The branch of $k$ is chosen on the spectral curve so that $k(\Lambda)=\Lambda+\mathcal O(\Lambda^{-1}),~\Lambda\to\infty$. Put $\boldsymbol{\mathcal A}:=\boldsymbol{\mathcal U}(a)$.
	The matrix $\mathbf Z$ diagonalizes both background Lax matrices;
	in particular $\mathbf X(\Lambda;\boldsymbol{\mathcal A})
	=\mathbf Z(-\ii k\boldsymbol\sigma_3)\mathbf Z^{-1}$.
	Near the positive real $\Lambda$-axis, choose the branches with $k,z>0$ for $\Lambda>0$. There $\mathbf Z^\dagger(\Lambda^*)\mathbf Z(\Lambda)=2k\mathbb I=(\det\mathbf Z)\mathbb I$, so \eqref{initial matrix condition} holds. On this chart, the squared-eigenfunction matrices are $\mathbf\Psi E_{12}\operatorname{adj}\mathbf\Psi$ and $\mathbf\Psi E_{21}\operatorname{adj}\mathbf\Psi$, where $E_{ij}$ are matrix units and $\operatorname{adj}$ is the adjugate. These algebraic expressions continue along the spectral curve and satisfy \eqref{eq:stationary-zero-curvature-eq} throughout by analytic continuation.
	
	For comparison with the dressed waves, linearize \eqref{eq:hirotau}
	at $u=a$ by writing $u=a+m$:
	\begin{equation} \label{eq:linearized-hirota}
		\begin{aligned}
			\ii m_t&+\alpha\left(m_{xx}+2\ii bm_x+2a^2\left(m+m^*\right)\right)\\
			&+\ii\beta\left(m_{xxx}+3\ii bm_{xx}+3\left(2a^2-b^2\right)m_x+6\ii a^2b\left(m+m^*\right)\right)=0.
		\end{aligned}
	\end{equation}
	Let $\mathcal J\check{\mathcal L}$ denote the generator of
	\eqref{eq:linearized-hirota} in the doubled variables $(m,m^*)$.
	Applying \eqref{eq:linearized-problem-eq} to $\mathbf\Psi^{[0]}$
	gives the separated squared eigenfunctions
		\begin{equation*}
		\begin{aligned}
			\mathbf{m}_{\pm1}\left(\Lambda;x,t\right)&=\mathbf{M}_{\pm1}\left(\Lambda;x\right)\ee^{\pm\check{\Omega}t},\quad \check{\Omega}=-2\ii k\left(2\alpha\left(\Lambda-b\right)+\beta\left(4\Lambda^2-6b\Lambda+3b^2-2a^2\right)\right),\\
			\mathbf{M}_1\left(\Lambda;x\right)&=\begin{pmatrix}
				z^2\\
				\frac{a^2}{z^2}\\
			\end{pmatrix}\ee^{-2\ii kx},\quad \mathbf{M}_{-1}\left(\Lambda;x\right)=\begin{pmatrix}
				\frac{a^2}{z^2}\\
				z^2\\
			\end{pmatrix}\ee^{2\ii kx}.
		\end{aligned}
	\end{equation*}
	The frequencies $\mp2k$ are real precisely for
	$\Lambda\in\R\cup\Sigma_{\mathrm c}$, where
	$\Sigma_{\mathrm c}=[-\ii a,\ii a]$ and $\Lambda_{\mathrm c}=\ii a$.
	On the real axis $\check\Omega$ is imaginary; on $\Lambda=\ii y$,
	$|y|<a$, the sheet $k=\sqrt{a^2-y^2}$ gives
	$\operatorname{Re}\check\Omega=4ky(\alpha-3\beta b)$.
	Thus the resonant background has no exponentially growing Fourier mode.

	For the one-fold transform, take $\Lambda_1=\ii a\sin\eta_{1I}$,
	$0<\eta_{1I}<\pi/2$. For $c_0=c_{0R}+\ii c_{0I}$, the constant and
	dressing vectors in \eqref{eq:bt} are
	\[
	\mathbf c_1=\exp(c_0\mathbf X(\Lambda_1;\boldsymbol{\mathcal A}))(1,1)^\top,
	\quad \mathbf y_1=\mathbf Z\exp(\ii\Theta\boldsymbol\sigma_3)\mathbf Z^{-1}\mathbf c_1 .
	\]
	With the output sign chosen by the symmetry $u\mapsto-u$, this gives the
	Akhmediev breather \cite{Solution_2010,Solution_2012}; its branch-point
	limit is the rational wave \cite{Solution_2020,LiuYangZhaoYang2015}.
	At $b=\alpha/(3\beta)$ and $c_{0R}=0$, direct substitution gives
	\eqref{eq:periodic-wave}, and its limit as $\Lambda_1\to\ii a$ gives
	\eqref{eq:w-shaped-soliton}. The real parameter $c_{0I}=\operatorname{Im}c_0$ in the constant vector $\mathbf c_1$
	remains free in both profiles.
	
	For the two-fold transform at resonance, choose both constant vectors
	$(1,1)^\top$. In the coordinates \eqref{eq:w-shaped-coordinate-transform}
	write $k=a\varepsilon$, $r=\sqrt{1-\varepsilon^2}$,
	$\Lambda=\ii a r$, and $s=\zeta+4k^2\tau$. Since
	$\mathbf X^2=-k^2\mathbb I$, the components of
	$\mathbf y=\exp(s\mathbf X)(1,1)^\top$ are
	\[
	 y_{1,2}(\varepsilon)=\cos(ks)\ \pm\ a(1+r)\,\frac{\sin(ks)}{k}.
	\]
	For real $\varepsilon_j$ near zero with distinct squares, set
	$D_n=\det[K_n(\varepsilon_i,\varepsilon_j)]_{i,j=1}^2$.
	The kernels are
	\[
	 K_0(e,h)=-\frac{\mathbf y(e)^\top\mathbf y(h)}
	                    {2(r(e)+r(h))},\quad
	 K_1(e,h)=K_0(e,h)-y_1(h)y_2(e).
	\]
	To see that the quotient defines actual solutions before coalescence, write
	$B_{ij}=K_0(\varepsilon_i,\varepsilon_j)$, $r_j=r(\varepsilon_j)$
	and $h_\ell=(y_\ell(\varepsilon_1),y_\ell(\varepsilon_2))^\top$.
	Then $-2B$ is the Gram matrix of
	$\lambda\mapsto\ee^{-r_j\lambda}\mathbf y(\varepsilon_j)$ on $(0,\infty)$.
	These vectors are independent: the positive decay rates are distinct and
	the exponential defining each $\mathbf y(\varepsilon_j)$ is invertible.
	The matrix $\mathbf N$ in \eqref{eq:darboux-matrix} equals
	$-4\operatorname{diag}(r_1,r_2)B$. Thus \eqref{eq:bt} and the
	rank-one determinant identity give
	\[
	u^{[2]}=a(1-h_1^\top B^{-1}h_2)
	=a\,\frac{\det(B-h_2h_1^\top)}{\det B}=aD_1/D_0 .
	\]
	A row and a column divided difference remove
	$(\varepsilon_2^2-\varepsilon_1^2)^2$ from each determinant.
	Because $K_j$ is analytic in $p=e^2$, $q=h^2$, its reduced determinant
	at $p=q=0$ is $\Delta_j=(K_j\partial_p\partial_qK_j-
	\partial_pK_j\,\partial_qK_j)|_{0,0}$. With
	$\widetilde X=2a\zeta$ and $\widetilde T=48a^3\tau$, substitution gives
	\begin{align*}
	576\Delta_0&=(3\widetilde X-2\widetilde T-\widetilde X^3)^2
	                         +9(1+\widetilde X^2)^2,\\
	576(\Delta_1-\Delta_0)&=12(3-\widetilde X^4-6\widetilde X^2+
	                                           4\widetilde X\widetilde T).
	\end{align*}
	In particular, $\Delta_0>0$. On every compact $(\zeta,\tau)$-set the
	reduced denominator is therefore bounded away from zero for all parameters
	sufficiently near coalescence. The divided differences of the analytic kernels
	extend jointly with $(\zeta,\tau)$, so the quotient converges there with
	all derivatives. In particular, the limit solves \eqref{eq:hirota-comoving}.
	Relabelling $(\zeta,\tau)$ as $(x,t)$ identifies the trajectory used below:
	\begin{equation}\label{eq:second-order-w-gardner-transform}
	u_{\mathrm{Ws}}^{[2]}(x,t)=a\,\Delta_1/\Delta_0
	        =a+w_a(x,t)=\check u_0^{[2]}(x,t),
	\end{equation}
	where $w_a$ is \eqref{eq:gardner-rational-solution} with $A=a$.
	
	\subsection{Variational characteristics}\label{subsec:variational-characteristics}
	Ling and Su~\cite{Stability_vector_soliton_2027} construct stationary
	linear combinations of conserved quantities for vector multi-solitons
	of coupled NLS and mKdV equations on zero background. In the scalar
	nonzero-background problem of Theorem~\ref{thm:variational-characteristics},
	the discrete parameters are accompanied by the factor $k(\Lambda)$.
	More precisely, for $m\ge2N+1$, expand at the chosen infinity:
	\begin{equation}\label{eq:variational-coefficients}
	\begin{aligned}
	\mathcal P_m^{(N)}(\Lambda)
	 &=\Lambda^{m-2N-1}k(\Lambda)
	   \prod_{j=1}^N(\Lambda-\Lambda_j)(\Lambda-\Lambda_j^*)
	   =\sum_{n=0}^m\widehat\kappa_{m,n}^{(N)}\Lambda^n+O(\Lambda^{-1}),\\
	\kappa_{m,n}^{(N)}&=(-1)^n2^{m-n}\widehat\kappa_{m,n}^{(N)} .
	\end{aligned}
	\end{equation}
	The coefficients are real by conjugation symmetry.
	We identify the resulting local gradients first on periodic variations
	and then, for integrable renormalized densities, on compactly supported
	variations on the line. For $N=1$, the first two orders give
	\begin{equation*}
		\begin{aligned}
			\kappa_{3,0}^{\left(1\right)}&=-8a^2\Lambda_{1,R},\quad \kappa_{3,1}^{\left(1\right)}=-2a^2-4|\Lambda_1|^2,\quad \kappa_{3,2}^{\left(1\right)}=-4\Lambda_{1,R},\quad \kappa_{3,3}^{\left(1\right)}=-1,\\
			\kappa_{4,0}^{\left(1\right)}&=8a^2|\Lambda_1|^2-2a^4,\quad \kappa_{4,n}^{\left(1\right)}=-\kappa_{3,n-1}^{\left(1\right)},\quad 1\leq n\leq4.
		\end{aligned}
	\end{equation*}

	For the one-node periodic wave,
	$\Lambda_1=\ii a\sin\eta_{1I}$ and its basic wavenumber is
	$2\kappa=2a\cos\eta_{1I}$. Put
	\[
	E_a=\widetilde{\mathcal H}_2+2a^2\widetilde{\mathcal H}_0,\quad
	F_a=\widetilde{\mathcal H}_4+6a^2\widetilde{\mathcal H}_2+6a^4\widetilde{\mathcal H}_0 .
	\]
	The coefficients above give $\widetilde{\mathcal I}_4=F_a-(2\kappa)^2E_a$,
	and Theorem~\ref{thm:variational-characteristics} shows that the one-node
	periodic Hirota wave is a critical point of this functional.
	To compare with the NLS normalization, take $a=1/\sqrt{2}$ and set
	$v=\sqrt{2}\,u$. Then $4E_a(u)=E(v)$ and $4F_a(u)=F(v)$ in the notation
	of \cite[Eqs.~(1.5)--(1.6)]{breather_2019}. Thus, with $\alpha_{\rm AB}=2\kappa$,
	the normalized functional $4\widetilde{\mathcal I}_4(u)$ coincides with
	$F(v)-\alpha_{\rm AB}^2E(v)$. In the NLS setting, Alejo, Fanelli, and
	Mu\~noz \cite[Theorem~1.2]{breather_2019} proved that each time slice
	of the Akhmediev breather is a critical point of this functional.
	For the periodic Hirota wave, criticality alone does not give the sharp
	distance bound in Theorem~\ref{thm:complex-interior-orbital-control};
	that estimate uses the functional augmented by quadratic penalties for
	the mass and momentum deviations.

	Let $(\psi_{11},\psi_{21})^{\top}$ be a vector solution of the Lax system~\eqref{eq:laxxt} and set $\Gamma=\psi_{21}/\psi_{11}$. Then $\Gamma$ satisfies the Riccati equation
	\begin{equation} \label{eq:riccati}
		\Gamma_{x}=-u\Gamma^2+2\ii\Lambda\Gamma-u^{*}.
	\end{equation}
	Substituting $\Gamma=\sum_{n\ge1}\Gamma^{(n)}(2\ii\Lambda)^{-n}$
	gives $\Gamma^{(1)}=u^*$, $\Gamma^{(2)}=u_x^*$ and the recursion
	\[
	\Gamma^{(n+1)}=\partial_x\Gamma^{(n)}
	+u\sum_{j=1}^{n-1}\Gamma^{(j)}\Gamma^{(n-j)},\quad n\ge2.
	\]
		Based on the FMS \eqref{eq:fmsxt}, there exists a function $f\left(\Lambda;x,t\right)$ such that $\psi_{11}=z\ee^{\ii\,\Theta+f}$. From \eqref{eq:laxxt}, we have $\left(\mathrm{ln}~\psi_{11}\right)_{x}=u\Gamma-\ii\Lambda$, which implies that $f_{x}=u\Gamma+\ii\left(k-\Lambda\right)$. Expand $k$ as
	\begin{equation*}
		k=\Lambda+\sum_{n=1}^{\infty}d_n\left(2\ii\Lambda\right)^{-n},\quad d_{2n-1}=\frac{a^{2n}}{n!}\left(2\ii\right)^{2n-1}\prod\limits_{j=0}^{n-1}\left(\frac{1}{2}-j\right),\quad d_{2n}=0,\quad n\geq1,
	\end{equation*}
	where $d_1=\ii a^2,~d_3=\ii a^4,~d_5=2\ii a^6$.
	For smooth solutions, comparing coefficients in $f_{xt}=f_{tx}$
	gives a local conservation law for each renormalized density. On a
	periodic cell, the two boundary fluxes cancel. On the line, the integral
	is conserved provided the density is in $L^1(\R)$ at each time and the
	net outward flux through $\{-R,R\}$, integrated over any compact time
	interval in the lifespan, tends to zero as $R\to\infty$. The condition
	$u\to a$ alone does not even imply integrability: for
	$u=a+(1+x^2)^{-3/8}$, the mass density $|u|^2-a^2$ is not in $L^1(\R)$.
	With these distinctions, define for $n\ge1$
	\begin{equation} \label{eq:hn-conserved-quantities}
		\mathcal{H}_{n-1}:=\frac{\ii^{n-1}}{2}\int_{\R}\left(u\Gamma^{\left(n\right)}+\ii d_n\right)\dd x,\quad \widetilde{\mathcal H}_{n-1}:=\frac{\ii^{n-1}}{2}\int_{\mathbb T_P}\left(u\Gamma^{\left(n\right)}+\ii d_n\right)\dd x,\quad n\ge1.
	\end{equation}
	For the real-line functional $\mathcal H_{n-1}$, take a smooth profile $u$ with $u-a\in H^s(\R;\C)$ for sufficiently large $s$ and $u\Gamma^{(n)}+\ii d_n\in L^1(\R)$. For $n\ge1$, the periodic functional $\widetilde{\mathcal H}_{n-1}$ is well defined on $H^{n-1}_{\mathrm{per}}(\mathbb T_P;\C)$.
	
	\begin{proof}[Proof of Theorem~\ref{thm:variational-characteristics}]
		For $u=a$, we have the FMS $\mathbf{\Psi}^{[0]}=\mathbf{Z}\ee^{\ii\,\Theta\boldsymbol{\sigma}_{3}}$. The corresponding matrix $\mathbf L$ defined above is
		\begin{equation}\label{eq:background-formal-resolvent}
			\mathbf{L}^{[0]}=\mathbf{Z}\boldsymbol{\sigma}_{3}\mathbf{Z}^{-1}=\frac{\ii}{k}\mathbf{X}\left(\Lambda;\boldsymbol{\mathcal{A}}\right).
		\end{equation}
		First take an actual dressing before any constant phase rotation.
		For distinct-node data, let $\mathbf D^{[\ell]}$ be the matrix in
		\eqref{eq:darboux-matrix}; for a chain of one-fold transformations
		take the ordered product of its factors. The FMS and its associated matrix are
		\begin{equation*}
			\mathbf\Psi^{[\ell]}=\mathbf D^{[\ell]}\mathbf Z\ee^{\ii\,\Theta\boldsymbol\sigma_3},
			\quad
			\mathbf L^{[\ell]}=\mathbf D^{[\ell]}\mathbf L^{[0]}\left(\mathbf D^{[\ell]}\right)^{-1}
			=\sum_{r=0}^{\infty}\mathbf L_r^{[\ell]}\Lambda^{-r},
		\end{equation*}
		and
		\begin{equation*}
			\mathbf L_x^{[\ell]}=[\mathbf X^{[\ell]},\mathbf L^{[\ell]}],
			\quad
			\mathbf X^{[\ell]}=-\ii\Lambda\boldsymbol\sigma_3+\boldsymbol{\mathcal U}^{[\ell]}.
		\end{equation*}
		To keep track of pole orders, put
		$A_\ell=\prod_{j=1}^{\ell}(\Lambda-\Lambda_j)$ and
		$B_\ell=\prod_{j=1}^{\ell}(\Lambda-\Lambda_j^*)$.
		For distinct-node data, \eqref{eq:darboux-matrix} and its reduction
		symmetry make $B_\ell\mathbf D^{[\ell]}$ and
		$A_\ell(\mathbf D^{[\ell]})^{-1}$ matrix polynomials of degree
		at most $\ell$. For a chain, let $P_j=y_jy_j^\dagger/(y_j^\dagger y_j)$,
		where $y_j$ is the Lax solution for the preceding potential at $\Lambda_j$.
		The one-fold formula and $P_j^2=P_j$ give
		\[
		E_j=I-P_j+\frac{\Lambda-\Lambda_j}{\Lambda-\Lambda_j^*}P_j,\quad
		E_j^{-1}=I-P_j+\frac{\Lambda-\Lambda_j^*}{\Lambda-\Lambda_j}P_j.
		\]
		In $\mathbf D^{[\ell]}=E_\ell\cdots E_1$ and its inverse,
		one scalar denominator per factor suffices, even at coincident nodes.
		The same two polynomial bounds follow without any independence
		assumption at a multiple pole. By \eqref{eq:background-formal-resolvent},
		\[
		\mathcal P_m^{(N)}\mathbf L^{[\ell]}
		=\Lambda^{m-2N-1}\!\!\prod_{j=\ell+1}^{N}
		(\Lambda-\Lambda_j)(\Lambda-\Lambda_j^*)\,
		(B_\ell\mathbf D^{[\ell]})\,\ii\mathbf X(\Lambda;\boldsymbol{\mathcal A})\,
		\big(A_\ell(\mathbf D^{[\ell]})^{-1}\big).
		\]
		The right-hand side is a matrix polynomial with leading term
		$\Lambda^m\boldsymbol\sigma_3$: the background square root has
		cancelled before the pole count. Define
		\begin{equation*}
			\widehat{\mathbf L}_n^{[\ell]}:=\sum_{j=0}^{n}\mathbf L_j^{[\ell]}\Lambda^{n-j}.
		\end{equation*}
		Since $\mathcal P_m^{(N)}\mathbf L^{[\ell]}$ has no negative powers of $\Lambda$, taking the nonnegative-power part of the product of the Laurent expansions gives the exact identity
		\begin{equation*}
			\mathcal P_m^{\left(N\right)}\mathbf L^{[\ell]}
			=\sum_{n=0}^{m}\widehat\kappa_{m,n}^{\left(N\right)}\widehat{\mathbf L}_n^{[\ell]}.
		\end{equation*}
		The identity $(\mathcal P_m^{(N)}\mathbf L^{[\ell]})_x=[\mathbf X^{[\ell]},\mathcal P_m^{(N)}\mathbf L^{[\ell]}]$ gives
		\begin{equation*}
			\sum_{n=0}^{m}\widehat\kappa_{m,n}^{\left(N\right)}
			\left(-\widehat{\mathbf L}_{n,x}^{[\ell]}
			+[\mathbf X^{[\ell]},\widehat{\mathbf L}_n^{[\ell]}]\right)=\mathbf0.
		\end{equation*}
		The AKNS recursion \eqref{eq:ln-matrix} cancels the positive
	powers in the commutator, leaving
	\[
	-\widehat{\mathbf L}_{n,x}^{[\ell]}
	+[\mathbf X^{[\ell]},\widehat{\mathbf L}_n^{[\ell]}]
	=-\mathbf L_{n,x}^{[\ell]}+[\boldsymbol{\mathcal U}^{[\ell]},\mathbf L_n^{[\ell]}]
	=2\ii\boldsymbol\sigma_3(\mathbf L_{n+1}^{[\ell]})^{\mathrm{off}}.
	\]
			Consequently,
		\begin{equation}\label{eq:lode-theorem-nine}
			\sum_{n=0}^{m}\widehat\kappa_{m,n}^{\left(N\right)}
			\left(\mathbf L_{n+1}^{[\ell]}\right)^{\mathrm{off}}=\mathbf0,
			\quad 1\leq \ell\leq N.
		\end{equation}
		This local identity also covers the two extensions in the statement.
		Constant phase rotation conjugates $\boldsymbol{\mathcal U}$ and each
		$\mathbf L_j$ by the same constant diagonal unitary matrix.
		By \eqref{eq:ln-matrix} and the algebraic diagonal recursion following it,
		$(\mathbf L_{n+1})^{\mathrm{off}}$ is a differential polynomial
		of order at most $n$. The coefficients
		$\widehat\kappa_{m,n}^{(N)}$ are continuous in the nodes by
		\eqref{eq:variational-coefficients}. Thus $C^m_{\rm loc}$ convergence
		passes \eqref{eq:lode-theorem-nine} to the limit pointwise; no
		convergence of a full-line integral, nor existence of a limit
		for arbitrary formal multiple-pole data, is asserted.
		
		We next relate \eqref{eq:lode-theorem-nine} to the variational gradients. Let $v\in C_c^\infty(\R;\C)$ in the real-line case and let $v$ be a smooth $2PX$-periodic function in the periodic case. Define
		\begin{equation}\label{eq:su2-variation}
			\delta\mathbf L:=\frac{\dd}{\dd\varepsilon}\mathbf{L}\left(\boldsymbol{\mathcal{U}}+\varepsilon\boldsymbol{\mathcal{V}}\right)\bigg|_{\varepsilon=0},\quad\boldsymbol{\mathcal V}=\left(
			\begin{array}{cc}
				0 & v\\
				-v^{*} & 0\\
			\end{array} \right),
		\end{equation}
		and set $\mathbf J=\frac12(\delta\mathbf L)\mathbf L$. Linearizing $\mathbf L^2=\mathbb I$ and $\mathbf L_x=[\mathbf X,\mathbf L]$, and using the Jacobi identity in the second relation, gives
		\begin{equation*}
			[\mathbf J,\mathbf L]=\delta\mathbf L,
			\quad
			[\mathbf J_x+[\mathbf J,\mathbf X]-\boldsymbol{\mathcal V},\mathbf L]=\mathbf0.
		\end{equation*}
		Since $\mathbf L$ is traceless and $\mathbf L^2=\mathbb I$, its formal centralizer is spanned by $\mathbb I$ and $\mathbf L$. Hence $\mathrm{Tr}(\mathbf L_\Lambda)=\mathrm{Tr}(\mathbf L\mathbf L_\Lambda)=0$ and the second identity above imply
		\begin{equation*}
			\mathrm{Tr}\left(\left(\mathbf J_x+[\mathbf J,\mathbf X]-\boldsymbol{\mathcal V}\right)\mathbf L_\Lambda\right)=0.
		\end{equation*}
		Using $(\mathbf L_\Lambda)_x=[\mathbf X_\Lambda,\mathbf L]+[\mathbf X,\mathbf L_\Lambda]$, $\mathbf X_\Lambda=-\ii\boldsymbol\sigma_3$, the product rule, and cyclicity of the trace, this reduces to
		\begin{equation}\label{eq:unified-local-akns-variation}
			-\ii\mathrm{Tr}\left(\delta\mathbf L\,\boldsymbol\sigma_3\right) =\mathrm{Tr}\left(\boldsymbol{\mathcal V}\mathbf L_\Lambda\right) -\partial_x\mathrm{Tr}\left(\mathbf J\mathbf L_\Lambda\right).
		\end{equation}
		For the periodic functional, define the matrix gradient by
		\begin{equation*}
			\delta\widetilde{\mathcal H}_n\left(\boldsymbol{\mathcal U}\right)[\boldsymbol{\mathcal V}]
			:=\frac{\dd}{\dd\varepsilon}\widetilde{\mathcal H}_n\left(\boldsymbol{\mathcal U}+\varepsilon\boldsymbol{\mathcal V}\right)\bigg|_{\varepsilon=0} =-\frac12\int_{\mathbb T_P}\mathrm{Tr}\!\left(\widetilde{\mathcal H}_n'\left(\boldsymbol{\mathcal U}\right)\boldsymbol{\mathcal V}\right)\dd x.
		\end{equation*}
		For the real-line functional, use the same convention with $\widetilde{\mathcal H}_n$ and $\mathbb T_P$ replaced by $\mathcal H_n$ and $\R$, respectively. In either case, the $(1,2)$ entry of the matrix gradient is the corresponding scalar gradient, while the $(2,1)$ entry is its negative complex conjugate.

		We justify the trace representation by a formal periodic
		diagonalization. Fix $T=2PX$ and a smooth $T$-periodic potential
		$u$. In the next argument, all series are formal Laurent series in
		$\Lambda^{-1}$ with smooth periodic coefficients; integration,
		differentiation in $x$ and $\Lambda$, and variation in $u$ are
		understood coefficientwise. In particular, convergence of these
		series and asymptotic estimates for exact Floquet multipliers are
		not required.

		Let $\Gamma=\mathcal O(\Lambda^{-1})$ be the unique formal
		solution of \eqref{eq:riccati} given by its recursion above, and
		let $\chi=\mathcal O(\Lambda^{-1})$ be the unique formal solution
		of
		\[
		\chi_x=u-2\ii\Lambda\chi+u^*\chi^2.
		\]
		Indeed, if $\chi=\sum_{n\geq1}\chi^{(n)}(2\ii\Lambda)^{-n}$,
		its coefficients are determined by
		\[
		\chi^{(1)}=u,\quad
		\chi^{(n+1)}=-\partial_x\chi^{(n)}
		  +u^*\sum_{j=1}^{n-1}\chi^{(j)}\chi^{(n-j)},\quad n\geq1,
		\]
		where the sum is empty for $n=1$. Both series therefore have
		local differential-polynomial coefficients and are periodic.
		Define
		\[
		\mathbf S=\begin{pmatrix}1&\chi\\\Gamma&1\end{pmatrix},
		\quad
		q_+=-\ii\Lambda+u\Gamma,\quad
		q_-=\ii\Lambda-u^*\chi.
		\]
		Since $\det\mathbf S=1-\chi\Gamma=1+\mathcal O(\Lambda^{-2})$,
		the matrix $\mathbf S$ is formally invertible. The two Riccati
		equations give the exact formal identity
		\begin{equation}\label{eq:formal-periodic-diagonalization}
		\mathbf D:=\mathbf S^{-1}\mathbf X\mathbf S
		             -\mathbf S^{-1}\mathbf S_x
		           =\operatorname{diag}(q_+,q_-).
		\end{equation}
		Consequently $\mathbf S\boldsymbol\sigma_3\mathbf S^{-1}$
		satisfies $\mathbf L_x=[\mathbf X,\mathbf L]$,
		$\mathbf L^2=\mathbb I$, and
		$\mathbf L=\boldsymbol\sigma_3+\mathcal O(\Lambda^{-1})$.
		These conditions uniquely determine a formal matrix series:
		if two such series first differ by $\mathbf E\Lambda^{-r}$,
		$r\geq1$, their commutator equations and their squares imply,
		respectively,
		\[
		[\boldsymbol\sigma_3,\mathbf E]=0,
		\quad
		\boldsymbol\sigma_3\mathbf E+\mathbf E\boldsymbol\sigma_3=0,
		\]
		so $\mathbf E=0$. Thus
		\begin{equation}\label{eq:formal-periodic-resolvent}
		\mathbf L=\mathbf S\boldsymbol\sigma_3\mathbf S^{-1}
		\end{equation}
		is precisely the normalized AKNS series used above, including
		the Laurent expansion of $\mathbf D^{[\ell]}\mathbf L^{[0]}(\mathbf D^{[\ell]})^{-1}$ when
		$u=u^{[\ell]}$.

		Define its formal logarithmic Floquet multiplier by
		\[
		\ell(\Lambda):=\int_{\mathbb T_P}q_+\,\dd x
		       =-\ii T\Lambda+\int_{\mathbb T_P}u\Gamma\,\dd x,
		\quad
		\rho_{\mathrm f}:=\ee^{-\ii T\Lambda}
		              \exp\!\left(\int_{\mathbb T_P}u\Gamma\,\dd x\right).
		\]
		Here $\rho_{\mathrm f}$ is an exponential formal symbol, with
		$\log\rho_{\mathrm f}$ defined to be $\ell$, rather than a
		chosen branch of an exact monodromy eigenvalue. This terminology
		follows directly from \eqref{eq:formal-periodic-diagonalization}:
		multiplying $\mathbf S(x)$ by the diagonal formal exponentials
		$\exp(\int_0^x q_\pm(s)\,\dd s)$ produces formal solutions
		of $\mathbf\Psi_x=\mathbf X\mathbf\Psi$. Their multipliers are
		$\rho_{\mathrm f}$ and $\rho_{\mathrm f}^{-1}$, because
		\[
		q_++q_-=-\partial_x\log\det\mathbf S,
		\quad
		\int_{\mathbb T_P}(q_++q_-)\,\dd x=0.
		\]
		The logarithm of $\det\mathbf S=1+\mathcal O(\Lambda^{-2})$
		is its uniquely defined formal power series and is periodic.
		With $k=(\Lambda^2+a^2)^{1/2}$ formally normalized by
		$k=\Lambda+\mathcal O(\Lambda^{-1})$, the definitions of the
		Riccati densities yield the identity
		\begin{equation}\label{eq:periodic-riccati-floquet-match}
		\ell+\ii Tk
		  =\int_{\mathbb T_P}\left(u\Gamma+\ii(k-\Lambda)\right)\dd x
		  =\sum_{n=1}^{\infty}(-1)^n2^{1-n}\ii
		            \widetilde{\mathcal H}_{n-1}(u)\Lambda^{-n}.
		\end{equation}

		To differentiate this identity in $\Lambda$ without invoking
		analytic Floquet asymptotics, put
		$\mathbf B=\mathbf S^{-1}\mathbf S_\Lambda$. Differentiating
		\eqref{eq:formal-periodic-diagonalization} gives
		\[
		\mathbf D_\Lambda
		  =\mathbf S^{-1}\mathbf X_\Lambda\mathbf S
		     +[\mathbf D,\mathbf B]-\mathbf B_x.
		\]
		Since $\mathbf D$ is diagonal and $\mathbf B$ is periodic,
		integration of the $(1,1)$ entry eliminates both the commutator
		and the total derivative. Using $\mathbf X_\Lambda=-\ii
		\boldsymbol\sigma_3$ and \eqref{eq:formal-periodic-resolvent},
		we obtain
		\[
		\partial_\Lambda\ell
		  =\int_{\mathbb T_P}
		       (\mathbf S^{-1}\mathbf X_\Lambda\mathbf S)_{11}\,\dd x
		  =-\frac{\ii}{2}\int_{\mathbb T_P}
		        \mathrm{Tr}(\boldsymbol\sigma_3\mathbf L)\,\dd x.
		\]
		In the last equality, we used
		$\mathrm{Tr}(\mathbf S^{-1}\boldsymbol\sigma_3\mathbf S)=0$.
		Moreover, \eqref{eq:background-formal-resolvent} gives
		$\frac12\mathrm{Tr}(\boldsymbol\sigma_3\mathbf L^{[0]})
		  =\Lambda/k=k'(\Lambda)$. Hence
		\begin{equation}\label{eq:periodic-floquet-trace-derivative}
		\partial_\Lambda(\ell+\ii Tk)
		  =-\frac{\ii}{2}\int_{\mathbb T_P}
		     \mathrm{Tr}\!\left(\boldsymbol\sigma_3
		              (\mathbf L-\mathbf L^{[0]})\right)\dd x.
		\end{equation}
		Comparison of the coefficients of $\Lambda^{-n-2}$ in this
		identity and in the derivative of
		\eqref{eq:periodic-riccati-floquet-match} proves
		\begin{equation}\label{eq:unified-trace-hamiltonian}
		\widetilde{\mathcal H}_n(u)
		  =\frac{(-1)^{n+1}2^{n-1}}{n+1}
		     \int_{\mathbb T_P}\mathrm{Tr}\!\left(
		       \boldsymbol\sigma_3
		       \big(\mathbf L_{n+2}(\boldsymbol{\mathcal U})
		            -\mathbf L_{n+2}(\boldsymbol{\mathcal A})\big)
		          \right)\dd x,\quad n\geq0.
		\end{equation}

		Finally, every coefficient in this argument is a local
		differential polynomial in $u,u^*$. For real $\varepsilon$ and
		smooth periodic $v$, substitution of $u+\varepsilon v$
		therefore permits coefficient extraction, $\partial_\Lambda$,
		integration over the fixed period, and $\partial_\varepsilon$
		to commute: each claimed coefficient identity involves only
		finitely many derivatives and products of smooth functions.
		Keep the background $a$ fixed under this variation. Taking
		the $\Lambda^{-n-2}$ coefficient of
		\eqref{eq:unified-local-akns-variation} and integrating over
		$\mathbb T_P$ gives
		\[
		\int_{\mathbb T_P}
		     \mathrm{Tr}(\delta\mathbf L_{n+2}\boldsymbol\sigma_3)\,\dd x
		  =-\ii(n+1)\int_{\mathbb T_P}
		     \mathrm{Tr}(\boldsymbol{\mathcal V}\mathbf L_{n+1})\,\dd x.
		\]
		Varying \eqref{eq:unified-trace-hamiltonian}, noting that
		$\boldsymbol{\mathcal V}$ is off diagonal, and using the
		matrix-gradient convention above now yields
		\begin{equation}\label{eq:delta-hn-delta-u}
		\widetilde{\mathcal H}_n'(\boldsymbol{\mathcal U})
		  =(-1)^{n+1}2^n\ii\mathbf L_{n+1}^{\mathrm{off}},
		  \quad n\geq0.
		\end{equation}

	For $v\in C_c^\infty(\R;\C)$ choose a period cell containing
	$\operatorname{supp}v$ in its interior and a smooth cutoff $\chi$
	supported there, equal to one near $\operatorname{supp}v$. Periodize
	$a+\chi(u-a)$ and $v$. By the Riccati recursion \eqref{eq:riccati}
	and \eqref{eq:ln-matrix}, the densities and the $\mathbf L_j$ are local
	differential polynomials. The density variation is supported where the two
	profiles agree to all orders; hence its real-line integral equals the
	periodic variation. In the pairing on the right of
	\eqref{eq:delta-hn-delta-u}, $\boldsymbol{\mathcal V}$ has the same
	support, so the periodic gradient there is the one evaluated at $u$.
	This proves, on compactly supported tests,
		\begin{equation}\label{eq:real-line-hierarchy-gradient}
			\mathcal H_n'\left(\boldsymbol{\mathcal U}\right)
			=\left(-1\right)^{n+1}2^n\ii
			\mathbf L_{n+1}^{\mathrm{off}}\left(\boldsymbol{\mathcal U}\right),\quad n\geq0.
		\end{equation}
		Finally, $\kappa_{m,n}^{(N)}=(-1)^n2^{m-n}\widehat\kappa_{m,n}^{(N)}$, together with \eqref{eq:lode-theorem-nine}, \eqref{eq:delta-hn-delta-u}, and \eqref{eq:real-line-hierarchy-gradient}, yields \eqref{eq:periodic-variational-characteristics} and \eqref{eq:variational-characteristics}.
	\end{proof}
	
	\section{Stability analysis of W-shaped solitons} \label{sec:w-shaped-soliton-stability}

	We work with the stationary profile
	\eqref{eq:w-shaped-stationary-profile} and normalized flow
	\eqref{eq:hirota-comoving}. The spectral and nonlinear notions of
	stability are those introduced in
	Subsection~\ref{subsec:intro-w-results}.

	We first consider the following Lax spectral problem associated with the W-shaped soliton:
	\begin{equation} \label{eq:lws-spectral-problem}
		\mathcal{L}_{\mathrm{Ws}}\mathbf{\Psi}\left(\Lambda;x,t\right)=\Lambda\mathbf{\Psi}\left(\Lambda;x,t\right),\quad \mathcal{L}_{\mathrm{Ws}}=\ii\boldsymbol{\sigma}_{3}\left(\partial_x-\boldsymbol{\mathcal{U}}(\check u_\theta)\right).
	\end{equation}
	This spectral problem \eqref{eq:lws-spectral-problem} admits the solution
	\begin{equation} \label{eq:wsfms}
		\mathbf{\Psi}^{[1]}\left(\Lambda;x,t\right)=\ii\left(\Lambda-\Lambda_{\mathrm{c}}^*\right)\boldsymbol\sigma_3\mathbf{D}^{[1]}\left(\Lambda;x,t\right)\mathbf{Z}(\Lambda)\ee^{\ii\,\Theta\left(\Lambda;x,t\right)\boldsymbol{\sigma}_{3}},\quad\Theta\left(\Lambda;x,t\right)=-k(\Lambda)\left(x+4k^2(\Lambda)t\right),
	\end{equation}
	where the Darboux matrix $\mathbf{D}^{[1]}$ is given by
	\begin{equation*}
		\mathbf{D}^{[1]}\left(\Lambda;x,t\right)=\mathbb{I}-\frac{\Lambda_{\mathrm{c}}-\Lambda_{\mathrm{c}}^{*}}{\Lambda-\Lambda_{\mathrm{c}}^{*}}\frac{|\mathbf{y}_1\rangle\langle\mathbf{y}_1|}{\langle\mathbf{y}_1|\mathbf{y}_1\rangle},\quad 
		|\mathbf{y}_1\rangle=\left(1+2ax+\ii\tan\theta,1-2ax-\ii\tan\theta\right)^{\top}.
	\end{equation*}
	For $\Lambda\notin\{\Lambda_{\mathrm c},\Lambda_{\mathrm c}^*\}$, \eqref{eq:wsfms} is a fundamental matrix of \eqref{eq:lws-spectral-problem}. Since the coefficient matrix of the Lax
	system is entire in $\Lambda$, the
	normalized fundamental matrix $\mathbf{\Psi}^{[1]}(\Lambda;x,t)\mathbf{\Psi}^{[1]}(\Lambda;0,t)^{-1}$ extends analytically to
	$\Lambda_{\mathrm c}$ and $\Lambda_{\mathrm c}^*$.
	
	\subsection{Spectral stability} \label{subsec:w-shaped-spectral-stability}

	To prove Theorem~\ref{thm:w-shaped-spectral-stability},
	we determine the full spectrum of the linearized generator.
	Linearization at $\check u_\theta$ with modes
	$w_1\ee^{\Omega t}+w_2^*\ee^{\Omega^*t}$ gives
	\begin{equation} \label{eq:jl-spectral-problem}
		\mathcal{J}\mathcal{L}\mathbf{W}=\Omega\mathbf{W},\quad \mathcal{L}=\left(
		\begin{array}{cc}
			\mathcal{L}_{1} & \mathcal{L}_{2}\\
			\mathcal{L}_{2}^* & \mathcal{L}_{1}^*\\
		\end{array} \right),\quad \mathbf{W}=\mathbf{W}(x)=\begin{pmatrix}
			w_1(x)\\
			w_2(x)\\
		\end{pmatrix},
	\end{equation}
	where $\mathcal{J}=-\ii\boldsymbol{\sigma}_{3}$ is a skew-adjoint operator, $\mathcal J\mathcal L:H^3(\R;\C^2)\to L^2(\R;\C^2)$, and
	\begin{equation*}
		\mathcal{L}_{1}=-\ii\partial^3_{x}-6\ii\left(|\check{u}_\theta|^2-a^2\right)\partial_{x}-6\ii\check{u}^*_\theta\check{u}_{\theta,x},\quad \mathcal{L}_{2}=-6\ii\check{u}_\theta\check{u}_{\theta,x}.
	\end{equation*}

	On the normalization chart specified after \eqref{eq:background-spectral-quantities}, the reductions of $\mathbf Z$ and $\mathbf D^{[1]}$ imply
	\eqref{initial matrix condition} for \eqref{eq:wsfms}.
	Applying the squared-eigenfunction identity
	\eqref{eq:linearized-problem-eq} in the moving coordinates gives
	\begin{equation} \label{eq:partial-t-jl}
		\partial_{t}\mathbf{w}_{\pm1}\left(\Lambda;x,t\right)=\mathcal{J}\mathcal{L}\mathbf{w}_{\pm1}\left(\Lambda;x,t\right),
	\end{equation}
	where the squared eigenfunctions are
	\begin{equation} \label{eq:wpm1}
		\begin{aligned}
			\mathbf{w}_{1}\left(\Lambda;x,t\right)&=-\begin{pmatrix}
				\left(k+\Lambda\right)\left(k-2\frac{\left(k-\Lambda\right)\left(1+\ii\tan\theta\right)-2\ii a^2x}{1+4a^2x^2+\tan^2\theta}\right)^2\\
				\left(k-\Lambda\right)\left(k-2\frac{\left(k+\Lambda\right)\left(1-\ii\tan\theta\right)+2\ii a^2x}{1+4a^2x^2+\tan^2\theta}\right)^2\\
			\end{pmatrix}\ee^{-2\ii k \left(x+4k^2t\right)},\\
			\mathbf{w}_{-1}\left(\Lambda;x,t\right)&=-\begin{pmatrix}
				\left(k-\Lambda\right)\left(k-2\frac{\left(k+\Lambda\right)\left(1+\ii\tan\theta\right)-2\ii a^2x}{1+4a^2x^2+\tan^2\theta}\right)^2\\
				\left(k+\Lambda\right)\left(k-2\frac{\left(k-\Lambda\right)\left(1-\ii\tan\theta\right)+2\ii a^2x}{1+4a^2x^2+\tan^2\theta}\right)^2\\
			\end{pmatrix}\ee^{2\ii k \left(x+4k^2t\right)}.
		\end{aligned}
	\end{equation}
	
	\begin{lemma} \label{lem:w-shaped-linearized-spectrum}
		The squared eigenfunctions $\mathbf{W}_{\pm1}\left(\Lambda;x\right)=\mathbf{w}_{\pm1}\left(\Lambda;x,0\right)$ satisfy the spectral problem
		\begin{equation} \label{eq:jl-spectral-problem-w}
			\mathcal{J}\mathcal{L}\mathbf{W}_{\pm1}\left(\Lambda;x\right)=\mp8\ii k^3\mathbf{W}_{\pm1}\left(\Lambda;x\right),
		\end{equation}
		and, together with their confluent limits at exceptional spectral values, form a fundamental system of \eqref{eq:jl-spectral-problem} for every $\Omega\in\C$. Moreover,
		\begin{equation*}
			\sigma\left(\mathcal{J}\mathcal{L}\right)=\sigma_{\mathrm{ess}}\left(\mathcal{J}\mathcal{L}\right)=\ii\R,\quad
			\sigma_{\mathrm{point}}\left(\mathcal{J}\mathcal{L}\right)=\left\{0\right\},
		\end{equation*}
		where
		\begin{equation*}
				\begin{aligned}
			\sigma_{\mathrm{ess}}\left(\mathcal J\mathcal L\right)&:=\left\{\Omega\in\C:\mathcal J\mathcal L-\Omega\mathbb I\text{ is not Fredholm of index zero}\right\},\\
					\sigma_{\mathrm{point}}\left(\mathcal J\mathcal L\right)&:=\left\{\Omega\in\C:\exists\,\mathbf0\ne\mathbf W\in H^3(\R;\C^2),~\mathcal J\mathcal L\mathbf W=\Omega\mathbf W\right\}.
				\end{aligned}
		\end{equation*}
	\end{lemma}
	
	\begin{proof}
		The temporal factor
		$\mathbf w_{\pm1}=\mathbf W_{\pm1}\ee^{\mp8\ii k^3t}$
		and \eqref{eq:partial-t-jl} give \eqref{eq:jl-spectral-problem-w}.
		The spectral problem is equivalent to
		\begin{equation} \label{eq:w-ode-system}
			\begin{pmatrix}
				\mathbf{W}\\
				\mathbf{W}_{x}\\
				\mathbf{W}_{xx}\\
			\end{pmatrix}_{x}=\left(
			\begin{array}{ccc}
				\mathbf{0} & \mathbb{I} & \mathbf{0}\\
				\mathbf{0} & \mathbf{0} & \mathbb{I}\\
				\mathbf{A}-\Omega\mathbb I & \mathbf{B} & \mathbf{0}\\
			\end{array} \right)\begin{pmatrix}
				\mathbf{W}\\
				\mathbf{W}_{x}\\
				\mathbf{W}_{xx}\\
			\end{pmatrix},\quad \mathbf{A}=-6\left(
			\begin{array}{cc}
				\check{u}^*_\theta\check{u}_{\theta,x} & \check{u}_\theta\check{u}_{\theta,x}\\
				\check{u}^*_\theta\check{u}^*_{\theta,x} & \check{u}_\theta\check{u}_{\theta,x}^*\\
			\end{array} \right),
		\end{equation}
		and $\mathbf{B}=-6\left(|\check{u}_\theta|^2-a^2\right)\mathbb{I}$. Introduce the spectral curve
		\begin{equation}\label{eq:lax-spectral-curve}
			\mathcal R:=\left\{\left(\Lambda,k\right)\in\C^2:k^2=\Lambda^2+a^2\right\}.
		\end{equation}
		For generic $\Omega\in\C$, the substitution $\nu:=-2\ii k$ transforms $-8\ii k^3=\Omega$ into $\nu^3+\Omega=0$. Let $\nu_1,\nu_2,\nu_3$ be its distinct roots and, for each $j=1,2,3$, take the two points with common $k$-coordinate
		\begin{equation}\label{eq:lax-two-point-lifting}
			k_j:=\frac{\ii\nu_j}{2},\quad\Lambda_{j,\pm}:=\pm\sqrt{k_j^2-a^2},\quad
			\mathfrak p_{j,\pm}:=\left(\Lambda_{j,\pm},k_j\right)\in\mathcal R.
		\end{equation}
		Then $-8\ii k_j^3=\Omega$, so $\mathbf W_{j,\pm}(x):=\mathbf W_1(\mathfrak p_{j,\pm};x)$ gives six solutions of \eqref{eq:jl-spectral-problem} at $\Omega$. Let $\mathbf F_3(\Omega;x)$ be the solution matrix whose columns are $(\mathbf W_{j,\pm},\partial_x\mathbf W_{j,\pm},\partial_x^2\mathbf W_{j,\pm})^\top$ with the order $(1,+)$, $(1,-)$, $(2,+)$, $(2,-)$, $(3,+)$, $(3,-)$.
		
		The coefficient matrix in \eqref{eq:w-ode-system} has zero trace, so Abel's identity makes $\det\mathbf F_3(\Omega;x)$ independent of $x$. By \eqref{eq:wpm1}, as $x\to\pm\infty$,
		\begin{equation*}
			\partial_x^r\mathbf W_{j,\pm}(x)
			=\ee^{\nu_jx}\left(\nu_j^rV_{j,\pm}+\mathcal O\left(|x|^{-1}\right)\right),\quad 0\le r\le2,
		\end{equation*}
		where the leading coefficient vectors are $V_{j,\pm}:=-k_j^2(k_j+\Lambda_{j,\pm},k_j-\Lambda_{j,\pm})^\top$. Moreover, $\det(V_{j,+},V_{j,-})=4k_j^5\Lambda_{j,+}$. Since $\nu_1+\nu_2+\nu_3=0$, the exponential factors cancel in the determinant. Taking $x\to+\infty$, subtracting each negative-branch column from its corresponding positive-branch column, and then ordering the rows by component gives
		\begin{equation*}
			\det\mathbf F_3\left(\Omega;x\right)
			=\left(\prod_{j=1}^3 4k_j^5\Lambda_{j,+}\right)
			\prod_{1\le j<\ell\le3}\left(\nu_\ell-\nu_j\right)^2.
		\end{equation*}
		Hence the six solutions $\mathbf W_{j,\pm}$ form a fundamental system whenever $\Omega\notin\{0,\pm8\ii a^3\}$. At every $\Omega_0\in\{0,\pm8\ii a^3\}$, the coefficient matrix in \eqref{eq:w-ode-system} is entire in $\Omega$. Analytic dependence for linear ordinary differential equations (ODEs) therefore extends the normalized fundamental matrix $\mathbf F_3(\Omega;x)\mathbf F_3(\Omega;0)^{-1}$ analytically to $\Omega_0$. Its six columns at $\Omega_0$ are linearly independent confluent limits of suitable spectral-parameter-dependent linear combinations of the squared eigenfunctions in \eqref{eq:wpm1}. Thus these squared eigenfunctions and their confluent limits span the full six-dimensional solution space of \eqref{eq:jl-spectral-problem} for every $\Omega\in\C$.
		
		By \eqref{eq:w-ode-system}, $\mathcal J\mathcal L=-\partial_x^3\mathbb I+\mathbf B(x)\partial_x+\mathbf A(x)$, where $\mathbf A$ and $\mathbf B$ are bounded and vanish at infinity. Standard interpolation shows that the graph norm of $\mathcal J\mathcal L$ is equivalent to the $H^3$ norm, so $\mathcal J\mathcal L$ is a closed operator on $L^2$ with domain $H^3$. Moreover, the Rellich compactness theorem on bounded intervals, together with the decay of $\mathbf A$ and $\mathbf B$ at infinity, shows that $\mathbf B\partial_x+\mathbf A$ is compact from $H^3$ to $L^2$. The Weyl essential-spectrum theorem therefore gives $\sigma_{\mathrm{ess}}\left(\mathcal J\mathcal L\right)=\sigma_{\mathrm{ess}}(-\partial_x^3\mathbb I)=\ii\R$.
		
		For $\Omega\notin\{0,\pm8\ii a^3\}$, $\det(V_{j,+},V_{j,-})\neq0$, so no nontrivial combination of the two solutions with exponential factor $\ee^{\nu_jx}$ can cancel its leading term. Such a combination grows at $+\infty$ if $\operatorname{Re}\nu_j>0$, grows at $-\infty$ if $\operatorname{Re}\nu_j<0$, and has a nondecaying oscillatory leading term if $\operatorname{Re}\nu_j=0$. Distinct exponents cannot cancel one another either. When their real parts agree, their imaginary parts are distinct, and no nontrivial finite sum of the corresponding exponentials decays at that infinity. At $\Omega_0=-8\ii k_0^3$, where $k_0=\pm a$, the two Lax points merge at $\Lambda=0$. Since $k'(0)=0$ and $\Omega'(0)=0$, both $\mathbf W_1(0;x)$ and $\left.(\partial_\Lambda\mathbf W_1)\right|_{\Lambda=0}$ solve the spectral problem at $\Omega_0$, and the derivative introduces no $x\ee^{-2\ii k_0x}$ term. Their far-field leading coefficient vectors are $-k_0^3(1,1)^\top$ and $-k_0^2(1,-1)^\top$, whose determinant is $-2k_0^5\ne0$. The exponent $\nu_0=-2\ii k_0\in\ii\R$, whereas $\nu_\pm=(\ii\pm\sqrt3)k_0$ have nonzero real parts. Together with the preceding asymptotics, this excludes nonzero $L^2$ eigenfunctions at $\Omega_0$. Hence $\mathcal J\mathcal L$ has no nonzero point spectrum. At $\Omega=0$, direct substitution of $\Lambda_{\mathrm c}$ and $\Lambda_{\mathrm c}^*$ into \eqref{eq:wpm1} gives two nonzero eigenfunctions $\mathbf W_1(\Lambda_{\mathrm c};x)$ and $\mathbf W_1(\Lambda_{\mathrm c}^*;x)$ that are $\mathcal O(|x|^{-2})$ and whose derivatives through order three have integrable decay, so both belong to $H^3$. Therefore $\sigma_{\mathrm{point}}(\mathcal J\mathcal L)=\{0\}$. 
		
		Thus zero is an embedded eigenvalue. Off $\ii\R$,
		$\mathcal J\mathcal L-\Omega\mathbb I$ is Fredholm of index zero
		with trivial kernel, hence is surjective and boundedly invertible.
		This proves the asserted spectral identities.
	\end{proof}

	\begin{proof}[Proof of Theorem~\ref{thm:w-shaped-spectral-stability}]
		By Lemma~\ref{lem:w-shaped-linearized-spectrum} it remains to identify the zero eigenspace.
		Put $A=a\cos\theta$, $B=a\sin\theta$, $m=m_A$ and
		$K=-\partial_x^2-6(2Am+m^2)$ on $H^2(\R)$.
		On the real perturbation space, write $v=\ee^{\ii\theta}(p+\ii q)$ with $p,q$ real.
		Since $|\check u_\theta|^2-a^2=2Am+m^2$ and
		$\operatorname{Re}(\check u_\theta^*v)=(A+m)p-Bq$,
		linearization of \eqref{eq:hirota-comoving} gives
		\[
		   p_t=(Kp)_x+12Bm' q,\quad q_t=Kq_x .
		\]
		The map $(p,q)\mapsto(\ee^{\ii\theta}(p+\ii q),\ee^{-\ii\theta}(p-\ii q))^\top$
		is invertible also for complex $p,q$, giving precisely the complexified problem.

		The explicit profile satisfies $m''+6Am^2+2m^3=0$, hence
		$Km'=0$ and $K\partial_A m_A=6m^2$. Moreover, $\ker K=\operatorname{span}_{\C}\{m'\}$:
		the Wronskian of any $H^2$ solution of $Ky=0$ and $m'$ is constant and vanishes
		at infinity, since both functions and their first derivatives tend to zero.
		For a zero mode $(p,q)\in H^3$, $Kq_x=0$ now gives $q=c m$,
		the integration constant vanishing by square integrability.
		The first equation then gives $Kp=-6Bc\,m^2$ (again $Kp,m^2\in L^2$).
		Consequently
		\[
		   (p,q)=d(m',0)+c(-B\partial_A m_A,m),\quad c,d\in\C .
		\]
		Both displayed modes belong to $H^3$ and are independent since $m$ and $m'$ are
		not identically zero. They lift to the translation and shape tangents,
		respectively, since $\partial_\theta A=-B$.
	\end{proof}
	
	\subsection{Variational and spectral criteria}
	\label{subsec:w-shaped-variational-and-spectral-criteria}
	\begin{prop}\label{prop:w-shaped-variational-characterizations}
		For every $N\ge1$, $\mathcal I'_{2N+1}(\check u_\theta)
		=\mathcal I'_{2N+2}(\check u_\theta)=0$ against compactly supported smooth variations.
	\end{prop}
	Indeed, in Theorem~\ref{thm:variational-characteristics}
	set $\ell=1$ and $\Lambda_1=\cdots=\Lambda_N=\ii a$. Since
	$(\Lambda-\ii a)(\Lambda+\ii a)=k^2$, the two lowest spectral factors
	are $k^{2N+1}$ and $\Lambda k^{2N+1}$; their Laurent coefficients are
	given in Appendix~\ref{app:hierarchy-variational-calculations}, \eqref{eq:kappa-ij}.

	For $N=1$, the actions are $\mathcal I_3=-\mathcal H_3-6a^2\mathcal H_1$
	and $\mathcal I_4=\mathcal H_4+6a^2\mathcal H_2+6a^4\mathcal H_0$,
	with renormalized integrals (when finite)
	\begin{equation*}
		\begin{aligned}
			\mathcal{H}_{0}&=\frac{1}{2}\int_{\R}\left(|u|^2-a^2\right)\dd x,\quad \mathcal{H}_{1}=\frac{\ii}{2}\int_{\R}u u^{*}_{x}\dd x,\\
			\mathcal{H}_{2}&=\frac{1}{2}\int_{\R}\left(|u_x|^2-|u|^4+a^4\right)\dd x,\quad \mathcal{H}_{3}=\frac{\ii}{2}\int_{\R}\left(u_xu_{xx}^*+3|u|^2u_xu^*\right)\dd x,\\
			\mathcal{H}_{4}&=\frac{1}{2}\int_{\R}\left(|u_{xx}|^2-8|uu_x|^2-\left(u_xu^*\right)^2-\left(uu_x^*\right)^2+2|u|^6-2a^6\right)\dd x.
		\end{aligned}
	\end{equation*}
	The local Hessians, also used on the torus, are
	\begin{equation*}
		\begin{aligned}
			\mathcal{H}_{0}''\left(u\right)&=1,\quad \mathcal{H}_{1}''\left(u\right)=-\ii\partial_x,\quad \mathcal{H}_{2}''\left(u\right)=-\partial_x^2-4|u|^2-2u^2\cdot^*,\\
			\mathcal{H}_{3}''\left(u\right)&=\ii\partial_x^3+6\ii|u|^2\partial_x+6\ii u^*u_x+6\ii uu_x\cdot^*,\\
			\mathcal{H}_{4}''\left(u\right)&=\partial_x^4+8|u|^2\partial_x^2+4\left(uu^*_x+3u^*u_x\right)\partial_x+4uu^*_{xx}+8u^*u_{xx}+4|u_x|^2\\
			&\quad+18|u|^4+2u^2\partial_x^2\cdot^*+4uu_x\partial_x\cdot^*+2\left(4uu_{xx}+3u_x^2+6|u|^2u^2\right)\cdot^*.
		\end{aligned}
	\end{equation*}
	Here $\cdot^*$ denotes conjugation of the variation. On the real Hilbert space
	\begin{equation}\label{eq:real-hessian-phase-space}
		\mathbb X:=\left\{\iota(v):=\left(v,v^*\right)^\top:v\in L^2(\R;\C)\right\},
	\end{equation}
	we lift each real Hessian by
	$\mathcal L_n\iota(v)=\iota(\mathcal I_n''(\check u_\theta)v)$, initially
	for $v\in C_c^\infty$ and with the real vector pairing on $\R$.
	The complexification of $\mathcal L_3$ is precisely the matrix in
	\eqref{eq:jl-spectral-problem}. Appendix~\ref{app:hierarchy-variational-calculations}
	proves self-adjointness on the $H^n$ domain and computes the essential
	spectrum at every order; in particular, for $n=3,4$ these spectra are
	$\R$ and $[-4a^4,\infty)$, respectively.
	
	Differentiating $\mathcal I_n'(\check u_\theta)=0$ in translation
	and $\theta$ gives
	$\operatorname{span}_{\R}\{\iota(\partial_x\check u_\theta),
	\iota(\partial_\theta\check u_\theta)\}\subseteq\ker\mathcal L_n$,
	$n=3,4$. For $n=3$ this is an equality on the real space:
	$\mathcal J$ is invertible, and restricting the kernel in Theorem~\ref{thm:w-shaped-spectral-stability}
	to $\mathbb X$ selects the real span of the two tangents.
	Nevertheless, the negative essential spectrum makes the
	negative subspace infinite dimensional, so finitely many symmetry
	or conservation constraints cannot yield the coercivity required
	by the finite-index theory of Grillakis, Shatah, and Strauss \cite{Stability_1987,Stability_1990}.
	This obstruction concerns the displayed actions and is not itself
	a nonlinear instability criterion. Nor does the shared stationary
	wave transfer growth from the auxiliary generator
	$\mathcal J\mathcal L_4$ to the Hirota generator $\mathcal J\mathcal L_3$.
	We therefore prove nonlinear departure directly.

	\subsection{Unweighted orbital instability of W-shaped solitons}
	\label{subsec:unweighted-orbital-instability}

	We prove Theorem~\ref{thm:unweighted-orbital-instability}.
	The following Cauchy theory fixes the flow in
	Definition~\ref{def:unweighted-orbital-stability}, with
	perturbations measured from an arbitrary member of
	$\mathcal M_{\rm Ws}$.
	
	\begin{prop}
		\label{prop:unweighted-fixed-profile-flow}
		Let $s\ge4$ be an integer. For every $|\theta|<\frac{\pi}{2}$, $\gamma_0\in\R$, and $v_0\in H^s(\R;\C)$, the Hirota equation \eqref{eq:hirota-comoving} with initial datum $u_0=\mathcal T(\gamma_0)(\check u_\theta+v_0)$ has a unique maximal solution in the affine space $a+H^s(\R;\C)$. More precisely, the perturbation
		\begin{equation*}
			v(t):=\mathcal T\left(-\gamma_0\right)u(t)-\check u_\theta
			\in C\left(\left(-T_-,T_+\right);H^s\right)
			\cap C^1\left(\left(-T_-,T_+\right);H^{s-3}\right),
		\end{equation*}
		where $(-T_-,T_+)$ is its maximal lifespan. Here $\gamma_0$ is fixed in time and $v(0)=v_0$. At either finite endpoint, the following blow-up alternative holds, with the limit taken from within $(-T_-,T_+)$:
		\begin{equation*}
			T_\pm<\infty\quad\Longrightarrow\quad
			\limsup_{t\to\pm T_\pm}\|v(t)\|_{H^s}=\infty.
		\end{equation*}
		The solution depends continuously on the initial perturbation in $H^s$ on every compact subinterval of its lifespan.
	\end{prop}

	Appendix~\ref{app:affine-flow-results} proves the
	preceding local existence result. For the instability theorem, we use the
	second rational Gardner solution: Eq.~(20) of
	\cite{Pelinovsky_Grimshaw_1997} agrees with the expression below when
	their $q$ is set to $A$; see also
	\cite[Example~5.4, Eqs.~(5.9)--(5.10)]{Pelinovsky_1998_rational}.
	For $A>0$, our normalization of the reduced equation and its polynomial is
	\begin{equation}\label{eq:gardner-reduced-equation}
	w_t+w_{xxx}+12Aww_x+6w^2w_x=0,
	\end{equation}
	\begin{equation}\label{eq:gardner-rational-polynomial}
		p_A\left(x,t\right):=\left(Ax+\frac{\ii}{2}\right)^3+12A^3t+\frac{\ii}{2},
	\end{equation}
	giving the trajectory
	\begin{equation}
		\label{eq:gardner-rational-solution}
		w_A\left(x,t\right):=2\operatorname{Im}\left(\partial_x\ln p_A\left(x,t\right)\right) =\frac{12A\left(3-24A^2x^2+384A^4tx-16A^4x^4\right)} {4A^2\left(3x-48A^2t-4A^2x^3\right)^2+9\left(1+4A^2x^2\right)^2}.
	\end{equation}
	The transformation formula \eqref{eq:second-order-w-gardner-transform} gives the solution
	$a+w_a$ of \eqref{eq:hirota-comoving}. With $\lambda=A/a$, the polynomial
	satisfies $p_A(x,t)=p_a(\lambda x,\lambda^3t)$, so
	$w_A(x,t)=\lambda w_a(\lambda x,\lambda^3t)$ solves \eqref{eq:gardner-reduced-equation}.
	Since $\operatorname{Im}p_A=\frac32 A^2x^2+\frac38>0$, the rational formula
	is smooth; for bounded $t$ its spatial derivatives of order $j$ are
	$O(\langle x\rangle^{-2-j})$, also after any fixed number of time derivatives.
	Thus $w_A\in C^\infty(\R;H^r)$ for every $r\ge0$. For real $w$, we have
	$|a+\ee^{\ii\theta}w|^2-a^2=2a\cos\theta\,w+w^2$. Consequently, with $A=a\cos\theta$,
	\begin{equation}\label{eq:rational-solution-hirota-solution}
	\check u_\theta^{[2]}(x,t):=a+\ee^{\ii\theta}w_A(x,t)
	\end{equation}
	is the global solution for its datum by Proposition~\ref{prop:unweighted-fixed-profile-flow}.
	In the same real slice, the stationary profile is $a+\ee^{\ii\theta}m_A$.

	\begin{lemma}
		\label{lem:gardner-sobolev-asymptotics}
		For every $A>0$ and integer $r\ge0$, there exist $C_{r,A}>0$ and $T_A>0$ such that, for every $T\ge T_A$, there is a $\gamma_{A,T}\in\R$ satisfying
		\begin{equation}
			\label{eq:gardner-global-sobolev-convergence}
			\left\|
			\mathcal T\left(-\gamma_{A,T}\right)w_A\left(
			\cdot,-T\right)
			-m_A
			\right\|_{H^r}
			\le
			C_{r,A}T^{-1/6}.
		\end{equation}
	\end{lemma}
	
	\begin{proof}
		Write $R=(12A^3T)^{1/3}$ and $\varpi=\ee^{2\pi\ii/3}$.
		The roots of $p_A(\cdot,-T)$ are
		$z_{A,j}=A^{-1}\bigl(\varpi^j(R^3-\ii/2)^{1/3}-\ii/2\bigr)$,
		$j=0,1,2$, with the principal cube root. Since
		$(R^3-\ii/2)^{1/3}=R-\ii/(6R^2)+O(R^{-5})$, their widths satisfy
		\begin{equation}\label{eq:gardner-roots-asymptotics}
		b_0=-1/(2A)+O_A(R^{-2}),\quad |b_1|,|b_2|\asymp_A R,\quad b_j:=\operatorname{Im}z_{A,j}.
		\end{equation}
		Logarithmic differentiation of the factored polynomial gives
		\begin{equation}\label{eq:gardner-pole-decomposition}
		w_A(x,-T)=\sum_{j=0}^2g_{b_j}(x-\operatorname{Re}z_{A,j}),
		\quad g_b(x):=\frac{2b}{x^2+b^2}.
		\end{equation}
		Here $g_{-1/(2A)}=m_A$. Near $b=-1/(2A)$ the derivatives
		$\partial_x^k\partial_b g_b$ are uniformly $O_{k,A}(\langle x\rangle^{-2-k})$;
		the mean-value estimate in $H^r$ thus gives
		$\|g_{b_0}-m_A\|_{H^r}\le C_{r,A}R^{-2}$.
		For the broad poles, rescaling $x=|b|y$ yields
		\begin{equation}\label{eq:lorentz-sobolev-scaling}
		\|\partial_x^k g_b\|_2=C_k|b|^{-k-1/2},\quad 0\le k\le r,
		\end{equation}
		and hence
		\begin{equation}\label{eq:broad-pole-estimate}
		\|g_{b_1}\|_{H^r}+\|g_{b_2}\|_{H^r}\le C_{r,A}R^{-1/2}.
		\end{equation}
		Take $\gamma_{A,T}=\operatorname{Re}z_{A,0}$. All real parts in
		\eqref{eq:gardner-pole-decomposition} act only by spatial translation,
		so the two bounds give \eqref{eq:gardner-global-sobolev-convergence}
		with $R^{-1/2}=O_A(T^{-1/6})$.
	\end{proof}

	We next separate this trajectory from every translated first-order profile at $t=0$.

	\begin{lemma}
		\label{lem:unweighted-full-family-separation}
		For every $|\theta|<\frac{\pi}{2}$ and $\widetilde{\gamma}\in\R$, the translated second-order rational W-shaped soliton $\check u^{[2]}_{\theta}$ in \eqref{eq:rational-solution-hirota-solution} satisfies
		\begin{equation}
			\label{eq:unweighted-full-family-lower-bound}
			d^0\left(
			\mathcal T\left(-\widetilde{\gamma}\right)\check u^{[2]}_{\theta}\left(\cdot,0\right),
			\mathcal M_{\mathrm{Ws}}
			\right)
			\ge
			c_{\rm sep}\left(\theta\right):=
			\cos\theta
			\sqrt{
				\frac{a\cos\theta}{2}}
			>0.
		\end{equation}
	\end{lemma}
	
	\begin{proof}
		Set $A=a\cos\theta$ and $y=Ax$. At $t=0$,
		\[
		\frac{w_A(x,0)}{A}-1=
		\frac{27-396y^2-240y^4-64y^6}{9+108y^2+48y^4+64y^6}.
		\]
		The numerator decreases with $y^2$, so its minimum on $|y|\le 1/4$
		is attained at $y=\pm1/4$ and equals
		\[
		27-\frac{396}{16}-\frac{240}{256}-\frac{64}{4096}
		=\frac{1728-1584-60-1}{64}=\frac{83}{64}>0.
		\]
		Thus $\operatorname{Re}(\check u^{[2]}_\theta-a)\ge A\cos\theta$
		on an interval of length $1/(2A)$, also after translating the interval and wave together.
		In contrast, for every $\vartheta$ and $\gamma$,
		\begin{equation}\label{eq:w-family-half-plane-property}
		\operatorname{Re}(\mathcal T(\gamma)\check u_\vartheta-a)
		=\cos\vartheta\,\mathcal T(\gamma)m_{a\cos\vartheta}\le0 .
		\end{equation}
		Integrating the squared difference on that interval and taking the infimum
		gives $d^0\ge A\cos\theta/\sqrt{2A}=c_{\rm sep}(\theta)$.
	\end{proof}

	\begin{figure}
		\centering
		\subfigure{
			\begin{overpic}[scale=0.54]{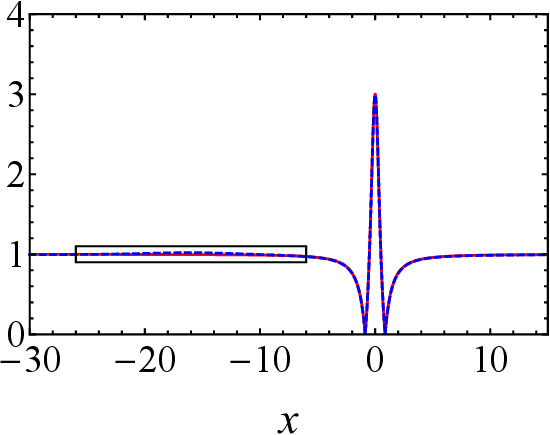}\put(7,68){\color{black}(a)}
		\end{overpic}}
		\subfigure{
			\begin{overpic}[scale=0.54]{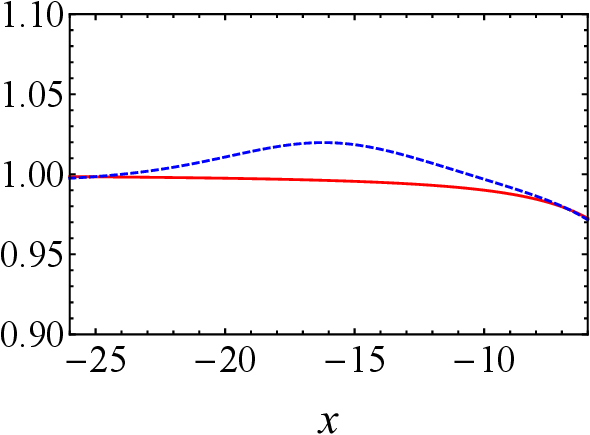}\put(13,64){\color{black}(b)}
		\end{overpic}}
		\subfigure{
			\begin{overpic}[scale=0.51]{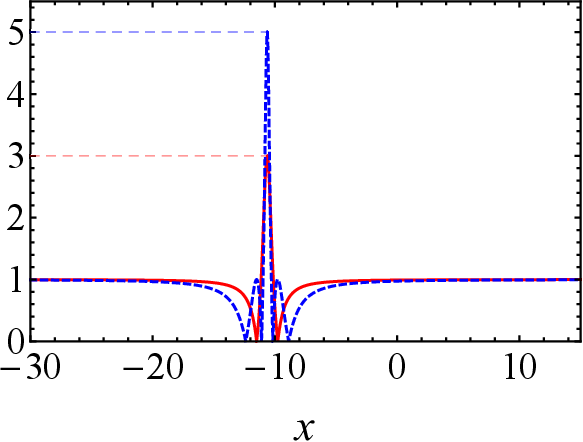}\put(7,68){\color{black}(c)}
		\end{overpic}}
		\caption{\small{Amplitude profiles of the first- (red solid curves) and second-order (blue dashed curves) rational W-shaped solitons for $a=1$, $\theta=0$, $T=100$, and $\gamma_{1,100}=\operatorname{Re}((1200-\ii/2)^{1/3})$. (a) Comparison of $\mathcal T(-\gamma_{1,100})\check u_0^{[2]}(x,-100)$ and $\check u_0(x)$. (b) Magnified view of the boxed region $x\in[-26,-6]$ in (a), showing the low-amplitude, long-wave component. (c) Comparison of $\mathcal T(-\gamma_{1,100})\check u_0^{[2]}(x,0)$ and $\mathcal T(-\gamma_{1,100})\check u_0(x)$.}}
		\label{fig:unweighted}
	\end{figure}

	Figure~\ref{fig:unweighted} illustrates the broad poles at $t=-100$ and the separation at $t=0$.

	\begin{proof}[Proof of Theorem~\ref{thm:unweighted-orbital-instability}]
		Fix $|\theta|<\pi/2$, set $A=a\cos\theta$, and let $T_n\to\infty$.
		With the translations of Lemma~\ref{lem:gardner-sobolev-asymptotics},
		define
		\[
		u_n(x,t):=\mathcal T(-\gamma_{A,T_n})
		\check u_\theta^{[2]}(x,t-T_n).
		\]
		For each $n$, $\gamma_{A,T_n}$ is independent of the evolution time $t$. Thus the fixed spatial translation introduces no extra transport term; $t=0$ and $t=T_n>0$ correspond to trajectory times $-T_n$ and $0$, respectively.
		The invariant-slice reduction gives global smooth solutions,
		and uniqueness identifies them with the maximal affine flow.
		Since
		$u_n(0)-\check u_\theta
		=\ee^{\ii\theta}(\mathcal T(-\gamma_{A,T_n})w_A(\cdot,-T_n)-m_A)$,
		the two preceding lemmas give
		\[
		\|u_n(0)-\check u_\theta\|_{H^s}
		\le C_{s,A}T_n^{-1/6}\to0,\quad
		d^s(u_n(T_n),\mathcal M_{\mathrm{Ws}})
		\ge d^0(u_n(T_n),\mathcal M_{\mathrm{Ws}})
		\ge c_{\rm sep}(\theta).
		\]
		This contradicts Definition~\ref{def:unweighted-orbital-stability}
		with $\varepsilon=c_{\rm sep}(\theta)/2$ and proves the result
		at every interior member of the family.
	\end{proof}

	\subsection{Fixed-fiber weighted orbital instability of W-shaped solitons}
	\label{subsec:weighted-fixed-fiber-instability}

	We prove Theorem~\ref{thm:weighted-orbital-instability}
	in the fixed fibers defined in
	Subsection~\ref{subsec:intro-w-results}.
	The rational comparison changes the leading tail:
	$w_A(x,t)=-3/(Ax^2)+O(x^{-4})$, whereas
	$m_A(x)=-1/(Ax^2)+O(x^{-4})$.
	It therefore does not give weighted-small perturbations.
	For fixed translations,
	\begin{equation}\label{eq:profile-tail-separation}
	\mathcal T(\gamma_1)\check u_\theta-
	\mathcal T(\gamma_2)\check u_\vartheta
	=-\frac{\ii(\tan\theta-\tan\vartheta)}{ax^2}
	+O(|x|^{-3}).
	\end{equation}
	When $\theta=\vartheta$, all derivatives of the profile
	difference decay as $O(|x|^{-3-j})$; when $\theta\ne\vartheta$,
	its weighted $L^2$ norm is infinite. This verifies that the
	fibers $\mathfrak F_\theta$ are pairwise disjoint and each
	contains every translate of its reference profile.

	The exact trajectory above changes the leading algebraic tail
	and is inadmissible in $\mathfrak F_{\theta_0}$. We instead construct
	weighted-small data on $\mathcal H_0=0$ with $\mathcal G<0$ and use
	a relative virial identity. The required fixed-fiber flow is as follows.

	\begin{prop} \label{prop:verified-weighted-flow}
		Let $s\ge4$ be an integer and fix $|\theta_0|<\frac{\pi}{2}$. For every $\gamma_0\in\R$ and $v_0\in H^{s,2}(\R;\C)$, the Hirota equation \eqref{eq:hirota-comoving} with initial datum $u_0=\mathcal{T}(\gamma_0)(\check{u}_{\theta_0}+v_0)$ has a unique maximal solution on the fixed fiber $\mathfrak F_{\theta_0}$. More precisely, the perturbation
		\begin{equation*}
			v(t):=\mathcal T\left(-\gamma_0\right)u(t)-\check u_{\theta_0}\in C\left(\left(-T_-,T_+\right);H^{s,2}\right)
			\cap C^1\left(\left(-T_-,T_+\right);H^{s-3}\right),
		\end{equation*}
		where $(-T_-,T_+)$ is its maximal lifespan. Here $\gamma_0$ is fixed in time and $v(0)=v_0$. At either finite endpoint, the following blow-up alternative holds, with the limit taken from within $(-T_-,T_+)$:
		\begin{equation} \label{eq:weighted-blowup-alternative}
			T_\pm<\infty\quad\Longrightarrow\quad\limsup_{t\to\pm T_\pm}\|v(t)\|_{H^{s,2}}=\infty.
		\end{equation}
		The solution depends continuously on the initial perturbation in $H^{s,2}$ on every compact subinterval of its lifespan.
	\end{prop}
	
	The proof is in Appendix~\ref{app:affine-flow-results}.
	The mass flux selects $\mathcal G=\mathcal H_2+2a^2\mathcal H_0$:
	the constraint $\mathcal H_0=0$ removes the moving-coordinate
	contribution, and $\mathcal G<0$ fixes the virial slope.

	\begin{lemma} \label{lem:weighted-conservation-and-flux}
		Fix an integer $s\ge4$ and $|\theta_0|<\frac{\pi}{2}$, and let $u(t)$ be the maximal solution given by Proposition~\ref{prop:verified-weighted-flow}, with lifespan $(-T_-,T_+)$. Then
		\begin{equation} \label{eq:direct-weighted-conservation-laws}
			\mathcal H_0\left(u(t)\right)=\mathcal H_0\left(u_0\right),\quad
			\mathcal G\left(u(t)\right)=\mathcal G\left(u_0\right).
		\end{equation}
		Moreover, $\rho:=|u|^2-a^2$ and $\mathscr J(u):=2\operatorname{Re}(u^*u_{xx})-|u_x|^2+3\rho^2$ belong to $C((-T_-,T_+);L^1(\R))$ and satisfy the local conservation law
		\begin{equation} \label{eq:direct-local-mass-law}
			\rho_t+\mathscr J_x\left(u\right)=0
			\quad\text{in }\mathcal D'\left(\R\times\left(-T_-,T_+\right)\right),
		\end{equation}
		and the flux identity
		\begin{equation} \label{eq:direct-integrated-flux}
			\frac12\int_{\R}\mathscr J\left(u(t)\right)\dd x
			=-3\mathcal G\left(u(t)\right)=-3\mathcal G\left(u_0\right).
		\end{equation}
	\end{lemma}
	
	\begin{proof}
		
		Fix a compact interval $I\Subset(-T_-,T_+)$. By a fixed spatial translation, we may assume $\gamma_0=0$ and write $u=\check u_{\theta_0}+v$. By \eqref{eq:weighted-interpolation}, the Cauchy--Schwarz inequality, and Sobolev embedding,
		\begin{equation*}
			\|v\|_1+\|v_x\|_1+\|v_{xx}\|_1+\|v\|_\infty
			\le C\|v\|_{H^{s,2}}.
		\end{equation*}
		Since $\partial_x\check u_{\theta_0},\partial_x^2\check u_{\theta_0}\in L^1$, $\check u_{\theta_0}\in L^\infty$, and $|\check u_{\theta_0}|^2-a^2\in L^1\cap L^2$, standard product estimates show that
		\begin{equation*}
			v\longmapsto\left(\rho,\mathscr J(\check u_{\theta_0}+v)\right)
		\end{equation*}
		is locally Lipschitz from $H^{s,2}$ to $L^1(\R)\times L^1(\R)$. Hence $\rho,\mathscr J(u)\in C(I;L^1(\R))$, and $\mathcal H_0(u)$ and $\mathcal G(u)$ are well defined and continuous on the fixed fiber.
		
		Proposition~\ref{prop:verified-weighted-flow} gives $u-a\in C(I;H^s)$ and $u_t\in C(I;H^{s-3})$. Since $s\ge4$, the product rules and \eqref{eq:hirota-comoving} yield
		\begin{equation*}
			\rho_t=-2\operatorname{Re}\left(u^*u_{xxx}\right)-6\rho\rho_x
			=-\partial_x\mathscr J(u)
		\end{equation*}
		in distributions. Testing this relation against $\chi_R(x)=\chi(x/R)$, where $\chi\in C_c^\infty(\R)$ equals one near the origin, and using $\|\chi_R'\|_\infty\le C/R$ and $\mathscr J(u)\in L^1$ proves conservation of $\mathcal H_0$.
		
		Moreover, $u_x,\rho\in C^1(I;L^2)$. Differentiating $\mathcal G$ and using \eqref{eq:hirota-comoving} give
		\begin{equation*}
			\frac{\dd}{\dd t}\mathcal G\left(u(t)\right)=-\operatorname{Re}\int_{\R}\left(u_{xx}+2\rho u\right)^*u_t\dd x=\int_{\R}\left(\rho\rho_{xxx}+6\rho^2\rho_x\right)\dd x=0.
		\end{equation*}
		Here $\operatorname{Re}(u_{xx}^*u_{xxx})=\frac12\partial_x|u_{xx}|^2$ and $\rho_{xxx}=2\operatorname{Re}(u^*u_{xxx})+6\operatorname{Re}(u_x^*u_{xx})$. Since $\rho\in H^s\cap L^1$, both $\int_{\R}\rho\rho_{xxx}\dd x$ and $\int_{\R}\rho^2\rho_x\dd x$ vanish by integration by parts. Thus \eqref{eq:direct-weighted-conservation-laws} holds on $I$.
		
		Finally, $u^*u_x\in W^{1,1}(\R)$, and therefore
		\begin{equation*}
			\operatorname{Re}\int_{\R}u^*u_{xx}\dd x
			=-\int_{\R}|u_x|^2\dd x.
		\end{equation*}
		The definition of $\mathscr J$ now gives
		\begin{equation*}
			\frac12\int_{\R}\mathscr J\left(u(t)\right)\dd x
			=-3\mathcal G\left(u(t)\right)=-3\mathcal G\left(u_0\right).
		\end{equation*}
		Since $I$ is arbitrary, all the stated conclusions hold throughout $(-T_-,T_+)$.
		
	\end{proof}
	
	On an arbitrary fixed fiber, we now construct a negative direction satisfying the two linearized constraints and then correct it to satisfy $\mathcal H_0=0$ exactly.
	\begin{lemma} 
		\label{lem:constrained-negative-perturbations}
		Fix an integer $s\ge4$ and $|\theta_0|<\frac{\pi}{2}$. There exists an even function $h_{\theta_0}\in C_c^\infty(\R;\C)$ such that
		\begin{equation} \label{eq:direct-g-negative-direction}
			\delta\mathcal H_0(\check u_{\theta_0})[h_{\theta_0}]=0,\quad
			\delta\mathcal G(\check u_{\theta_0})[h_{\theta_0}]=0,\quad
			\delta^2\mathcal G(\check u_{\theta_0})[h_{\theta_0},h_{\theta_0}]<0.
		\end{equation}
		Moreover, for every sufficiently small $\varepsilon>0$, an even function $h_{\varepsilon,\theta_0}\in C_c^\infty(\R;\C)$ can be chosen so that
		\begin{equation*}
			\mathcal H_0(\check u_{\theta_0}+h_{\varepsilon,\theta_0})=0,\quad
			\mathcal G(\check u_{\theta_0}+h_{\varepsilon,\theta_0})<0,\quad
			\|h_{\varepsilon,\theta_0}\|_{H^{s,2}}=\mathcal O(\varepsilon).
		\end{equation*}
	\end{lemma}
	
	\begin{proof}
		Regard $C_c^\infty(\R;\C)$ as a real vector space. For $g$ in this space, differentiation with respect to a real parameter and integration by parts give
		\begin{equation*}
			\begin{aligned}
				\ell_0(g)&:=\delta\mathcal H_0(\check u_{\theta_0})[g]
				=\operatorname{Re}\int_{\R}\check u_{\theta_0}^*g\dd x,\\
				\ell_1(g)&:=\delta\mathcal G(\check u_{\theta_0})[g]
				=\left\langle K_{\theta_0},g\right\rangle_{L^2},\quad K_{\theta_0}:=-\partial_x^2\check u_{\theta_0}-2\rho_{\theta_0}\check u_{\theta_0},\quad \rho_{\theta_0}:=|\check u_{\theta_0}|^2-a^2.
			\end{aligned}
		\end{equation*}
		The second variation is the real quadratic form
		\begin{equation} \label{eq:general-g-hessian}
			\delta^2\mathcal G(\check u_{\theta_0})[g,g]
			=\int_{\R}\left( |g_x|^2-2\rho_{\theta_0}|g|^2 -4\left(\operatorname{Re}\left(\check u_{\theta_0}^*g\right)\right)^2
			\right)\dd x.
		\end{equation}
		
		Fix $0<\xi_0<2a$ and a nonzero real, even
		$\chi_{\rm p}\in C_c^\infty$. Take
		$f_R(x)=R^{-1/2}\chi_{\rm p}(x/R)\cos(\xi_0x)$.
		On real variations, \eqref{eq:general-g-hessian} is the form
		$\|g_x\|_2^2-4a^2\|g\|_2^2+\int q_{\theta_0}g^2$,
		where $q_{\theta_0}=6a^2-2|\check u_{\theta_0}|^2
		-4(\operatorname{Re}\check u_{\theta_0})^2=O(\langle x\rangle^{-2})$.
		Hence $|\int q_{\theta_0} f_R^2|\le \|q_{\theta_0}\|_1\|f_R\|_\infty^2=O(R^{-1})$.
		After $x=Ry$, the Riemann--Lebesgue lemma gives
		$\|f_R\|_2^2\to\|\chi_{\rm p}\|_2^2/2$ and
		$\|f_{R,x}\|_2^2\to\xi_0^2\|\chi_{\rm p}\|_2^2/2$, so
		\begin{equation} \label{eq:direct-packet-g-limit}
			\delta^2\mathcal G(\check u_{\theta_0})[f_R,f_R]
			\longrightarrow
			\frac12\left(\xi_0^2-4a^2\right)\|\chi_{\rm p}\|_2^2<0.
		\end{equation}
		
		Write $U=\check u_{\theta_0}$. Since $U-a,K_{\theta_0}\in L^1$
		and $\|f_R\|_\infty=O(R^{-1/2})$, both constraint projections tend to zero:
		$\ell_1(f_R)=O(R^{-1/2})$ and $\ell_0(f_R)=a\int f_R+O(R^{-1/2})$,
		with $\int f_R=O(R^{1/2-k})$ by $k\ge1$ integrations by parts.
		The two forms are independent on the real space of even complex test functions:
		otherwise $\ell_1=d\ell_0$ ($\ell_0\ne0$ since $U\to a$). Testing with
		$g$ and $\ii g$, and using evenness, gives $K_{\theta_0}=dU$;
		but $K_{\theta_0}=4a/x^2+O(x^{-4})$, so neither $d\ne0$ nor $d=0$ is possible.
		Choose even $\psi_j\in C_c^\infty$ with $\ell_i(\psi_j)=\delta_{ij}$,
		$i,j=0,1$. Then $g_R=f_R-\sum_j\ell_j(f_R)\psi_j$ lies in both kernels.
		The correction is $o(1)$ in $H^1$ and $f_R$ is bounded there, so by
		\eqref{eq:general-g-hessian} and \eqref{eq:direct-packet-g-limit},
		$h_{\theta_0}:=g_R$ for any sufficiently large fixed $R$ satisfies
		\eqref{eq:direct-g-negative-direction}.

		For $A=a\cos\theta_0$, the profile gives
		$|U|^2-a^2=8A^2\partial_x\big(x/(1+4A^2x^2)\big)$, hence $\mathcal H_0(U)=0$.
		Also $\mathscr J(U)$ is constant by stationarity and zero by integrability,
		so $\mathcal G(U)=0$ by \eqref{eq:direct-integrated-flux}.
		Apply the real implicit-function theorem to
		$\mathcal H_0(U+\varepsilon h_{\theta_0}+\mu\psi_0)=0$ at $(0,0)$.
		Since $\ell_0(\psi_0)=1$ and $\ell_0(h_{\theta_0})=0$, the solution satisfies
		\begin{equation}\label{eq:direct-mu-expansion}
		\mu(0)=\mu'(0)=0,\quad \mu(\varepsilon)=O(\varepsilon^2).
		\end{equation}
		The compactly supported perturbation $h_{\varepsilon,\theta_0}
		=\varepsilon h_{\theta_0}+\mu(\varepsilon)\psi_0$ is $O(\varepsilon)$ in $H^{s,2}$.
		Both directions annihilate $\ell_1$, so Taylor expansion gives
		$\mathcal G(U+h_{\varepsilon,\theta_0})
		=\frac12\varepsilon^2\delta^2\mathcal G(U)[h_{\theta_0},h_{\theta_0}]
		+O(\varepsilon^3)<0$.
	\end{proof}
	
	We next control the moving translation and rule out finite
	lifespan while the solution remains close to the orbit.

	\begin{lemma} \label{lem:weighted-translation-modulation}
		
		Fix an integer $s\ge4$ and $|\theta_0|<\frac{\pi}{2}$, and let $u(t)$ be the maximal solution given by Proposition~\ref{prop:verified-weighted-flow}. There exist constants $\eta_0>0$ and $C_{\rm mod}>0$, depending on $s$ and $\check u_{\theta_0}$, with the following properties. On any connected time interval where
		\begin{equation*}
			d^{s,2}\left(u(t),\mathcal M_{\mathrm{Ws}}\right)<\eta_0,
		\end{equation*}
		there exists a locally unique $C^1$ translation parameter $\gamma(t)$ such that the modulated perturbation
		\begin{equation*}
			v(t):=\mathcal T(-\gamma(t))u(t)-\check u_{\theta_0}
		\end{equation*}
		satisfies
		\begin{equation} \label{eq:orthogonality-condition}
			\left\langle v(t),\partial_x\check u_{\theta_0}\right\rangle_{L^2}=0,
		\end{equation}
		and
		\begin{equation} \label{eq:weighted-modulation-bound}
			\|v(t)\|_{H^{s,2}}\le C_{\rm mod}d^{s,2}\left(u(t),\mathcal M_{\mathrm{Ws}}\right).
		\end{equation}
		Moreover, if for some $\eta\in(0,\eta_0)$ a maximal forward solution satisfies
		\begin{equation} \label{eq:uniform-orbit-distance-hypothesis}
			\sup_{t\in\left[0,T_+\right)}d^{s,2}\left(u(t),\mathcal M_{\mathrm{Ws}}\right)\le\eta,
		\end{equation}
		then $T_+=\infty$.
		
	\end{lemma}
	
	\begin{proof}
		Set $U=\check u_{\theta_0}$ and define
		\begin{equation*}
			\Upsilon\left(\delta,h\right):=\langle\mathcal T\left(-\delta\right)\left(U+h\right)-U,U_x\rangle_{L^2}
			=\langle h,\mathcal T\left(\delta\right)U_x\rangle_{L^2} +\operatorname{Re}\int_{\R}U^*\left(\mathcal T\left(\delta\right)U_x-U_x\right)\dd x.
		\end{equation*}
		Since $U\in L^{\infty}$ and $U_x,U_{xx}\in L^1\cap L^2$, the latter expression defines a $C^1$ map on $\R\times L^2$. Moreover, $\Upsilon(0,0)=0$ and $\Upsilon_\delta(0,0)=\|U_x\|_2^2>0$. The implicit-function theorem gives a unique small correction $\delta=\delta(h)$ for small $h\in L^2$ such that $\delta(0)=0$ and $\Upsilon(\delta(h),h)=0$. Moreover, $|\delta(h)|\le C_U\|h\|_2$ for all sufficiently small $h\in L^2$. The weight inequality and $U_x\in H^{s,2}$ give
		\begin{equation} \label{eq:weighted-translation-bound}
			\|\mathcal T\left(-\delta\right)f\|_{H^{s,2}}
			\le2\langle\delta\rangle^2\|f\|_{H^{s,2}},
			\quad \delta\in\R,
		\end{equation}
		and, by integration in the translation parameter,
		\begin{equation*}
			\|\mathcal T\left(-\delta\right)U-U\|_{H^{s,2}}
			\le C_U|\delta|,\quad |\delta|\le1.
		\end{equation*}
		
		At a fixed time with $d^{s,2}(u,\mathcal M_{\mathrm{Ws}})>0$, definition \eqref{eq:weighted-orbit-distance} allows us to choose $\widetilde\gamma$ so that $h=\mathcal T(-\widetilde\gamma)u-U$ satisfies $\|h\|_{H^{s,2}}\le2d^{s,2}(u,\mathcal M_{\mathrm{Ws}})$. Choose $\eta_0$ small enough that the corresponding $h$ lies in the implicit-function neighborhood. With $\gamma=\widetilde\gamma+\delta(h)$, the orthogonality condition \eqref{eq:orthogonality-condition} holds and
		\begin{equation*}
			\|v\|_{H^{s,2}}=\|\mathcal T\left(-\gamma\right)u-U\|_{H^{s,2}}
			\le2\langle\delta\left(h\right)\rangle^2\|h\|_{H^{s,2}}+C_U|\delta\left(h\right)|
			\le C_{\rm mod}d^{s,2}\left(u,\mathcal M_{\mathrm{Ws}}\right).
		\end{equation*}
		If $d^{s,2}(u,\mathcal M_{\mathrm{Ws}})=0$, choose $\gamma_n$ such that $\mathcal T(-\gamma_n)(u-a)\to U-a$ in $L^2$. Since translations tending to infinity converge weakly to zero in $L^2$ and $U-a\ne0$, $(\gamma_n)$ is bounded; hence, after passing to a subsequence, $\gamma_n\to\gamma_*$ and $\mathcal T(-\gamma_*)u=U$, which proves \eqref{eq:weighted-modulation-bound}.
		
		For every fixed $\delta_0>0$, localization and the absence of a nonzero translation period for $U$ give
		\begin{equation*}
			m_{\delta_0} :=
			\inf_{|\delta|\ge\delta_0}
			\|\mathcal T\left(-\delta\right)U-U\|_2
			>0.
		\end{equation*}
		Indeed, $U-a\in L^2$ and $\|\mathcal T(-\delta)U-U\|_2^2\to2\|U-a\|_2^2>0$ as $|\delta|\to\infty$. Choose $\delta_0$ within the implicit-function neighborhood. If two orthogonal decompositions have centers $\gamma_1,\gamma_2$ and sufficiently small remainders $v_1,v_2$, then, for $\delta:=\gamma_2-\gamma_1$ with $|\delta|\ge\delta_0$,
		\begin{equation*}
			m_{\delta_0}
			\le\|\mathcal T(-\delta)U-U\|_2
			=\|v_2-\mathcal T(-\delta)v_1\|_2
			\le\|v_1\|_2+\|v_2\|_2<C\eta_0,
		\end{equation*}
		which is impossible when $\eta_0$ is sufficiently small. Thus $|\delta|<\delta_0$, and local uniqueness in the implicit-function theorem gives $\gamma_1=\gamma_2$. Proposition~\ref{prop:verified-weighted-flow} and the implicit-function theorem give local $C^1$ dependence on time, while uniqueness patches the parameters on the connected interval.
		
		Stationarity of $U$ gives
		\begin{equation*}
			v_t+\mathcal F_U(v)-\gamma'(t)\left(U_x+v_x\right)=0,
		\end{equation*}
		where
		\begin{equation*}
			\mathcal F_U(v)=v_{xxx}+6\left(|U+v|^2-a^2\right)v_x+6\left(2\operatorname{Re}\left(U^*v\right)+|v|^2\right)U_x.
		\end{equation*}
		Differentiating $\langle v,U_x\rangle_{L^2}=0$ yields
		\begin{equation*}
			\gamma'(t)=
			\frac{\langle\mathcal F_U(v),U_x\rangle_{L^2}}
			{\|U_x\|_2^2+\langle v_x,U_x\rangle_{L^2}}.
		\end{equation*}
		Since $|\langle v_x,U_x\rangle_{L^2}|\le\|v\|_{H^s}\|U_x\|_2$, choosing $C_{\rm mod}\eta_0\le\frac12\|U_x\|_2$ makes the denominator at least $\frac12\|U_x\|_2^2$. Sobolev embedding and the boundedness of $U$ and $U_x$ give
		\begin{equation*}
			\|\mathcal F_U(v)\|_2
			\le C_U\left(1+\|v\|_{H^s}\right)^2\|v\|_{H^s}.
		\end{equation*}
		Hence, under \eqref{eq:uniform-orbit-distance-hypothesis},
		\begin{equation*}
			|\gamma'(t)|\le C_U\left(1+\|v(t)\|_{H^s}\right)^2\|v(t)\|_{H^s}
			\le C_{U,\eta}.
		\end{equation*}
		
		Suppose $T_+<\infty$ while \eqref{eq:uniform-orbit-distance-hypothesis} holds. Then $\|v(t)\|_{H^{s,2}}\le C_{\rm mod}\eta$ and $|\gamma(t)-\gamma(0)|\le C_{U,\eta}T_+$. In the fixed frame at $\gamma(0)$,
		\begin{equation*}
			v^{\rm fix}(t):=\mathcal T(-\gamma(0))u(t)-U
			=\mathcal T\left(\gamma(t)-\gamma(0)\right)v(t)+\mathcal T\left(\gamma(t)-\gamma(0)\right)U-U.
		\end{equation*}
		By \eqref{eq:weighted-translation-bound}, $U_x\in H^{s,2}$, and the boundedness of $\gamma(t)-\gamma(0)$, we have $\sup_{t<T_+}\|v^{\rm fix}(t)\|_{H^{s,2}}<\infty$, contradicting the blow-up alternative \eqref{eq:weighted-blowup-alternative} in Proposition~\ref{prop:verified-weighted-flow}. Hence $T_+=\infty$.
	\end{proof}
	
	Let $J$ be the component containing $0$ of the strict tube
	$d^{s,2}(u(t),\mathcal M_{\rm Ws})<\eta_0$, assuming the initial datum lies there.
	The tube is open since the distance is an infimum of continuous fixed-center norms.
	With $\gamma(t)$ from Lemma~\ref{lem:weighted-translation-modulation}, put
	$u^\sharp(x,t)=u(x+\gamma(t),t)$ and $v=u^\sharp-U$, $U=\check u_{\theta_0}$.
	Then $v\in C(J;H^{s,2})$ by strong continuity of translations,
	the local bound \eqref{eq:weighted-translation-bound} and $U_x\in H^{s,2}$.
	Define
	\begin{equation} \label{eq:direct-relative-chetaev}
		\mathcal V(t)=\frac12\int_{\R}x
		\left(|u^\sharp\left(x,t\right)|^2-|\check u_{\theta_0}(x)|^2\right)\dd x.
	\end{equation}
	On $\mathcal H_0(u_0)=0$, its boundedness in the orbital tube
	will contradict its positive slope when $\mathcal G(u_0)<0$.

	\begin{lemma} \label{lem:relative-virial}
		The Chetaev functional $\mathcal V(t)$ is absolutely convergent and satisfies
		\begin{equation} \label{eq:direct-chetaev-bound}
			|\mathcal V(t)|
			\le C\left(\|v(t)\|_{H^{s,2}}
			+\|v(t)\|_{H^{s,2}}^2\right),
		\end{equation}
		where $C>0$ depends only on the fixed profile $\check u_{\theta_0}$.  Moreover, on the conserved constraint set $\mathcal H_0(u_0)=0$,
		\begin{equation} \label{eq:direct-zero-mass-virial}
			\mathcal V(t)=\mathcal V(0)-3\mathcal G\left(u_0\right)t,\quad t\in J.
		\end{equation}
	\end{lemma}
	
	\begin{proof}
		Put $W=\langle x\rangle^2$. Since
		$\big||u^\sharp|^2-|U|^2\big|\le2\|U\|_\infty |v|+|v|^2$,
		Cauchy--Schwarz with $x/W\in L^2$ and $x/W^2\in L^\infty$
		gives absolute convergence and \eqref{eq:direct-chetaev-bound}.
		Let $\mathcal V_R$ be the same moment with $x$ replaced by
		$\phi_R(x)=x\chi(x/R)$, where $0\le\chi\le1$ is smooth, compactly supported
		and equal to one on $[-1,1]$. On $I\Subset J$ compact, $M_I=\sup_I\|Wv\|_2<\infty$ and
		\[
		\sup_I|\mathcal V-\mathcal V_R|\le
		C_U R^{-1/2}M_I+C R^{-3}M_I^2,\quad R\ge1,
		\]
		by the bounds on $\|\mathbf1_{|x|>R}x/W\|_2$ and
		$\|\mathbf1_{|x|>R}x/W^2\|_\infty$, respectively.

		Set $\rho^\sharp=|u^\sharp|^2-a^2$. For
		$\psi\in C_c^\infty(\R\times J)$ the shifted test
		$\psi(y-\gamma(t),t)$ is only $C^1$. Its support lies in a compact
		cylinder in $\R\times J$, where mollification gives smooth tests
		converging in $C^1$ with common compact support. Both terms of
		\eqref{eq:direct-local-mass-law} pass to this limit because
		$\rho,\mathscr J(u)\in C(I;L^1)$ on compact time intervals.
		Changing variables now gives the
		distributional identity
		$\partial_t\rho^\sharp+\partial_x(\mathscr J(u^\sharp)-\gamma'\rho^\sharp)=0$.
		The flux and density are continuous in $L^1$ on $I$ by
		Lemma~\ref{lem:weighted-conservation-and-flux} and continuity of translations.
		The subtracted profile is time independent. The distributional
		derivative of $\mathcal V_R$ is therefore continuous, and for
		all $t_1<t_2$ in $I$,
		\[
		\mathcal V_R(t_2)-\mathcal V_R(t_1)
		=\frac12\int_{t_1}^{t_2}\!\int_{\R}
		\phi_R'\big(\mathscr J(u^\sharp)-\gamma'\rho^\sharp\big)\,\dd x\,\dd t .
		\]
		Since $\phi_R'\to1$ boundedly and $\gamma'$ is bounded on $I$,
		dominated convergence and \eqref{eq:direct-integrated-flux} identify
		the limit with the integral of the continuous function
		\begin{equation}\label{eq:direct-relative-virial-identity}
		\mathcal V'(t)=-3\mathcal G(u_0)-\gamma'(t)\mathcal H_0(u_0).
		\end{equation}
		Here we used conservation and translation invariance of $\mathcal G,\mathcal H_0$.
		On the zero-mass constraint, integration from $0$ gives \eqref{eq:direct-zero-mass-virial}.
	\end{proof}
	
	\begin{proof}[Proof of Theorem~\ref{thm:weighted-orbital-instability}]
		Fix $|\theta_0|<\pi/2$ and choose $\varepsilon_*\in(0,\eta_0)$,
		where $\eta_0$ is supplied by
		Lemma~\ref{lem:weighted-translation-modulation}.
		Lemma~\ref{lem:constrained-negative-perturbations} gives
		$u_0=\check u_{\theta_0}+h_{\varepsilon,\theta_0}$ with
		$\mathcal H_0(u_0)=0$, $\mathcal G(u_0)<0$, and
		$d^{s,2}(u_0,\mathcal M_{\mathrm{Ws}})
		\le\|h_{\varepsilon,\theta_0}\|_{H^{s,2}}
		=O(\varepsilon)<\varepsilon_*$ for small $\varepsilon$.
		Let $u$ be its maximal fixed-fiber solution.

		Suppose $d^{s,2}(u(t),\mathcal M_{\mathrm{Ws}})<\varepsilon_*$
		throughout $[0,T_+)$. Then
		$\sup_{t<T_+}d^{s,2}(u(t),\mathcal M_{\mathrm{Ws}})
		\le\varepsilon_*<\eta_0$, so the modulation and continuation lemma
		then gives $T_+=\infty$ and a global moving remainder with
		$\sup_{t\ge0}\|v(t)\|_{H^{s,2}}\le C_{\rm mod}\varepsilon_*$.
		Lemma~\ref{lem:relative-virial} implies
		\begin{equation}\label{eq:direct-uniform-chetaev-bound}
		\sup_{t\ge0}|\mathcal V(t)|
		\le B_*:=C(C_{\rm mod}\varepsilon_*+
		C_{\rm mod}^2\varepsilon_*^2)<\infty,
		\end{equation}
		whereas $\mathcal V(t)=\mathcal V(0)-3\mathcal G(u_0)t$
		has strictly positive slope. At
		$T_*=(B_*+|\mathcal V(0)|+1)/(-3\mathcal G(u_0))$,
		it gives $|\mathcal V(T_*)|\ge B_*+1$, a contradiction.
		Thus an exit occurs at some $t_\varepsilon<T_+$.

		Choose $\varepsilon_n\downarrow0$ within all the preceding
		smallness conditions and set
		$u_{n,0}=\check u_{\theta_0}+h_{\varepsilon_n,\theta_0}$.
		The differences $u_{n,0}-\check u_{\theta_0}$ are even,
		compactly supported, and $O(\varepsilon_n)$ in $H^{s,2}$,
		while $\mathcal H_0(u_{n,0})=0$ and $\mathcal G(u_{n,0})<0$. Their maximal solutions leave the same
		$\varepsilon_*$-neighborhood before the end of their lifespans.
		No $\delta$ can therefore satisfy
		Definition~\ref{def:weighted-orbital-stability}.
	\end{proof}
	
	\section{Stability analysis of periodic waves} \label{sec:periodic-wave-stability}

	In this section, we consider the stationary periodic family
	\eqref{eq:periodic-stationary-profile} for the normalized equation
	\eqref{eq:hirotau-xi}, with the period and stability notions
	specified in subsection~\ref{subsec:intro-periodic-results}.
	Normal-mode linearization gives
	\begin{equation} \label{eq:jltilde-spectral-problem}
		\mathcal{J}\widetilde{\mathcal{L}}\mathbf{P}=\widetilde{\Omega}\mathbf{P},\quad \widetilde{\mathcal{L}}=\left(
		\begin{array}{cc}
			\widetilde{\mathcal{L}}_1 & \widetilde{\mathcal{L}}_2\\
			\widetilde{\mathcal{L}}_2^* & \widetilde{\mathcal{L}}_1^*\\
		\end{array} \right),\quad \mathbf{P}=\mathbf{P}(x)=\begin{pmatrix}
			p_1(x)\\
			p_2(x)\\
		\end{pmatrix},
	\end{equation}
	where $\mathcal J\widetilde{\mathcal L}:H^3(\R;\C^2)\to L^2(\R;\C^2)$, and
	\begin{equation*}
		\widetilde{\mathcal{L}}_1=-\ii\partial^3_{x}-2\ii\left(3|\tilde{u}_\theta|^2-a^2\left(1+2\sin^2\eta_{1I}\right)\right)\partial_{x}-6\ii\tilde{u}_\theta^*\tilde{u}_{\theta,x},\quad \widetilde{\mathcal{L}}_2=-6\ii\tilde{u}_\theta\tilde{u}_{\theta,x}.
	\end{equation*}
	To prove both parts of Theorem~\ref{thm:periodic-spectral-stability},
	we first determine the Floquet multipliers of the Lax operator:
	\begin{equation} \label{eq:lptw-spectral-problem}
		\mathcal{L}_{\mathrm{Pw}}\mathbf{\Psi}\left(\Lambda;x,t\right)=\Lambda\mathbf{\Psi}\left(\Lambda;x,t\right),\quad \mathcal{L}_{\mathrm{Pw}}=\ii\boldsymbol{\sigma}_{3}\left(\partial_x-\boldsymbol{\mathcal{U}}(\tilde u_\theta)\right),
	\end{equation}
	where $\mathcal L_{\mathrm{Pw}}$ is an operator on $L^2(\R;\C^2)$ with domain $H^1(\R;\C^2)$. The spectral problem \eqref{eq:lptw-spectral-problem} admits the solution
	\begin{equation} \label{eq:pwfms}
		\begin{aligned}
			\widetilde{\mathbf{\Psi}}^{[1]}\left(\Lambda;x,t\right)&=\ii\left(\Lambda-\Lambda_{\mathrm{1}}^*\right)\boldsymbol\sigma_3\mathbf{D}^{[1]}\left(\Lambda;x,t\right)\mathbf{Z}(\Lambda)\ee^{\ii\,\Theta\left(\Lambda;x,t\right)\boldsymbol{\sigma}_{3}},\quad\Lambda_1:=\ii a\sin\eta_{1I},\\
			\Theta\left(\Lambda;x,t\right)&=-k(\Lambda)\left(x+4Q(\Lambda)t\right),\quad Q(\Lambda):=\left(\Lambda-\Lambda_1\right)\left(\Lambda-\Lambda_1^*\right),
		\end{aligned}
	\end{equation}
	where the Darboux matrix $\mathbf D^{[1]}$ corresponding to $\tilde u_\theta$ is given by
	\begin{equation} \label{Darboux matrix periodic wave}
		\begin{aligned}
			\mathbf{D}^{[1]}\left(\Lambda;x,t\right)&=\mathbb{I}-\frac{\Lambda_1-\Lambda_1^{*}}{\Lambda-\Lambda_1^{*}}\frac{|\mathbf{y}_{1}\rangle\langle\mathbf{y}_{1}|}{\langle\mathbf{y}_{1}|\mathbf{y}_{1}\rangle},\\
			\mathbf |\mathbf{y}_{1}\rangle&=\frac{
				\mathbf{Z}\left(\Lambda_1\right)\ee^{\ii\,\Theta\left(\Lambda_1\right)\boldsymbol{\sigma}_{3}}\mathbf{Z}^{-1}\left(\Lambda_1\right)
			}{\sqrt{2\cos\theta\left(\Delta_{\eta_{1I},\theta}+\cos\theta\right)}}
			\begin{pmatrix}
				\Delta_{\eta_{1I},\theta}+\cos\theta+\ii\left(1+\sin\eta_{1I}\right)\sin\theta\\[1mm]
				\Delta_{\eta_{1I},\theta}+\cos\theta-\ii\left(1+\sin\eta_{1I}\right)\sin\theta
			\end{pmatrix}.
		\end{aligned}
	\end{equation}
	For $\Lambda\notin\{\Lambda_1,\Lambda_1^*,\Lambda_{\mathrm c},\Lambda_{\mathrm c}^*\}$, \eqref{eq:pwfms} is a fundamental matrix for \eqref{eq:lptw-spectral-problem}. Since the coefficient matrix of the Lax system is entire in $\Lambda$, the normalized fundamental matrix $\widetilde{\mathbf\Psi}^{[1]}(\Lambda;x,t)\widetilde{\mathbf\Psi}^{[1]}(\Lambda;0,t)^{-1}$ extends analytically to all four exceptional points. Since $\mathbf D^{[1]}$ is $2X$-periodic in $x$, away from the exceptional points \eqref{eq:pwfms} satisfies
	\begin{equation*}
		\widetilde{\mathbf\Psi}^{[1]}(\Lambda;x+2X,t)=\widetilde{\mathbf\Psi}^{[1]}(\Lambda;x,t)\operatorname{diag}\left(\ee^{-2\ii Xk(\Lambda)},\ee^{2\ii Xk(\Lambda)}\right).
	\end{equation*}
	The monodromy matrix is $\widetilde{\mathbf\Psi}^{[1]}(\Lambda;2X,t)\widetilde{\mathbf\Psi}^{[1]}(\Lambda;0,t)^{-1}$, with the Floquet characteristic identity
	\begin{equation*}
		\det\left(\mu\mathbb I-\widetilde{\mathbf\Psi}^{[1]}(\Lambda;2X,t)\widetilde{\mathbf\Psi}^{[1]}(\Lambda;0,t)^{-1}\right)=\mu^2-2\cos\left(2Xk(\Lambda)\right)\mu+1.
	\end{equation*}
	The monodromy matrix is entire in $\Lambda$, and $\cos(2Xk(\Lambda))$ is entire in $\Lambda$ by \eqref{eq:lax-spectral-curve}; hence this identity extends to every $\Lambda\in\C$. By the Floquet characterization of the spectrum~\cite{Sandstede2002,JonesMarangellMillerPlaza2014}, $\Lambda\in\sigma(\mathcal L_{\mathrm{Pw}})$ if and only if  $|\ee^{\mp2\ii Xk(\Lambda)}|=1$, i.e., $k(\Lambda)\in\R$. Hence
	\begin{equation*}
		\sigma(\mathcal L_{\mathrm{Pw}})=\R\cup\Sigma_{\mathrm c}.
	\end{equation*}
	
	\subsection{Spectral stability} \label{subsec:periodic-spectral-stability}
	
	Write $\widetilde{\mathbf\Psi}^{[1]}=(\widetilde\psi_{ij})$ using \eqref{eq:pwfms}. On the normalization chart of \eqref{eq:background-spectral-quantities}, the reduction \eqref{initial matrix condition} gives $\widetilde\psi_{21}(\Lambda)=-\widetilde\psi_{12}^*(\Lambda^*)$ and $\widetilde\psi_{22}(\Lambda)=\widetilde\psi_{11}^*(\Lambda^*)$. The corresponding squared eigenfunction matrices $\mathbf{F}_{\pm1}(\widetilde{\mathbf{\Psi}}^{[1]})(\Lambda)$ satisfy the stationary zero-curvature equations \eqref{eq:stationary-zero-curvature-eq} with $u=\tilde u_\theta$. Eq.~\eqref{eq:linearized-problem-eq} then leads to
	\begin{equation*}
		\left(\beta\partial_{t}-\tilde{c}\partial_{x}\right)\mathbf{F}^{\mathrm{off}}=-2\sum_{n=0}^{3}\kappa_{n}\left(\frac{\delta\mathbf{L}_{n+1}^{\mathrm{off}}}{\delta\boldsymbol{\mathcal{U}}}\right)\bigg|_{u=\tilde{u}_\theta}\left(\boldsymbol{\sigma}_{3}\mathbf{F}^{\mathrm{off}}\right),
	\end{equation*}
	which implies that
	\begin{equation} \label{eq:partial-t-jltilde}
		\partial_{t}\mathbf{p}_{\pm1}\left(\Lambda;x,t\right)=\mathcal{J}\widetilde{\mathcal{L}}\mathbf{p}_{\pm1}\left(\Lambda;x,t\right),
	\end{equation}
	where the squared eigenfunctions are
	\begin{equation} \label{eq:p-pm1}
		\begin{aligned}
			\mathbf{p}_1\left(\Lambda;x,t\right)&=\begin{pmatrix}
				\widetilde{\psi}_{11}^2\left(\Lambda;x,t\right)\\
				-\widetilde{\psi}_{21}^2\left(\Lambda;x,t\right)\\
			\end{pmatrix},\quad \mathbf{p}_{-1}\left(\Lambda;x,t\right)=\begin{pmatrix}
				-\widetilde{\psi}_{12}^2\left(\Lambda;x,t\right)\\
				\widetilde{\psi}_{22}^2\left(\Lambda;x,t\right)\\
			\end{pmatrix}.
		\end{aligned}
	\end{equation}
	
	\begin{lemma}\label{lem:periodic-linearized-spectrum}
		The squared eigenfunctions $\mathbf{P}_{\pm1}\left(\Lambda;x\right)=\mathbf{p}_{\pm1}\left(\Lambda;x,0\right)$ satisfy the spectral problem
		\begin{equation} \label{eq:jltilde-spectral-problem-p}
			\mathcal{J}\widetilde{\mathcal{L}}\mathbf{P}_{\pm1}\left(\Lambda;x\right)=\mp8\ii k(\Lambda)Q(\Lambda)\mathbf{P}_{\pm1}\left(\Lambda;x\right),
		\end{equation}
		and span the six-dimensional solution space of the spatial ODE associated with
		\eqref{eq:jltilde-spectral-problem} for generic $\widetilde\Omega$.
		At an exceptional parameter, the normalized combinations specified below
		still give a fundamental system. Moreover, $\sigma(\mathcal J\widetilde{\mathcal L})=\ii\R$.
	\end{lemma}
	
	\begin{proof}
		The time factor in \eqref{eq:pwfms} gives
		\begin{equation}\label{eq:time-dependent-p-pm1}
		 \mathbf p_{\pm1}(\Lambda;x,t)=\mathbf P_{\pm1}(\Lambda;x)
		        \ee^{\mp8\ii kQ(\Lambda)t},
		\end{equation}
		so \eqref{eq:partial-t-jltilde} gives \eqref{eq:jltilde-spectral-problem-p}.
		Write $\kappa=a\cos\eta_{1I}$ and $\nu=-2\ii k$. For each simple root of
		$\nu^3+4\kappa^2\nu+\widetilde\Omega=0$, lift $k=\ii\nu/2$ to the two
		points $\Lambda_\pm=\pm\sqrt{k^2-a^2}$ of \eqref{eq:lax-two-point-lifting}.
		These give six squared columns generically. Let $F_3$ collect their
		Cauchy data $(\mathbf P,\mathbf P_x,\mathbf P_{xx})^\top$.

		Here is the independence test, also used for the fourth flow.
		Label the two large-$|k|$ lifts by $\Lambda_\pm/k\to\pm1$.
		In \eqref{eq:pwfms} the background column is $(z,-\ii a/z)^\top$,
		with $z^2=k+\Lambda$ asymptotic to $2k$ or $a^2/(2k)$, respectively.
		The rational projector in \eqref{Darboux matrix periodic wave} gives
		$\partial_x^r\mathbf D^{[1]}=\delta_{r0}\mathbb I+O(|k|^{-1})$ for $0\le r\le3$.
		Squaring and differentiating the column (its spatial exponential is $\ee^{\nu x}$
		after squaring) therefore gives
		\begin{equation}\label{eq:periodic-high-frequency-columns}
		  \partial_x^r\mathbf P_1(\Lambda_\pm,k;0)
		  =c_\pm(k)\nu^r\bigl(e_\pm+O(|k|^{-1})\bigr),\quad
		  |c_\pm(k)|\asymp |k|^3,\quad 0\le r\le3,
		\end{equation}
		where $e_+,e_-$ are the two coordinate vectors; the estimate includes the
		prefactor $\ii(\Lambda-\Lambda_1^*)$ before squaring. As
		$R=\widetilde\Omega^{1/3}\to+\infty$, the three $\nu_j/R$ tend to the
		distinct cube roots of $-1$. Divide each column of $F_3(0)$ by its
		$c_\pm$ and each derivative row of order $r$ by $R^r$. Up to permutation
		the limit consists of two invertible cubic-root Vandermonde blocks.
		Thus $F_3(0)$ is invertible on a nonempty open set.

		We record the continuation argument for both flows.
		For an $n$th-order system with invertible constant leading matrix ($n=3,4$ here),
		let $Y_n$ be the Cauchy matrix with $Y_n(0,\omega)=\mathbb I_{2n}$.
		The first-order system is affine in the spectral parameter $\omega$;
		its Volterra equation makes $Y_n$ entire in $\omega$. With $F_n$ the matrix
		of lifted squared columns and their first $n-1$ derivatives, one has
		\begin{equation}\label{eq:p-ode-system}
		   Y_n(x,\omega)=F_n(x,\omega)F_n(0,\omega)^{-1}
		   \quad\text{where }\det F_n(0,\omega)\ne0.
		\end{equation}
		At $x=0$ the Cauchy data are algebraic in the lifted parameters, and
		continuation merely permutes the lifts ($z\mapsto-z$ leaves a squared
		column unchanged). Thus, once independence holds on one open set,
		the zeros and poles of the squared determinant and all ramification values
		form a finite exceptional set. At such a value \eqref{eq:p-ode-system}
		extends by its left side: the independent normalized columns are limits of
		linear combinations at a common parameter, not necessarily periodic modes.
		For $T=2PX$ the period multiplier of a lifted column is $\ee^{T\nu}$.
		Since the monodromy is diagonalized by $F_n(0)$ at regular values,
		its characteristic polynomial is the product of the corresponding
		$\mu-\ee^{T\nu}$. For the cubic this gives
		\[
		  \det(\mu\mathbb I_6-Y_3(T,\widetilde\Omega))
		  =\prod_{j=1}^3(\mu-\ee^{T\nu_j})^2 .
		\]
		The right side is the square of $\det(\mu\mathbb I_3-\exp(T C_3))$ for
		the cubic companion matrix $C_3$, hence entire in $\widetilde\Omega$;
		the identity theorem includes the exceptional values. On the line,
		Floquet theory requires $\nu=\ii\xi$, $\xi\in\R$. The cubic gives
		$\widetilde\Omega=\ii(\xi^3-4\kappa^2\xi)$ with range $\ii\R$,
		proving Theorem~\ref{thm:periodic-spectral-stability}(i).
	\end{proof}
	
	\begin{proof}[Proof of Theorem~\ref{thm:periodic-spectral-stability}(ii)]
		By the Floquet characteristic identity in Lemma~\ref{lem:periodic-linearized-spectrum}, a nonzero $2PX$-periodic solution of \eqref{eq:jltilde-spectral-problem} exists if and only if $\ee^{2PX\nu_j}=1$ for some $j$. Since $\nu=-2\ii k$, this condition is equivalent to $k=\ell\pi/(2PX),~\ell\in\Z$. We therefore define the subset of the Lax spectrum associated with $P$-subharmonic perturbations by
		\begin{equation}\label{eq:periodic-lax-spectrum}
			\sigma_P\left(\mathcal{L}_{\mathrm{Pw}}\right):=\left\{\Lambda\in\sigma\left(\mathcal{L}_{\mathrm{Pw}}\right):~k(\Lambda)=\frac{\ell\pi}{2PX},~\ell\in\Z\right\}.
		\end{equation}
		Over $2PX$ the Lax multipliers at these points are $(-1)^\ell$. Even and odd $\ell$ therefore give periodic and antiperiodic Lax modes, respectively. Both yield periodic squared eigenfunctions. By Lemma~\ref{lem:periodic-linearized-spectrum}, the corresponding periodic operator spectrum is
		\begin{equation*}
			\sigma_P\left(\mathcal J\widetilde{\mathcal L}\right)=\left\{\mp8\ii k(\Lambda)Q(\Lambda):~\Lambda\in\sigma_P\left(\mathcal L_{\mathrm{Pw}}\right)\right\}\subset\ii\R,
		\end{equation*}
		since $Q(\Lambda)=k(\Lambda)^2-a^2\cos^2\eta_{1I}\in\R$ for $\Lambda\in\sigma_P\left(\mathcal L_{\mathrm{Pw}}\right)$. Hence $\tilde u_\theta$ is $P$-subharmonically spectrally stable for every $P\in\Z_+$.
	\end{proof}
	
	\subsection{Spectral analysis of Hessians}\label{subsec:periodic-hessian-criteria}
	
	Squared eigenfunctions determine the monodromy
	of the auxiliary fourth flow through a spatial ODE, without an
	eigenfunction expansion in $L^2$. The Evans multiplicity at zero and
	three explicit Jordan chains identify the kernel of the Hessian.
	We also determine the signs on the nonzero co-periodic root spaces.
	For coercivity, we count the negative directions directly: two constraint
	directions give a lower bound, and the Fourier spectrum at the constant
	endpoint gives the upper bound. This avoids a separate calculation of the
	form on the generalized kernel in the Hamiltonian--Krein formula
	\cite[Theorem~9.1]{KollarBosak2014}.

	The periodic functionals $\widetilde{\mathcal H}_n$ have the same densities as $\mathcal H_n$ in subsection~\ref{subsec:w-shaped-variational-and-spectral-criteria}, with $\R$ replaced by $\mathbb T_P$; their local first and second variations are therefore identical.
	Define the functionals
	\begin{equation*}
		\widetilde{\mathcal{I}}_3:=\tilde{\kappa}_{3,3}\widetilde{\mathcal{H}}_3+\tilde{\kappa}_{3,1}\widetilde{\mathcal{H}}_1,\quad \widetilde{\mathcal{I}}_4:=\tilde{\kappa}_{4,4}\widetilde{\mathcal{H}}_{4}+\tilde{\kappa}_{4,2}\widetilde{\mathcal{H}}_{2}+\tilde{\kappa}_{4,0}\widetilde{\mathcal{H}}_{0},
	\end{equation*}
	These functionals are well defined on $H^2_{\mathrm{per}}(\mathbb T_P;\C)$, with coefficients
	\begin{equation} \label{eq:tildekappa34}
		\tilde{\kappa}_{3,3}=-\tilde{\kappa}_{4,4}=-1,\quad \tilde{\kappa}_{3,1}=-\tilde{\kappa}_{4,2}=-2a^2\left(1+2\sin^2\eta_{1I}\right),\quad \tilde{\kappa}_{4,0}=-2a^4\left(1-4\sin^2\eta_{1I}\right).
	\end{equation}
	For smooth periodic solutions, the flux identities underlying \eqref{eq:hn-conserved-quantities} give
	\begin{equation}\label{eq:periodic-conserved-quantities}
		\widetilde{\mathcal H}_0\left(u(t)\right)=\widetilde{\mathcal H}_0\left(u_0\right),\quad
		\widetilde{\mathcal H}_1\left(u(t)\right)=\widetilde{\mathcal H}_1\left(u_0\right),\quad
		\widetilde{\mathcal I}_4\left(u(t)\right)=\widetilde{\mathcal I}_4\left(u_0\right).
	\end{equation}
	The highest-order term is quadratic in $u_{xx}$ and the other terms are
	continuous by $H^1_{\rm per}\hookrightarrow L^\infty$. Approximation by
	smooth periodic data and continuous dependence thus extend
	\eqref{eq:periodic-conserved-quantities} to $H^2_{\rm per}$ solutions.
	Substituting $\Lambda_1=\ii a\sin\eta_{1I}$ in
	\eqref{eq:variational-coefficients} gives \eqref{eq:tildekappa34};
	then \eqref{eq:periodic-variational-characteristics} with $N=\ell=1$
	and $m=3,4$ gives
	$\widetilde{\mathcal I}_3'(\tilde u_\theta)=\widetilde{\mathcal I}_4'(\tilde u_\theta)=0$.

	Use the scalar real inner product defined above with $\mathbb D=\mathbb T_P$. For a smooth periodic perturbation $v$, the real Taylor expansion at $\tilde u_\theta$ is
	\begin{equation*}
		\widetilde{\mathcal I}_n\left(\tilde u_\theta+v\right)=\widetilde{\mathcal I}_n(\tilde u_\theta)
		+\frac12\langle\widetilde{\mathcal L}_nv,v\rangle_{L^2} +\mathcal O\left(\|v\|_{H_{\mathrm{per}}^2}^3\right),\quad n=3,4.
	\end{equation*}
	Here $\widetilde{\mathcal L}_n=\widetilde{\mathcal I}_n''(\tilde u_\theta)$ is the real-linear scalar Hessian with domain $H^n_{\mathrm{per}}(\mathbb T_P;\C)$. Explicitly,
	\[
	\widetilde{\mathcal L}_3
	=\left(-\mathcal H_3''+\tilde\kappa_{3,1}\mathcal H_1''\right)(\tilde u_\theta),
	\quad
	\widetilde{\mathcal L}_4
	=\left(\mathcal H_4''+\tilde\kappa_{4,2}\mathcal H_2''
	+\tilde\kappa_{4,0}\mathcal H_0''\right)(\tilde u_\theta),
	\]
	where the differential expressions $\mathcal H_n''$ are listed in
	subsection~\ref{subsec:w-shaped-variational-and-spectral-criteria}.
	
	As in \eqref{eq:real-hessian-phase-space}, use
	\[
	\mathbb X_{\mathrm{per}}^n
	:=\{\iota(v):v\in H^n_{\mathrm{per}}(\mathbb T_P;\C)\},
	\quad
	\mathbb X_{\mathrm{per}}:=\mathbb X_{\mathrm{per}}^0,
	\quad
	\|\iota(v)\|_{\mathbb X_{\mathrm{per}}^n}^2=2\|v\|_{H^n_{\mathrm{per}}}^2,
	\]
	with the real vector pairing on $\mathbb T_P$. All dimensions and
	spans in these spaces are over $\R$. The conjugation
	$\mathcal E\mathbf P:=\boldsymbol\sigma_1\mathbf P^*$ has fixed space
	$\mathbb X_{\mathrm{per}}$, whose complexification is
	$L^2(\mathbb T_P;\C^2)$: both $\mathbf P+\mathcal E\mathbf P$ and
	$\ii(\mathbf P-\mathcal E\mathbf P)$ belong to the fixed space.
	If $\widetilde{\mathcal L}_nv=\widetilde{\mathcal L}_{n1}v+
	\widetilde{\mathcal L}_{n2}v^*$, its lift and complexification are
	\[
	\widetilde{\mathcal L}_n\iota(v)
	=\iota(\widetilde{\mathcal L}_nv),\quad
	\widetilde{\mathcal L}_n=
	\begin{pmatrix}
	\widetilde{\mathcal L}_{n1}&\widetilde{\mathcal L}_{n2}\\
	\widetilde{\mathcal L}_{n2}^*&\widetilde{\mathcal L}_{n1}^*
	\end{pmatrix}.
	\]
	This matrix commutes with $\mathcal E$. Periodic integration by
	parts gives symmetry; the smooth lower-order terms have relative
	bound zero with respect to the constant elliptic principal part.
	Hence the realization is self-adjoint on $\mathbb X_{\mathrm{per}}$
	with domain $\mathbb X_{\mathrm{per}}^n$; its complexification is
	self-adjoint on $L^2(\mathbb T_P;\C^2)$ with domain
	$H^n_{\mathrm{per}}(\mathbb T_P;\C^2)$ and compact resolvent.
	Spectral computations use the complexification, whereas coercivity
	and orbital stability concern the real space.
	
	To relate the Hessians to the squared-eigenfunction calculation, for $n=3,4$ regard $\mathcal J\widetilde{\mathcal L}_n$ as a closed operator on $L^2_{\mathrm{per}}(\mathbb T_P;\C^2)$ with domain $H^n_{\mathrm{per}}(\mathbb T_P;\C^2)$. Consider the spectral problems
	\begin{equation} \label{eq:jltilde-n}
		\mathcal{J}\widetilde{\mathcal{L}}_n\mathbf{P}=\widetilde{\Omega}_n\mathbf{P},\quad n=3,4.
	\end{equation}
	We denote the corresponding periodic operator spectra by
	\begin{equation*}
		\sigma_P\left(\mathcal J\widetilde{\mathcal L}_n\right):=\left\{\widetilde\Omega_n\in\C:\exists\,\mathbf 0\ne\mathbf P\in H^n_{\mathrm{per}}\left(\mathbb T_P;\C^2\right),\ \mathcal J\widetilde{\mathcal L}_n\mathbf P=\widetilde\Omega_n\mathbf P\right\}.
	\end{equation*}
	For an eigenfunction $\mathbf P$ of \eqref{eq:jltilde-n}, we define the Hessian quadratic form
	\begin{equation} \label{eq:krein-signature}
		\mathcal{K}_n(\Lambda):=\int_{\mathbb{T}_P}\mathbf{P}^{\dagger}(\Lambda;x)\widetilde{\mathcal{L}}_n\mathbf{P}(\Lambda;x)\dd x
		=-\widetilde{\Omega}_n\int_{\mathbb{T}_P}\mathbf{P}^{\dagger}(\Lambda;x)\mathcal{J}\mathbf{P}(\Lambda;x)\dd x\in\R.
	\end{equation}
	
	For $n=3$, $\widetilde{\mathcal L}_3=\widetilde{\mathcal L}$.
	Lemma~\ref{lem:periodic-linearized-spectrum} therefore gives the
	eigenvalues $\widetilde\Omega_{3,\pm}(\Lambda):=\mp8\ii k(\Lambda)Q(\Lambda)$
	and the full periodic spectrum
	$\sigma_P(\mathcal J\widetilde{\mathcal L}_3)
	=\{\widetilde\Omega_{3,\pm}(\Lambda):
	\Lambda\in\sigma_P(\mathcal L_{\mathrm{Pw}})\}\subset\ii\R$.
	At $\Lambda_1,\Lambda_1^*,\Lambda_{\mathrm c},\Lambda_{\mathrm c}^*$,
	$\widetilde\Omega_3=0$ and hence $\mathcal K_3=0$.
	For the remaining points, \eqref{eq:krein-signature} reduces the
	calculation to $\int_{\mathbb T_P}\mathbf P_j^\dagger\mathcal J
	\mathbf P_j\,\dd x$.
	Use the stationary zero-curvature equation directly at $u=\tilde u_\theta$ and set
	\begin{equation*}
		\mathbf{G}_{x}=-\left[\mathbf{G},\mathbf{X}\left(\Lambda;\tilde u_\theta\right)\right],\quad \mathbf{G}\left(\Lambda;x\right):=\mathbf{F}^{\dagger}\left(\Lambda^*;x\right),
	\end{equation*}
	which implies that
	\begin{equation*}
		\left(\mathbf{G}\left(\Lambda'\right)\mathbf{F}(\Lambda)\right)_x=\left[\mathbf{X}\left(\Lambda'\right),\mathbf{G}\left(\Lambda'\right)\mathbf{F}(\Lambda)\right]+\ii\left(\Lambda-\Lambda'\right)\left(\mathbf{G}\left(\Lambda'\right)\mathbf{F}(\Lambda)\boldsymbol{\sigma}_{3}-\mathbf{G}\left(\Lambda'\right)\boldsymbol{\sigma}_{3}\mathbf{F}(\Lambda)\right).
	\end{equation*}
	In these identities, a conjugate spectral argument denotes
	$\tau(\Lambda,k)=(\Lambda^*,k^*)$ on the spectral curve.
	Indeed, the adjugate expressions for $\mathbf F_{\pm1}$ are
	unchanged by $z\mapsto-z$. The two sides of
	$\mathbf F_i(\tau\mathfrak p)^\dagger=\mathbf F_{-i}(\mathfrak p)$
	are holomorphic in $\mathfrak p$ off their singularities and agree
	on the initial normalization chart, hence agree by continuation.
	No Gram normalization for the original fundamental matrix on the
	negative real $k$-sheet is needed.
	Taking the trace as in \cite[Lemma~2]{Stability_vector_soliton_2026} gives the identity
	\begin{equation} \label{eq:identity-computing-integral}
		2\left(\Lambda-\Lambda'\right)\mathbf{P}_i^{\dagger}\left(\Lambda'^{*};x\right)\mathcal{J}\mathbf{P}_j\left(\Lambda;x\right)=\partial_{x}\mathrm{Tr}\left(\mathbf{F}_i^{\dagger}\left(\Lambda'^{*};x\right)\mathbf{F}_j\left(\Lambda;x\right)\right)=\partial_{x}\mathrm{Tr}\left(\mathbf{F}_{-i}\left(\Lambda';x\right)\mathbf{F}_j\left(\Lambda;x\right)\right).
	\end{equation}
	Here $\mathbf F_1(\Lambda)=\mathbf F_{-1}^{\dagger}(\Lambda^*)$. If $\Lambda\ne\Lambda'$, integration over $\mathbb T_P$ eliminates the boundary term whenever the two squared eigenfunctions are periodic. In particular, for $\Lambda\in\Sigma_{\mathrm c}$, take $\Lambda'=\Lambda^*$. Then
	\begin{equation*}
		\int_{\mathbb T_P}\mathbf P_j^\dagger\left(\Lambda;x\right)\mathcal J\mathbf P_j\left(\Lambda;x\right)\,\dd x=0,
		\quad
		\Lambda\in\sigma_P\left(\mathcal L_{\mathrm{Pw}}\right)\cap\Sigma_{\mathrm c}\setminus\left\{0,\Lambda_1,\Lambda_1^*,\Lambda_{\mathrm c},\Lambda_{\mathrm c}^*\right\},
	\end{equation*}
	which implies $\mathcal K_3(\Lambda)=0$. If $\Lambda=\Lambda'$, differentiating \eqref{eq:identity-computing-integral} with respect to $\Lambda$ and $\Lambda'$, respectively, gives
	\begin{equation*}
		\mathbf P_i^\dagger\left(\Lambda^*;x\right)\mathcal J\mathbf P_j\left(\Lambda;x\right)
		=\frac12\partial_x\operatorname{Tr}\!\left(\mathbf F_{-i}\left(\Lambda;x\right)\mathbf F_{j,\Lambda}\left(\Lambda;x\right)\right) =-\frac12\partial_x\operatorname{Tr}\!\left(\mathbf F_{-i,\Lambda}\left(\Lambda;x\right)\mathbf F_j\left(\Lambda;x\right)\right),
	\end{equation*}
	which yields $\mathbf P_{-j}^\dagger(\Lambda^*;x)\mathcal J\mathbf P_j(\Lambda;x)=0$, and
	\begin{equation*}
		\mathbf P_j^\dagger\left(\Lambda^*;x\right)\mathcal J\mathbf P_j\left(\Lambda;x\right)
		=-\frac12\partial_x\operatorname{Tr}\!\left(\mathbf F_{-j,\Lambda}\left(\Lambda;x\right)\mathbf F_j\left(\Lambda;x\right)\right).
	\end{equation*}
	For $\Lambda\in\sigma_P(\mathcal L_{\mathrm{Pw}})\cap\R$, by the symmetry $\mathbf P_1(\Lambda)=\boldsymbol\sigma_1\mathbf P_{-1}(\Lambda)^*$, we only need to calculate
	\begin{equation*}
		\int_{\mathbb T_P}\mathbf P_1^\dagger\left(\Lambda;x\right)\mathcal J\mathbf P_1\left(\Lambda;x\right)\,\dd x
		=-\frac12\operatorname{Tr}\!\left(\partial_\Lambda\mathbf F_{-1}\left(\Lambda;x\right)\mathbf F_1\left(\Lambda;x\right)\right)\bigg|_{-PX}^{PX}=-8\ii PX\Lambda k(\Lambda)Q(\Lambda)^2.
	\end{equation*}
	To evaluate the boundary term, put $T=2PX$ and differentiate
	$\mathbf F_{-1}(x+T)=\ee^{2\ii kT}\mathbf F_{-1}(x)$ in $\Lambda$
	before imposing periodicity. Since
	$\operatorname{Tr}(\mathbf F_{-1}\mathbf F_1)
	=(\det\widetilde{\mathbf\Psi}^{[1]})^2=(2kQ)^2$
	and $k_\Lambda=\Lambda/k$, the jump equals
	$2\ii T(\Lambda/k)(2kQ)^2$ before multiplication by $-1/2$.
	The real conjugation interchanges the two squared columns and
	changes the sign of their $\mathcal J$-pairing, as it does the
	sign of their imaginary eigenvalue. Their Hessian values agree. Consequently,
	\begin{align*}
		\mathcal{K}_3(\Lambda)=\operatorname{Re}\!\left(8\ii k(\Lambda)Q(\Lambda)\int_{\mathbb{T}_P}\mathbf{P}_1^{\dagger}\left(\Lambda;x\right)\mathcal{J}\mathbf{P}_1\left(\Lambda;x\right)\dd x\right)=64PX\Lambda k(\Lambda)^2Q(\Lambda)^3,
	\end{align*}
	which does not have a fixed sign for $\Lambda\in\sigma_P(\mathcal L_{\mathrm{Pw}})\cap\R$.
	
	The same profile is stationary for the auxiliary fourth flow
	\begin{equation}\label{eq:mixed-flow-equation-p}
	  u_{\tilde t_4}=-\ii\widetilde{\mathcal I}_4'(u).
	\end{equation}
	Its time matrix is $\widetilde{\mathbf T}_4=\sum_{n=0}^4
	\tilde\kappa_{4,n}2^{n-1}\mathbf T_n$ with \eqref{eq:tildekappa34}.
	Applying the hierarchy variation identity \eqref{eq:linearized-problem-eq}
	to this linear combination gives
	$\partial_{\tilde t_4}(f_{12},f_{21})^\top
	=\mathcal J\widetilde{\mathcal L}_4(f_{12},f_{21})^\top$ for the squared modes.
	The background time factor is
	$\exp(-8\ii\Lambda kQ(\Lambda)\tilde t_4\boldsymbol\sigma_3)$;
	as $Q(\Lambda_1)=0$, the rank-one projector $|\mathbf y_1\rangle\langle\mathbf y_1|/\langle\mathbf y_1|\mathbf y_1\rangle$ in the Darboux matrix is independent of $\tilde t_4$.
	The dressed fundamental matrix is therefore \eqref{eq:pwfms} at $t=0$
	times that same time factor. Squaring retains the spatial columns
	\eqref{eq:p-pm1} and doubles the time exponent:
	\begin{equation}\label{eq:fourth-squared-eigenfunction-relation}
		\mathcal{J}\widetilde{\mathcal{L}}_4\mathbf{P}_{\pm1}\left(\Lambda;x\right)=\mp16\ii\Lambda k(\Lambda)Q(\Lambda)\mathbf{P}_{\pm1}\left(\Lambda;x\right).
	\end{equation}
	For genus-two periodic traveling waves of the
	focusing mKdV equation, Ling and Sun \cite[Sections~3 and~4.1]{LingSun_genus_two_mKdV}
	use squared eigenfunctions to relate the eigenvalues of the linearized
	third- and fifth-order flows and compare their Krein signatures.
	As in Lemma~\ref{lem:periodic-linearized-spectrum}, the spectral problem \eqref{eq:jltilde-n} with $n=4$ can be converted into an eight-dimensional first-order system for $(\mathbf P,\mathbf P_x,\mathbf P_{xx},\mathbf P_{xxx})^\top$. Its coefficient matrix is smooth and $2X$-periodic in $x$ and entire in $\widetilde\Omega_4$.
	
	\begin{lemma}\label{lem:fourth-generic-completeness}
		For every $P\in\Z_+$,
		\begin{equation}\label{eq:complete-fourth-periodic-spectrum}
			\sigma_P\left(\mathcal J\widetilde{\mathcal L}_4\right)
			=\left\{\widetilde\Omega_{4,\pm}(\Lambda):=\mp16\ii\Lambda k(\Lambda)Q(\Lambda):\ \Lambda\in\sigma_P\left(\mathcal L_{\mathrm{Pw}}\right)\right\}.
		\end{equation}
	\end{lemma}
	
	\begin{proof}
		Set $\chi:=-2k$. The spectral-curve identity \eqref{eq:lax-spectral-curve} and \eqref{eq:fourth-squared-eigenfunction-relation} give
		\begin{equation}\label{eq:fourth-flow-dispersion-polynomial}
			\widetilde\Omega_4^2
			+\chi^2\left(\chi^2-4a^2\right)\left(\chi^2-4a^2\cos^2\eta_{1I}\right)^2=0.
		\end{equation}
		Set $\omega=\widetilde\Omega_4$ and $\kappa=a\cos\eta_{1I}$.
		At a generic parameter, the eight simple roots lift to
		$k_j=-\chi_j/2$, $\Lambda_j=\omega/\big(2\ii\chi_j(\chi_j^2-4\kappa^2)\big)$.
		By \eqref{eq:fourth-squared-eigenfunction-relation} these lifts give
		eight spatial solutions with exponents $\nu_j=\ii\chi_j$. For
		$R=\omega^{1/4}\to+\infty$ the scaled roots $\chi_j/R$ tend to the
		eight numbers $\zeta$ satisfying $\zeta^4=\pm\ii$, and
		$2\Lambda_j/\chi_j\to1/(\ii\zeta^4)=\mp1$. Thus on each of
		the two lifts $\Lambda_j/k_j\to\pm1$ there are four distinct limiting
		frequencies. Applying \eqref{eq:periodic-high-frequency-columns}
		through $r=3$, with the same column and row scalings as for $F_3$,
		gives two invertible four-by-four Vandermonde blocks. This proves
		generic independence without assuming completeness in periodic $L^2$.

		For $T=2PX$ put $\mathbf M_{4,P}(\omega)=Y_4(T,\omega)$.
		The normalization \eqref{eq:p-ode-system} and the companion matrix
		$C_8(\omega)$ of \eqref{eq:fourth-flow-dispersion-polynomial} give
		\[
		  \det(\mu\mathbb I_8-\mathbf M_{4,P}(\omega))
		  =\prod_{j=1}^8(\mu-\ee^{\ii T\chi_j})
		  =\det(\mu\mathbb I_8-\exp(\ii T C_8(\omega))).
		\]
		Both determinants are entire and agree at regular values, hence everywhere.
		Periodicity is equivalent to $\chi_j=\ell\pi/(PX)$ for some $\ell\in\Z$.
		For $\omega\ne0$ use the preceding lift; for $\omega=0$ the roots are
		$0,\pm2\kappa$ (double) and $\pm2a$ (simple). Lift these directly by
		$k=-\chi/2$, $\Lambda^2=k^2-a^2$: respectively $k=0$, $Q(\Lambda)=0$
		or $\Lambda=0$. Conversely, every periodic lift gives a periodic multiplier.
		This proves \eqref{eq:complete-fourth-periodic-spectrum}, without division at zero.
	\end{proof}

	The following multiplicity statement concerns the periodic \emph{operator},
	not the dimension of a space of spatial solutions; compare
	\cite{Gardner1993PeriodicEvans,Zumbrun2012PeriodicEvans} and
	\cite[Section~3.4.2]{Sandstede2002}.

	\begin{lemma}[Multiplicity of the periodic Evans function]
	\label{lem:periodic-evans-multiplicity}
	Fix $T>0$ and write $\mathbb T=\R/(T\Z)$. Let $A_4\in\C^{2\times2}$ be a constant invertible matrix,
	and let $A_j(x)\in\C^{2\times2}$, $0\le j\le3$, be smooth
	$T$-periodic matrices. Define
	\[
	 \mathscr A u=A_4\partial_x^4u+\sum_{j=0}^3A_j(x)\partial_x^ju,
	 \quad
	 A=\mathscr A\big|_{\mathcal D(A)},\quad
	 \mathcal D(A)=H^4_{\mathrm{per}}(\mathbb T;\C^2),
	\]
	on $L^2(\mathbb T;\C^2)$. Write $(\mathscr A-\lambda)u=0$ as a first-order
	ODE for $Y=(u,u_x,u_{xx},u_{xxx})^\top$. Let $\Phi(x,\lambda)$ be its
	fundamental matrix with $\Phi(0,\lambda)=\mathbb I_8$, and set
	\[
	 M(\lambda)=\Phi(T,\lambda),\quad
	 D(\lambda)=\det(\mathbb I_8-M(\lambda)).
	\]
	Then $A$ is closed and has compact resolvent, $D$ is entire and not
	identically zero, and $\lambda_0\in\sigma(A)$ if and only if
	$D(\lambda_0)=0$. At every such point,
	\begin{equation}\label{eq:periodic-evans-algebraic-multiplicity}
	 \operatorname{ord}_{\lambda_0}D
	 =\dim_{\C}\bigcup_{k\ge1}\ker(A-\lambda_0)^k.
	\end{equation}
	The powers on the right have their iterated operator domains; hence
	the right-hand side is the algebraic multiplicity of $\lambda_0$.
	\end{lemma}

	The proof in Appendix~\ref{app:periodic-calculations} identifies the jets of the
	periodic boundary matrix with operator chains on their iterated domains.
	For $A=\mathcal J\widetilde{\mathcal L}_4$ the leading coefficient is
	$A_4=\mathcal J=-\ii\boldsymbol\sigma_3$, $T=2PX$, and the lower coefficients
	are smooth periodic. Here $\mathbb T=\mathbb T_P$; changing the period cell conjugates the monodromy.
	Thus $\det(\mathbb I_8-\mathbf M_{4,P}(\omega))$ counts algebraic multiplicities,
	including at $\omega=0$.

	\begin{figure}
		\centering
		\subfigure{
			\begin{overpic}[scale=0.65]{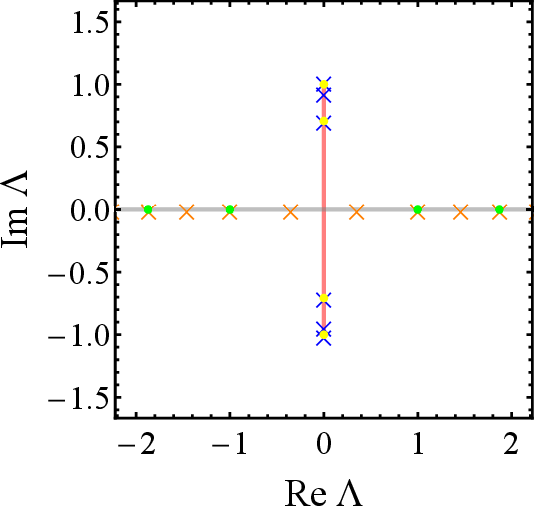}\put(24,88){\color{black}(a)}
		\end{overpic}}\quad \quad
		\subfigure{
			\begin{overpic}[scale=0.65]{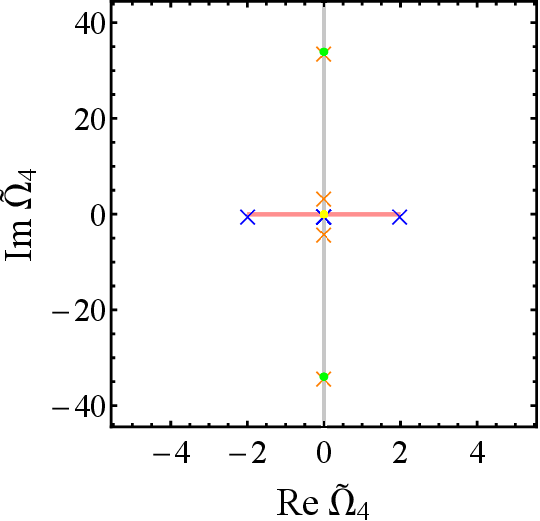}\put(23,89){\color{black}(b)}
		\end{overpic}}
		\caption{\small{(a) The spectral set $\sigma(\mathcal L_{\mathrm{Pw}})=\R\ (\text{gray})\cup\Sigma_{\mathrm c}\ (\text{red})$ and (b) its image under $\widetilde\Omega_{4,\pm}(\Lambda)$ for $a=1$ and $\eta_{1I}=\frac{\pi}{4}$. Circles and crosses mark the subsets $\sigma_P(\mathcal L_{\mathrm{Pw}})$ defined by \eqref{eq:periodic-lax-spectrum} in (a), and their images $\sigma_P(\mathcal J\widetilde{\mathcal L}_4)$ in (b), for $P=1$ and $P=2$, respectively.} Since $\sigma_1(\mathcal L_{\mathrm{Pw}})\subseteq\sigma_2(\mathcal L_{\mathrm{Pw}})$, a blue cross may overlie a green circle.}
		\label{fig:periodic-spectral-curves}
	\end{figure}
	
	For $P>1$, $|\ell|=1$ gives $k=a\cos\eta_{1I}/P\in
	(0,a\cos\eta_{1I})$ and a nonexceptional imaginary Lax point.
	Then $\widetilde\Omega_{4,\pm}\in\R\setminus\{0\}$, excluding
	strict positivity of the fourth-order Hessian on that invariant
	subspace. We therefore restrict its coercivity analysis to $P=1$. These real
	eigenvalues belong to the auxiliary fourth flow, not to the linearized Hirota
	evolution, whose spectrum remains purely imaginary for $P>1$
	(Theorem~\ref{thm:periodic-spectral-stability}).

	For $P=1$, $\ell=0$ gives $\Lambda_{\mathrm c},\Lambda_{\mathrm c}^*$,
	and $|\ell|=1$ gives $\Lambda_1,\Lambda_1^*$, all with
	$\widetilde\Omega_{4,\pm}=0$. The point $\Lambda=0$ contributes
	another zero when $|\ell|\cos\eta_{1I}=1$.
	All remaining indices $|\ell|\ge2$ give nonzero real Lax points
	exactly when $2\cos\eta_{1I}>1$. Hence the following analysis uses
	\begin{equation}\label{eq:full-complex-periodic-range}
		P=1,\quad \eta_{1I}\in\left(0,\frac{\pi}{3}\right),\quad |\theta|<\frac{\pi}{2}.
	\end{equation}
	In this range, for every nonzero real Lax point $\Lambda\in\sigma_P(\mathcal L_{\mathrm{Pw}})$, \eqref{eq:jltilde-n} and \eqref{eq:krein-signature} yield
	\begin{equation*}
		\mathcal{K}_4(\Lambda)=\frac{\widetilde{\Omega}_{4,\pm}}{\widetilde{\Omega}_{3,\pm}}\mathcal{K}_3(\Lambda)=2\Lambda\mathcal K_3(\Lambda)=128X\Lambda^2 k(\Lambda)^2Q(\Lambda)^3>0.
	\end{equation*}
	
	Write $\kappa=a\cos\eta_{1I}$ and
	$\omega=\widetilde\Omega_4\ne0$. The allowed frequencies are
	$\chi=2\kappa\ell$; only $|\ell|\ge2$ can give $\omega\ne0$.
	Set $G(\chi)=\chi^2(\chi^2-4a^2)(\chi^2-4\kappa^2)^2$.
	For $\chi>2a$ each factor is positive and increasing with positive
	derivative, so $G'(\chi)>0$. Since $4\kappa>2a$ and $G$ is even,
	$\omega^2=-G(\chi)$ selects a single pair $\pm|\chi|$, and
	$\omega\in\ii\R$. On both branches $\chi'(\omega)=-2\omega/G'(\chi)\ne0$.
	Hence exactly two factors $1-\ee^{2\ii X\chi}$ vanish, each simply;
	the product of the remaining factors is a unit (their roots stay
	away from the periodic lattice). By Lemma~\ref{lem:periodic-evans-multiplicity}
	the algebraic multiplicity is two.

	Choose the positive real sheet $k=|\chi|/2>a$ and the sign of
	$\Lambda$ for which $\omega=-16\ii\Lambda kQ(\Lambda)$.
	Use $p=\mathbf P_1(\Lambda,k)$ and $q=\mathbf P_{-1}(-\Lambda,k)$,
	with both sheet coordinates shown. They are periodic and have the
	same fourth-flow eigenvalue $\omega$, but their third-flow
	eigenvalues are $\gamma=-8\ii kQ(\Lambda)\ne0$ and $-\gamma$,
	respectively. Put $A_3=\mathcal J\widetilde{\mathcal L}_3$.
	Periodic self-adjointness and $\mathcal J^2=-\mathbb I$ give
	$A_3^*\mathcal J+\mathcal J A_3=0$ on these smooth vectors.
	Here we use the complex inner product
	$(\mathbf f,\mathbf g)_{\C}:=\int_{\mathbb T_1}\mathbf f^\dagger\mathbf g\,\dd x$,
	which is conjugate-linear in its first entry and whose real part is the
	pairing defined above. This yields
	\[
	 0=(-\gamma^*+\gamma)(q,\mathcal Jp)_{\C}
	   =2\gamma(q,\mathcal Jp)_{\C},\quad
	 (q,\widetilde{\mathcal L}_4p)_{\C}
	   =-\omega(q,\mathcal Jp)_{\C}=0 .
	\]
	The real-sheet diagonal calculation above, for either squared
	column, gives the same positive value
	$128X\Lambda^2 k^2 Q(\Lambda)^3$ on $p$ and $q$.
	Thus the Hessian Gram matrix $((r_i,\widetilde{\mathcal L}_4r_j)_{\C})_{i,j=1}^2$, with $(r_1,r_2)=(p,q)$, is positive definite, so the
	two vectors are independent. They exhaust the algebraic eigenspace:
	every nonzero co-periodic eigenvalue is semisimple and its entire
	root space has negative Krein index zero.
	
	\begin{lemma}\label{lem:fourth-kernel-morse-index}
		In the range \eqref{eq:full-complex-periodic-range},
		\begin{equation}\label{eq:fourth-hessian-kernel}
			\ker\widetilde{\mathcal L}_4
			=\operatorname{span}_{\R}\left\{\iota(\partial_x\tilde u_\theta),\iota(\ii\tilde u_\theta),\iota(\partial_\theta\tilde u_\theta)\right\}.
		\end{equation}
		The operator $\widetilde{\mathcal L}_4$ has exactly two negative eigenvalues, counted with multiplicity on the real periodic space.
	\end{lemma}
	
	\begin{proof}
		Set $\kappa:=a\cos\eta_{1I}$. Define $M_{4,1}(\widetilde\Omega_4):=\det(\mathbb I_8-\mathbf M_{4,1}(\widetilde\Omega_4))=\prod_{j=1}^8(1-\ee^{2\ii X\chi_j(\widetilde\Omega_4)})$, where $\mathbf M_{4,1}$ is the analytic monodromy matrix from Lemma~\ref{lem:fourth-generic-completeness}. Near each of $\chi=0,\pm2\kappa$, choose the positive local square root in $h(\chi)=\chi(\chi^2-4\kappa^2)\sqrt{4a^2-\chi^2}$. Equation~\eqref{eq:fourth-flow-dispersion-polynomial} factors as $\widetilde\Omega_4=\pm h(\chi)$, and $h'$ does not vanish there. The analytic inverse-function theorem gives the six branches
		\begin{equation*}
			\chi_{0,\pm}(\widetilde\Omega_4)=\pm\frac{\widetilde\Omega_4}{8a\kappa^2}+\mathcal O\left(\widetilde\Omega_4^2\right),\quad
			\chi_{\sigma,\tau}(\widetilde\Omega_4)=2\sigma\kappa+\tau\frac{\widetilde\Omega_4}{16a\kappa^2\sin\eta_{1I}}+\mathcal O\left(\widetilde\Omega_4^2\right),\quad\sigma,\tau\in\{\pm1\}.
		\end{equation*}
		At $\widetilde\Omega_4=0$ we have $\ee^{2\ii X\chi_{0,\pm}(0)}=1$ and $\ee^{2\ii X\chi_{\sigma,\tau}(0)}=\ee^{\pm2\pi\ii}=1$. The roots $\chi=\pm2a$ do not contribute because $\ee^{\pm4\ii Xa}=\ee^{\pm2\pi\ii a/\kappa}\ne1$ for $1<a/\kappa<2$. Hence $M_{4,1}$ has a zero of order six at $\widetilde\Omega_4=0$, and Lemma~\ref{lem:periodic-evans-multiplicity} implies that the periodic zero eigenvalue of $\mathcal J\widetilde{\mathcal L}_4$ has algebraic multiplicity six, equivalently, a six-dimensional generalized kernel. Differentiating $\widetilde{\mathcal I}_4'(\tilde u_\theta)=0$ with respect to translation, constant phase, and $\theta$ gives
		\begin{equation*}
			\operatorname{span}_{\R}\left\{
			\iota(\partial_x\tilde u_\theta),\
			\iota(\ii\tilde u_\theta),\
			\iota(\partial_\theta\tilde u_\theta)
			\right\}\subseteq\ker\widetilde{\mathcal L}_4=\ker\left(\mathcal J\widetilde{\mathcal L}_4\right).
		\end{equation*}
		
		To obtain the generalized vectors in the Jordan chains and compute the constraint matrix, we seek $\mathbf z_0,\mathbf z_1\in\mathbb X_{\mathrm{per}}^4$ satisfying $\widetilde{\mathcal L}_4\mathbf z_0=\iota(\tilde u_\theta)$ and $\widetilde{\mathcal L}_4\mathbf z_1=\iota(-\ii\partial_x\tilde u_\theta)$. Indeed, for every complex periodic perturbation $v$,
		\begin{equation*}
			\delta\widetilde{\mathcal H}_0(\tilde u_\theta)[v]=\frac12\langle\iota(v),\iota(\tilde u_\theta)\rangle_{L^2},\quad
			\delta\widetilde{\mathcal H}_1(\tilde u_\theta)[v]=\frac12\langle\iota(v),\iota(-\ii\partial_x\tilde u_\theta)\rangle_{L^2}.
		\end{equation*}
		Put
		\begin{equation*}
			A_\theta:=a\Delta_{\eta_{1I},\theta},\quad B_\theta:=a\sin\eta_{1I}\sin\theta,\quad
			\ee^{\ii\alpha_\theta}:=\Delta_{\eta_{1I},\theta}+\ii\sin\eta_{1I}\sin\theta.
		\end{equation*}
		Then $A_\theta^2+B_\theta^2=a^2$ and $A_\theta^2-\kappa^2=a^2\sin^2\eta_{1I}\cos^2\theta>0$. Write $\tilde u_\theta=\ee^{\ii\alpha_\theta}(W-\ii B_\theta)$, where
		\begin{equation}\label{eq:periodic-w-representation}
			W(x):=A_\theta+w(x),\quad w(x):=-\frac{2a\cos^2\eta_{1I}} {\Delta_{\eta_{1I},\theta}-\sin\eta_{1I}\cos\theta\cos\left(2\kappa x\right)}\neq0.
		\end{equation}
		Direct differentiation of $w$ gives
		\begin{equation}\label{eq:periodic-w-first-integrals}
			w_{xx}+2w^3+6A_\theta w^2+4\kappa^2w=0,\quad w_x^2=-w^2\left(w^2+4A_\theta w+4\kappa^2\right).
		\end{equation}
		Write $v=\ee^{\ii\alpha_\theta}(f+\ii g)$, where $f$ and $g$ are real, and let $\widehat{\mathcal L}_4$ denote the real $2\times2$ representation of $\widetilde{\mathcal L}_4$ in these coordinates. In the coordinates above, constructing $\mathbf z_0$ and $\mathbf z_1$ reduces to finding periodic functions $f_0,g_0,f_1$, and $g_1$ satisfying
		\begin{equation}\label{eq:verified-fourth-inverse-equations}
			\widehat{\mathcal L}_4\begin{pmatrix}f_0\\g_0\end{pmatrix}=\begin{pmatrix}W\\-B_\theta\end{pmatrix},\quad
			\widehat{\mathcal L}_4\begin{pmatrix}f_1\\g_1\end{pmatrix}=\begin{pmatrix}0\\-w_x\end{pmatrix}.
		\end{equation}
		Using \eqref{eq:periodic-w-first-integrals} and $w\ne0$, direct substitution shows that \eqref{eq:verified-fourth-inverse-equations} admits the following smooth periodic solutions:
		\begin{align*}
			f_0&=\frac{1}{160\left(A_\theta^2-\kappa^2\right)}
			\left(\frac{4}{w}-\frac{2}{A_\theta}+\frac{2w}{A_\theta^2-\kappa^2}+\frac{w^2}{A_\theta\left(A_\theta^2-\kappa^2\right)}\right),\quad g_0=0,\\
			f_1&=-\frac{w_xA_\theta B_\theta}{24\left(A_\theta^2-\kappa^2\right)\left(a^2+\kappa^2\right)w^2},\quad
			g_1=-\frac{w_x\left(A_\theta^2-\kappa^2+A_\theta w\right)}{24\left(A_\theta^2-\kappa^2\right)\left(a^2+\kappa^2\right)w^2}.
		\end{align*}
		Eq.~\eqref{eq:verified-fourth-inverse-equations} then implies
		\begin{equation}\label{eq:fourth-inverse-directions}
			\widetilde{\mathcal L}_4\mathbf z_0=\iota(\tilde u_\theta),\quad\widetilde{\mathcal L}_4\mathbf z_1=\iota(-\ii\partial_x\tilde u_\theta),
		\end{equation}
		where
		\begin{equation*}
			\mathbf z_0:=\iota\left(\ee^{\ii\alpha_\theta}f_0\right)\in\mathbb X_{\mathrm{per}}^4,\quad
			\mathbf z_1:=\iota\left(\ee^{\ii\alpha_\theta}\left(f_1+\ii g_1\right)\right)
			\in\mathbb X_{\mathrm{per}}^4.
		\end{equation*}
		
		To construct the third chain, vary $\widehat a$ near $a$ while fixing $\kappa$ and $\theta$. Choose $\eta(\widehat a)$ so that $\widehat a\cos\eta(\widehat a)=\kappa$. Let $u_{\widehat a,\theta}$ be the profile \eqref{eq:periodic-stationary-profile} with $(a,\eta_{1I})$ replaced by $(\widehat a,\eta(\widehat a))$. Its fundamental period remains $2X=\pi/\kappa$, so
		\begin{equation*}
			\mathbf z_2:=
			\left.\partial_{\widehat a}~\iota(u_{\widehat a,\theta})\right|_{\widehat a=a}
			\in\mathbb X_{\mathrm{per}}^4.
		\end{equation*}
		At fixed $\kappa$, define the parameter-dependent conserved functional
		\begin{equation*}
			\widetilde{\mathcal I}_{4,\widehat a}(u)
			:=\widetilde{\mathcal H}_4(u)
			+\left(6\widehat a^2-4\kappa^2\right)\widetilde{\mathcal H}_2(u)
			+\left(6\widehat a^4-8\widehat a^2\kappa^2\right)\widetilde{\mathcal H}_0(u).
		\end{equation*}
		Then $\widetilde{\mathcal I}_{4,a}=\widetilde{\mathcal I}_4$ and
		$\widetilde{\mathcal I}_{4,\widehat a}'(u_{\widehat a,\theta})=0$,
		where the prime denotes variation with respect to $u$.
		Direct differentiation with respect to $\theta$ gives
		\begin{equation*}
			\ii\left(\partial_x^2\tilde u_\theta+2\left(|\tilde u_\theta|^2-a^2\right)\tilde u_\theta\right)
			=4A_\theta\sqrt{A_\theta^2-\kappa^2}\,
			\partial_\theta\tilde u_\theta.
		\end{equation*}
		At fixed $\kappa$, the integration interval does not change. Differentiating $\widetilde{\mathcal I}_{4,\widehat a}'(u_{\widehat a,\theta})=0$ with respect to $\widehat a$ at $\widehat a=a$, and using the preceding identity, gives
		\[
		\begin{aligned}
		 \widetilde{\mathcal L}_4\mathbf z_2
		 &=-12a\,\iota(\widetilde{\mathcal H}_2'(\tilde u_\theta))
		   -(24a^3-16a\kappa^2)\iota(\tilde u_\theta)\\
		 &=-48aA_\theta\sqrt{A_\theta^2-\kappa^2}\,
		  \iota(\ii\partial_\theta\tilde u_\theta)+16a\kappa^2\iota(\tilde u_\theta).
		\end{aligned}
		\]
		Together with \eqref{eq:fourth-inverse-directions}, this yields the three chains
		\begin{equation}\label{eq:three-fourth-jordan-chains}
			\mathcal J\widetilde{\mathcal L}_4\left(-\mathbf z_1\right)=\iota(\partial_x\tilde u_\theta),\quad
			\mathcal J\widetilde{\mathcal L}_4\left(-\mathbf z_0\right)=\iota(\ii\tilde u_\theta),\quad
			\mathcal J\widetilde{\mathcal L}_4
			\left(\frac{16a\kappa^2\mathbf z_0-\mathbf z_2}
			{48aA_\theta\sqrt{A_\theta^2-\kappa^2}}\right) =\iota(\partial_\theta\tilde u_\theta).
		\end{equation}
		The translation tangent is odd and nonzero, while the phase and shape tangents are even. If $\partial_\theta\tilde u_\theta=c\,\ii\tilde u_\theta$ for some $c\in\R$, differentiating $\tilde u_\theta=\ee^{\ii\alpha_\theta}(W-\ii B_\theta)$ and taking imaginary parts after rotation gives $-\partial_\theta B_\theta=(c-\partial_\theta\alpha_\theta)W(x)$. This is impossible because $W$ is nonconstant and $\partial_\theta B_\theta=a\sin\eta_{1I}\cos\theta>0$. Thus the three kernel vectors are linearly independent.
		All chain vectors are fixed by the conjugation $\mathcal E$,
		so real independence of the three heads implies complex
		independence. Applying $\mathcal J\widetilde{\mathcal L}_4$ to a
		relation among the heads and their three preimages in
		\eqref{eq:three-fourth-jordan-chains} first kills the coefficients of
		the preimages, and then all remaining coefficients vanish. These
		six vectors exhaust the complex root space by its Evans multiplicity.
		Thus there are exactly three Jordan blocks of size two, with
		no longer chain and no additional kernel vector. Taking the fixed
		space gives the following real generalized kernel:
		\begin{equation*}
			\operatorname{gker}
			\left(\mathcal J\widetilde{\mathcal L}_4\right)=\operatorname{span}_{\R}\left\{
			\iota(\partial_x\tilde u_\theta),\iota(\ii\tilde u_\theta),
			\iota(\partial_\theta\tilde u_\theta),
			\mathbf z_0,\mathbf z_1,\mathbf z_2\right\}.
		\end{equation*}
		As $\mathcal J$ is invertible, $\ker(\mathcal J\widetilde{\mathcal L}_4)=\ker\widetilde{\mathcal L}_4$, and restriction to the real space gives \eqref{eq:fourth-hessian-kernel}.
		
		It remains to count negative eigenvalues.
		The periodic averages in Appendix~\ref{app:periodic-calculations}
		give the constraint matrix on $\operatorname{span}_{\R}\{\mathbf z_0,\mathbf z_1\}$:
		\begin{equation}\label{eq:exact-periodic-constraint-matrix}
			\mathbf H:=\begin{pmatrix}
				\langle\widetilde{\mathcal L}_4\mathbf z_0,\mathbf z_0\rangle_{L^2}&
				\langle\widetilde{\mathcal L}_4\mathbf z_0,\mathbf z_1\rangle_{L^2}\\
				\langle\widetilde{\mathcal L}_4\mathbf z_1,\mathbf z_0\rangle_{L^2}&
				\langle\widetilde{\mathcal L}_4\mathbf z_1,\mathbf z_1\rangle_{L^2}
			\end{pmatrix}
			=\operatorname{diag}\left( -\dfrac{\pi}{40a^3\cos^3\eta_{1I}}, -\dfrac{\pi\cos\eta_{1I}}{3a\left(1+\cos^2\eta_{1I}\right)}
			\right).
		\end{equation}
		Thus $n(\widetilde{\mathcal L}_4)\ge2$ at every interior profile.
		For the upper bound, keep $a,\eta_{1I}$ and hence $\kappa=a\cos\eta_{1I}$ and
		the period fixed. As $\theta\uparrow\pi/2$, \eqref{eq:periodic-stationary-profile}
		converges in $C^\infty$ to a constant of modulus $a$. A fixed phase rotation
		takes that constant to $a$ and preserves the spectrum of each Hessian.
		Write $L_\theta$ for the rotated scalar real Hessian and
		$L_*=\widetilde{\mathcal I}_4''(a)$ for its endpoint.
		Substitution of \eqref{eq:tildekappa34} in the second variation gives
		the following Fourier multipliers on real and imaginary parts:
		\begin{equation}\label{eq:periodic-endpoint-multipliers}
		\begin{aligned}
		\lambda_R(\xi)&=(4a^2-\xi^2)(4\kappa^2-\xi^2),\\
		\lambda_I(\xi)&=-\xi^2(4\kappa^2-\xi^2),\quad \xi=2n\kappa,\quad n\in\Z .
		\end{aligned}
		\end{equation}
		At $n=0$ only the imaginary constant is neutral. At $|n|=1$
		the sine and cosine in each component are neutral, while $|n|\ge2$
		gives $|\xi|\ge4\kappa>2a$ and both multipliers are positive.
		Thus $L_*$ is nonnegative with a five-dimensional real kernel and
		a positive gap on its orthogonal complement.

		These self-adjoint operators have common domain $H^4_{\rm per}$,
		compact resolvent and principal part $\partial_x^4$. The lower-order
		coefficients vary continuously, including at the endpoint, so
		$L_\theta$ is continuous as a map of the parameter into
		$\mathcal L(H^4_{\rm per},L^2_{\rm per})$. The resolvent identity at
		$\ii$ on the complexification gives norm-resolvent continuity.
		Integration by parts and interpolation give, locally uniformly in the parameter,
		$\langle h,L_\theta h\rangle\ge\tfrac12\|h_{xx}\|_2^2-C\|h\|_2^2$.
		Choose $0<\delta$ below the first positive eigenvalue of $L_*$. By
		continuity of the spectral projection on $(-C-1,\delta)$, its rank
		remains five near the endpoint, and the uniform lower bound puts
		every nonpositive eigenvalue in this cluster. Three are exactly zero
		by \eqref{eq:fourth-hessian-kernel}, leaving at most two negative
		eigenvalues. Combined with the negative constraint block this gives
		index two near the endpoint. At any interior parameter, the same
		projection argument about zero, now with constant nullity three,
		prevents an eigenvalue from crossing zero. The index is therefore
		two throughout the connected interval $|\theta|<\pi/2$.
	\end{proof}
	
	\subsection{Co-periodic orbital stability of periodic waves}\label{subsec:periodic-orbital-stability}

	We prove Theorem~\ref{thm:complex-interior-orbital-control}
	with respect to the full family $\mathcal M_{\rm Pw}^{(\eta_{1I})}$.
	We first establish global well-posedness of the periodic Hirota
	equation in $H^2_{\mathrm{per}}(\mathbb T_P;\C)$.
	
	\begin{prop} \label{prop:periodic-cauchy-flow}
		For every $\eta_{1I}\in(0,\frac{\pi}{2})$, every $P\in\Z_+$, and every integer $s\ge2$, the Cauchy problem for the Hirota equation \eqref{eq:hirotau-xi} with $u_0\in H^s_{\mathrm{per}}(\mathbb T_P;\C)$ has a unique maximal solution
		\begin{equation*}
			u\in C\left(\left(-T_-,T_+\right);H^s_{\mathrm{per}}\left(\mathbb T_P;\C\right)\right)
			\cap C^1\left(\left(-T_-,T_+\right);H^{s-3}_{\mathrm{per}}\left(\mathbb T_P;\C\right)\right),
		\end{equation*}
		where $(-T_-,T_+)$ is its maximal lifespan and $u(0)=u_0$.
		At $s=2$, the time derivative takes values in $H^{-1}_{\mathrm{per}}$,
		the dual of $H^1_{\mathrm{per}}$ with respect to the $L^2$ pairing.
		At either finite endpoint, the following blow-up alternative holds with the limit taken from within the lifespan:
		\begin{equation} \label{eq:periodic-blowup-alternative}
			T_\pm<\infty\quad\Longrightarrow\quad
			\limsup_{t\to\pm T_\pm}\|u(t)\|_{H^s_{\mathrm{per}}}=\infty.
		\end{equation}
		The solution depends continuously on $u_0$ in $H^s_{\mathrm{per}}$ on every compact subinterval of its lifespan. If $s=2$, then $T_-=T_+=\infty$ for every $u_0\in H^2_{\mathrm{per}}(\mathbb T_P;\C)$.
	\end{prop}
	
	\begin{proof}
		Eq.~\eqref{eq:hirotau-xi} on $\mathbb T_P$ is
		\begin{equation}\label{eq:periodic-cauchy-equation}
			u_t+u_{xxx}+6|u|^2u_x -2a^2\left(1+2\sin^2\eta_{1I}\right)u_x=0,
			\quad u(0)=u_0\in H^s_{\mathrm{per}}\left(\mathbb T_P;\C\right).
		\end{equation}
		Set $v(x,t):=u(x-2a^2(1+2\sin^2\eta_{1I})t,t)$. This periodic translation transforms \eqref{eq:periodic-cauchy-equation} into the complex mKdV equation
		\begin{equation*}
			v_t+v_{xxx}+6|v|^2v_x=0,
			\quad v(0)=u_0.
		\end{equation*}
		For every period and integer $s\ge2$, Theorem~2.1 of \cite{complex_mKdV_periodic_stability} gives forward local well-posedness with the stated regularity and a lifespan controlled by the $H^s_{\mathrm{per}}$ norm. The symmetry $(x,t)\mapsto(-x,-t)$ gives backward well-posedness. Translating back and restarting the flow yield the maximal interval and blow-up alternative \eqref{eq:periodic-blowup-alternative}.
		
		At $s=2$, $u_{xxx}=\partial_x u_{xx}$ is continuous in time with values
		in $H^{-1}_{\mathrm{per}}$, whereas $u_x$ and $|u|^2u_x$ are continuous
		in $H^1_{\mathrm{per}}$, since $H^1_{\mathrm{per}}$ is an algebra.
		Thus \eqref{eq:periodic-cauchy-equation} holds in $H^{-1}_{\mathrm{per}}$.
		The conservation laws pass from smooth data to $H^2_{\mathrm{per}}$ data
		by density, continuous dependence, and continuity of the functionals in
		$H^2_{\mathrm{per}}$.
		For $s=2$, \eqref{eq:periodic-conserved-quantities} gives $\|u(t)\|_2=\|u_0\|_2$ and conservation of $\widetilde{\mathcal I}_4$. The densities of $\widetilde{\mathcal H}_2$ and $\widetilde{\mathcal H}_4$ and \eqref{eq:tildekappa34} imply
		\begin{equation*}
			\widetilde{\mathcal I}_4\left(u(t)\right)\ge
			\tfrac12\|u_{xx}(t)\|_2^2
			-C\int_{\mathbb T_P}|u|^2|u_x|^2\,\dd x -C\int_{\mathbb T_P}|u|^4\,\dd x-C,
		\end{equation*}
		where $C$ depends only on the fixed parameters, period, and $\|u_0\|_2$. Periodic interpolation and integration by parts give $\|u\|_\infty^2\le C(1+\|u_{xx}\|_2^{1/2})$ and $\|u_x\|_2^2\le\|u_0\|_2\|u_{xx}\|_2$. Hence the two integrals above are bounded by $C(1+\|u_{xx}\|_2^{3/2})$ and $C(1+\|u_{xx}\|_2^{1/2})$, respectively. Young's inequality yields
		\begin{equation*}
			\widetilde{\mathcal I}_4\left(u(t)\right)\ge\tfrac14\|u_{xx}(t)\|_2^2-C.
		\end{equation*}
		Conservation of $\widetilde{\mathcal I}_4$ and $\widetilde{\mathcal H}_0$ now bounds $\|u(t)\|_{H^2_{\mathrm{per}}}$ on the maximal lifespan, so \eqref{eq:periodic-blowup-alternative} gives $T_-=T_+=\infty$.
	\end{proof}
	
	We next convert the spectral information in Lemma~\ref{lem:fourth-kernel-morse-index} into the constrained coercivity needed for the orbital-stability argument. For $\mathbf h,\mathbf k\in\mathbb X_{\mathrm{per}}^2$, the notation $\langle\mathbf h,\widetilde{\mathcal L}_4\mathbf k\rangle_{L^2}$ below denotes the closed Hessian form obtained by integration by parts. It agrees with the usual $L^2$ pairing when $\mathbf k\in\mathbb X_{\mathrm{per}}^4$.
	
	\begin{lemma}\label{lem:fourth-constrained-coercivity}
		In the range \eqref{eq:full-complex-periodic-range}, define
		\begin{equation*}
			\mathbb Y:=\left\{\mathbf h\in\mathbb X_{\mathrm{per}}^2\cap\left(\ker\widetilde{\mathcal L}_4\right)^\perp:
			\langle\mathbf h,\iota(\tilde u_\theta)\rangle_{L^2}
			=\langle\mathbf h,\iota(-\ii\partial_x\tilde u_\theta)\rangle_{L^2}=0\right\}.
		\end{equation*}
		Then there exists $\delta_*>0$ such that
		\begin{equation*}
			\langle\mathbf h,\widetilde{\mathcal L}_4\mathbf h\rangle_{L^2}
			\ge\delta_*\|\mathbf h\|_{\mathbb X_{\mathrm{per}}^2}^2,
			\quad\mathbf h\in\mathbb Y.
		\end{equation*}
	\end{lemma}
	
	\begin{proof}
		Let $\mathbf z_j^\perp$ be the $L^2$-orthogonal projection onto $(\ker\widetilde{\mathcal L}_4)^\perp$ of the vectors $\mathbf z_j$, $j=0,1$, constructed in the proof of Lemma~\ref{lem:fourth-kernel-morse-index}. Equation~\eqref{eq:fourth-inverse-directions} gives $\widetilde{\mathcal L}_4\mathbf z_0^\perp=\iota(\tilde u_\theta)$ and $\widetilde{\mathcal L}_4\mathbf z_1^\perp=\iota(-\ii\partial_x\tilde u_\theta)$. The matrix \eqref{eq:exact-periodic-constraint-matrix} is negative definite, so $\mathcal N=\operatorname{span}_{\R}\{\mathbf z_0^\perp,\mathbf z_1^\perp\}$ is a two-dimensional negative subspace. Since the constraints defining $\mathbb Y$ are $\langle\mathbf h,\widetilde{\mathcal L}_4\mathbf z_j^\perp\rangle_{L^2}=0$, invertibility of $\mathbf H$ gives
		\begin{equation*}
			\mathbb X_{\mathrm{per}}^2\cap\left(\ker\widetilde{\mathcal L}_4\right)^{\perp}
			=\mathcal N\oplus\mathbb Y,\quad
			\langle\mathbf h,\widetilde{\mathcal L}_4\mathbf n\rangle_{L^2}=0,
			\quad\mathbf n\in\mathcal N,\ \mathbf h\in\mathbb Y.
		\end{equation*}
		If some $\mathbf h\in\mathbb Y$ satisfied $\langle\mathbf h,\widetilde{\mathcal L}_4\mathbf h\rangle_{L^2}<0$, then $\mathcal N\oplus\operatorname{span}_{\R}\{\mathbf h\}$ would be a three-dimensional negative subspace, contrary to Lemma~\ref{lem:fourth-kernel-morse-index}. Hence the Hessian form is nonnegative on $\mathbb Y$.
		Denote this form by $q$. If $q(\mathbf h,\mathbf h)=0$
		for $\mathbf h\in\mathbb Y$, apply nonnegativity to
		$\mathbf h+t\mathbf g$ for all real $t$ and $\mathbf g\in\mathbb Y$:
		the linear term gives $q(\mathbf h,\mathbf g)=0$. The displayed
		decomposition and form-orthogonality to the kernel now give
		$q(\mathbf h,\cdot)=0$ on the whole form domain. By the
		representation of the closed form, $\mathbf h$ lies in the operator
		kernel, and $\mathbf h\perp\ker\widetilde{\mathcal L}_4$ forces
		$\mathbf h=0$. Fourth-order ellipticity gives constants $c_0,C_0>0$ such that
		\begin{equation}\label{eq:fourth-hessian-elliptic-estimate}
			q(\mathbf h,\mathbf h)
			\ge c_0\|\mathbf h\|_{\mathbb X_{\mathrm{per}}^2}^2
			   -C_0\|\mathbf h\|_{\mathbb X_{\mathrm{per}}}^2,
			\quad \mathbf h\in\mathbb X_{\mathrm{per}}^2.
		\end{equation}
		If the asserted coercivity failed, there would be $\mathbf h_n\in\mathbb Y$ with $\|\mathbf h_n\|_{\mathbb X_{\mathrm{per}}^2}=1$ and $q(\mathbf h_n,\mathbf h_n)\to0$.
		After passage to a subsequence,
		$\mathbf h_n\rightharpoonup\mathbf h$ in $\mathbb X_{\mathrm{per}}^2$
		and $\mathbf h_n\to\mathbf h$ in $\mathbb X_{\mathrm{per}}$; the defining constraints
		pass to the limit. By \eqref{eq:fourth-hessian-elliptic-estimate},
		$\mathbf v\mapsto q(\mathbf v,\mathbf v)+C_0\|\mathbf v\|_{\mathbb X_{\mathrm{per}}}^2$
		is a continuous nonnegative quadratic form on $\mathbb X_{\mathrm{per}}^2$,
		hence weakly lower semicontinuous.
		Thus $q(\mathbf h,\mathbf h)\le0$ and strict positivity on $\mathbb Y$
		forces $\mathbf h=0$. Since $\|\mathbf h_n\|_{\mathbb X_{\mathrm{per}}}\to0$,
		the elliptic estimate contradicts $\|\mathbf h_n\|_{\mathbb X_{\mathrm{per}}^2}=1$.
		The same contradiction is uniform on
		a compact set of interior $\theta$: pass to $\theta_n\to\theta_*$
		and use convergence of the three kernel tangents and two constraint
		gradients in $\mathbb X_{\mathrm{per}}$. The forms converge in norm on the common
		form domain $\mathbb X_{\mathrm{per}}^2$ by smooth coefficient dependence, so the argument
		applies with the limiting form and constraints. No bound uniform
		up to a constant-wave endpoint is claimed here.
	\end{proof}
	
	For $|\theta|<\pi/2$,
	Lemma~\ref{lem:fourth-constrained-coercivity} gives a quadratic lower
	bound on the complement of the Hessian kernel once the two linearized
	constraints are imposed. As $\theta\to\pm\pi/2$, however, the profiles
	approach the constant background up to phase. At the constant profile
	$u\equiv a$, the first Fourier harmonics lie in the Hessian kernel,
	and both constraint differentials vanish on them. Thus the quadratic estimate gives
	no control in these directions.

	To retain the information lost by
	linearizing the constraints, we add their squares to the action
	$\widetilde{\mathcal I}_4$. The corresponding construction with one
	constraint is used by Stuart~\cite[p.~357, formula~(LF)]{Stuart2008Orbital}
	for standing waves and by Alves, Natali, and Pastor~\cite{AlvesNataliPastor2019}
	for periodic traveling waves. Both constraints vanish on our wave family:
	in \eqref{eq:periodic-w-representation},
	$|\tilde u_\theta|^2-a^2=2A_\theta w+w^2$ has mean zero by the
	period averages in Appendix~\ref{app:periodic-calculations}, and
	the momentum density is odd for the centered wave. Thus $\mathscr F$ agrees with the
	action there but penalizes departures from the constraint surface.
	Along the first harmonics the penalties enter at fourth order. The
	quartic term identifies the limiting zero directions, but an additive
	Taylor error cannot control the action arbitrarily close to them.
	In the proof of Lemma~\ref{lem:periodic-endpoint-coercivity}, we apply
	the following estimate to the two circles traced by the exact waves
	on each small sphere in the first-harmonic space. It bounds the rescaled
	action below by the squared angular distance to these circles,
	uniformly in the radius.

	\begin{lemma}[Control near moving critical circles]\label{lem:moving-critical-circles}
	Let $S$ be a finite-dimensional unit sphere with its round metric.
	Suppose $F_\rho\to F_0$ in $C^2(S)$ as $\rho\downarrow0$,
	$F_0\ge0$, and $F_0^{-1}(0)=\Sigma_0$ is the union of two disjoint
	embedded circles. Assume that the spherical Hessian of $F_0$ is
	positive definite normal to $\Sigma_0$. Let $\Sigma_\rho$ be two
	embedded circles whose parametrizations converge in $C^2$ to those
	of $\Sigma_0$. If $F_\rho=0$ and $\dd F_\rho=0$ on $\Sigma_\rho$,
	then for some $c>0$ and all sufficiently small $\rho>0$,
	\[
	F_\rho(\omega)\ge c\,\operatorname{dist}_S(\omega,\Sigma_\rho)^2,
	\quad \omega\in S .
	\]
	\end{lemma}
	\begin{proof}
	Compactness of the unit normal bundle of $\Sigma_0$ and the two
	$C^2$ convergences give $b,r_*>0$, independent of small $\rho$, such
	that $(F_\rho\circ\gamma)''(s)\ge b$ for $0\le s\le r_*$ along every
	unit-speed normal geodesic issuing from $\Sigma_\rho$. For
	$d=\operatorname{dist}_S(\omega,\Sigma_\rho)<r_*$, a shortest
	geodesic from a nearest point is normal. Both initial Taylor terms
	vanish, giving $F_\rho(\omega)\ge bd^2/2$. If $d\ge r_*$, Hausdorff
	convergence gives $\operatorname{dist}_S(\omega,\Sigma_0)\ge r_*/2$.
	On that compact set, $F_0$ has a positive minimum, so uniform
	convergence and boundedness of $d$ give the claim there as well.
	\end{proof}

	\begin{lemma}\label{lem:periodic-endpoint-coercivity}
		Fix $P=1$ and $\eta_{1I}\in(0,\frac{\pi}{3})$. For sufficiently
		large positive $\mu_0,\mu_1$, set
		\[
		\mathscr F:=\widetilde{\mathcal I}_4+
		\mu_0(\widetilde{\mathcal H}_0)^2+
		\mu_1(\widetilde{\mathcal H}_1)^2.
		\]
		There exist $c,\delta>0$ such that
		\[
		\mathscr F(u)-\mathscr F(a)\ge
		c\bigl(d^2_{\mathrm{per}}(u,\mathcal M_{\mathrm{Pw}}^{(\eta_{1I})})\bigr)^4
		\]
		whenever $\inf_\varphi\|u-a\ee^{\ii\varphi}\|_{H^2_{\mathrm{per}}}<\delta$.
	\end{lemma}
	
	\begin{proof}
		Write $\eta=\eta_{1I}$, $\nu=\cos\eta>1/2$, $y=2a\nu x$,
		and $H^2=H^2_{\mathrm{per}}(\mathbb T_1;\C)$. By phase
		invariance, normalize the mean of $u$ to be positive real.
		The renormalized densities and background stationarity give
		$\mathscr F(a)=\mathscr F'(a)=0$.

		Set $\mathcal Z=\operatorname{span}_{\R}
		\{\cos y,\sin y,\ii\cos y,\ii\sin y\}$ and
		$\mathcal W=H^2\cap(\R\ii\oplus\mathcal Z)^\perp$, with
		orthogonality in the real $L^2$ pairing.
		The multipliers
		\eqref{eq:periodic-endpoint-multipliers} for the unpenalized Hessian,
		with $\kappa=a\nu$ and $\nu>1/2$, grow as the fourth power of the
		frequency and are positive on $\mathcal W$. Hence
		\[
		\delta^2\mathscr F(a)[h,h]
		=\langle h,\widetilde{\mathcal L}_4(a)h\rangle
		+2\mu_0a^2\langle h,1\rangle^2
		\ge c\|h\|_{H^2}^2,\quad h\in\mathcal W.
		\]
		Since $\mathscr F$ is real analytic on $H^2$, Lax--Milgram
		and the analytic implicit-function theorem give a unique
		analytic $\Psi:\mathcal Z\supset B_\delta(0)\to\mathcal W$
		with $\Psi(0)=D\Psi(0)=0$ and
		$\mathscr F'(a+\zeta+\Psi(\zeta))|_{\mathcal W}=0$.
		Write $u=a+\zeta+\Psi(\zeta)+h$, $h\in\mathcal W$. The first
		variation along $h$ vanishes at the graph point; continuity of
		$\mathscr F''$ preserves the lower bound on $\mathcal W$ along the
		short segment from the graph point to $u$. Taylor's integral formula
		therefore yields
		\[
		\begin{aligned}
		\mathscr F(u)-\mathscr F(a)&\ge f(\zeta)+c\|h\|_{H^2}^2,\\
		f(\zeta)&:=\mathscr F(a+\zeta+\Psi(\zeta))-\mathscr F(a).
		\end{aligned}
		\]

		Up to translation, write
		$\zeta=a\ee^{\ii\vartheta}(r\cos y+\ii\tau\sin y)$ with $r\ge|\tau|$:
		choose orthogonal principal axes for the two real Fourier coefficient
		vectors and retain the orientation in the sign of $\tau$. Put
		$A=\cos^2\vartheta-\nu^2$, $B=\sin^2\vartheta-\nu^2$,
		$S=Ar^2+B\tau^2$ and $D=8a^3\nu^3+\mu_0\pi$. To identify the
		\emph{reduced} coefficient, put $B_2=\mathscr F''(a)|_{\mathcal W\times\mathcal W}$
		and $\ell_\zeta(h)=\tfrac12\mathscr F'''(a)[\zeta,\zeta,h]$.
		Twice differentiating the complementary equation gives
		$B_2(w_2,h)=-\ell_\zeta(h)$ for all $h\in\mathcal W$, where
		$w_2=\tfrac12D^2\Psi(0)[\zeta,\zeta]$. Since
		$\mathscr F''(a)[\zeta,\cdot]=0$, the coefficient of $t^4$ at
		$a+t\zeta+t^2w$ is
		\[
		\tfrac12 B_2(w,w)+\ell_\zeta(w)
		          +\tfrac1{24}\mathscr F^{(4)}(a)[\zeta,\zeta,\zeta,\zeta].
		\]
		Its value at $w_2$ is $f_4(\zeta)$; by coercivity, this is the
		minimum over \emph{all} of $\mathcal W$. Products of two first
		harmonics and their derivatives have only frequencies $0,\pm2$.
		Hence $\ell_\zeta$ annihilates all other modes, and the diagonal
		Fourier form $B_2$ gives $w_2$ only a real constant and second
		harmonics. This justifies minimizing exactly the squares in
		\eqref{eq:endpoint-completed-squares}.
		Their minimum gives the quartic Taylor polynomial
		$f_4=(\pi a^5/\nu)\mathcal Q_\mu$, where
		\[
		  \mathcal Q_\mu=\lambda_0 S^2+\lambda_1 r^2\tau^2,\quad
		  \lambda_0=\frac{3(\mu_0\pi-40a^3\nu^3)}{4\nu^2D},\quad
		  \lambda_1=\frac{\mu_1\pi\nu}{a}-3(1+\nu^2).
		\]
		Choose the penalties to make both coefficients positive. Since
		$|B|\le1$ and $|\tau|\le r$, $A^2r^4\le2S^2+2r^2\tau^2$,
		so $\mathcal Q_\mu\ge c(A^2r^4+r^2\tau^2)$.
		On the real $L^2$-unit sphere
		$S(\mathcal Z)$, its zero set consists of the two translation
		circles $\tau=0$, $\vartheta=\pm\eta\pmod\pi$.
		Near either zero circle, the parameters \((\vartheta,\tau)\),
		together with translation, give smooth local coordinates on the unit
		sphere; the sphere condition determines \(r>0\).
		At \(\tau=0\), \(\vartheta=\pm\eta\pmod\pi\), the quadratic
		part of \(\mathcal Q_\mu\) in the two transverse variables is
		\[
		\lambda_0r^4\sin^2(2\eta)(\delta\vartheta)^2
		+\lambda_1r^2\tau^2.
		\]
		It is positive definite because \(0<\eta<\pi/3\) and
		\(\lambda_0,\lambda_1>0\). Translation invariance and compactness
		of the two circles make this positivity uniform along them.

		Phase-normalizing \eqref{eq:periodic-stationary-profile} gives,
		as $\theta\to\pm\pi/2$,
		\[
		\ee^{\ii\varphi(\theta)}\tilde u_\theta
		=a+2a\sin\eta\cos\theta\,\ee^{\mp\ii\eta}\cos y
		+O_{H^2}(\cos^2\theta).
		\]
		Put $s=\cos\theta$. On each branch, the normalization is analytic in $s$, and the projection radius satisfies $\rho(s)=2a\sin\eta\,\|\cos y\|_2\,s+O(s^2)$. Since $\rho'(0)>0$, each sufficiently small positive radius occurs on both branches.
		The identities $\widetilde{\mathcal I}_4'(\tilde u_\theta)=0$
		and $\widetilde{\mathcal H}_0(\tilde u_\theta)
		=\widetilde{\mathcal H}_1(\tilde u_\theta)=0$, together
		with the endpoint limit, imply
		$\mathscr F(\tilde u_\theta)=\mathscr F(a)$ and
		$\mathscr F'(\tilde u_\theta)=0$.
		Uniqueness of $\Psi$ places these waves and their translates
		on its graph. Each centered wave is even in $y$; hence its first
		harmonic is $b_\pm(s)\cos y$, where the expansion above gives
		$b_\pm(s)=2a\sin\eta\,\ee^{\mp\ii\eta}s+O(s^2)$.
		At radius $\rho=|b_\pm(s)|\,\|\cos y\|_2>0$, let $s_\pm(\rho)$
		be the inverse on the corresponding branch and put
		$\alpha_\pm(\rho)=\arg b_\pm(s_\pm(\rho))$, chosen near $\mp\eta$.
		The exact normalized projections and their translates are therefore
		the two great circles
		\[
		\mathcal C_\rho=\bigcup_{\sigma=\pm}
		\left\{\frac{\ee^{\ii\alpha_\sigma(\rho)}\cos(y-\gamma)}
		                   {\|\cos y\|_2}:\ \gamma\in\R/(2\pi\Z)\right\}.
		\]
		Their parametrizations and first two $\gamma$-derivatives converge
		uniformly to those of the distinct limiting circles, since
		$\alpha_\pm(\rho)\to\mp\eta$ and $0<2\eta<\pi$.

		For small $\rho>0$, define the function $G_\rho$ on the unit sphere by
		\[
		  G_\rho(\omega):=\rho^{-4}f(\rho\omega),\quad \omega\in S(\mathcal Z).
		\]
		A half-period translation sends $\zeta$ to $-\zeta$, so uniqueness of
		$\Psi$ and translation invariance make $f$ even. Since $f$ is analytic
		and $f_4$ is its quartic Taylor polynomial, $R=f-f_4$ satisfies
		$\|D^jR(\zeta)\|\le C\|\zeta\|_{L^2}^{6-j}$ near zero for $0\le j\le2$,
		with derivative norms induced by the real $L^2$ norm on $\mathcal Z$.
		By homogeneity of $f_4$, $G_\rho(\omega)-f_4(\omega)=\rho^{-4}R(\rho\omega)$.
		The chain rule on the compact sphere therefore gives constants $C,\rho_0>0$ such that
		\[
		  \bigl\|G_\rho-\left.f_4\right|_{S(\mathcal Z)}\bigr\|_{C^2(S(\mathcal Z))}
		  \le C\rho^2,\quad 0<\rho<\rho_0.
		\]
		This estimate controls the curvature;
		it does not fix the value of $G_\rho$ near a zero of $f_4$.
		For $\omega\in\mathcal C_\rho$, however,
		$a+\rho\omega+\Psi(\rho\omega)$ is an exact critical wave of
		value $\mathscr F(a)$. Pulling back the value and differential
		to the sphere therefore gives
		\[
		G_\rho(\omega)=0,\quad \dd G_\rho(\omega)=0
		\quad(\omega\in\mathcal C_\rho).
		\]
		Lemma~\ref{lem:moving-critical-circles} now applies with
		$F_\rho=G_\rho$, $F_0=f_4|_{S(\mathcal Z)}$, and
		$\Sigma_\rho=\mathcal C_\rho$. Restoring the radius gives
		\[
		f(\rho\omega)\ge c\rho^4
		\operatorname{dist}_{S(\mathcal Z)}(\omega,\mathcal C_\rho)^2,
		\quad \omega\in S(\mathcal Z).
		\]

		For $\zeta=\rho\omega\ne0$, compare $u$ with the exact wave
		on the graph above a nearest point in $\mathcal C_\rho$.
		Local Lipschitz continuity of $\Psi$ gives, with
		$d=d^2_{\mathrm{per}}(u,\mathcal M_{\mathrm{Pw}}^{(\eta)})$
		and $d_\rho=\operatorname{dist}_{S(\mathcal Z)}
		(\omega,\mathcal C_\rho)$,
		\[
		\begin{aligned}
		d&\le\|h\|_{H^2}+C\rho d_\rho,\\
		d^4&\le C\bigl(\|h\|_{H^2}^2+\rho^4d_\rho^2\bigr)
		\le C\bigl(\mathscr F(u)-\mathscr F(a)\bigr).
		\end{aligned}
		\]
		Here $\|h\|_{H^2}\le1$ and $d_\rho$ is bounded.
		For $\zeta=0$, use the constant background in the closure
		of the wave orbit. Phase invariance removes the normalization.
	\end{proof}
	
	\begin{corollary}[Sharpness of the endpoint action bound]\label{cor:endpoint-sharpness}
	Fix $a>0$, $P=1$, $\eta=\eta_{1I}$, and write
	$d(u)=d^2_{\mathrm{per}}(u,\mathcal M_{\mathrm{Pw}}^{(\eta)})$.
	If $0<\eta<\pi/3$ and the penalties are as in
	Lemma~\ref{lem:periodic-endpoint-coercivity}, then no estimate
	$\mathscr F(u)-\mathscr F(a)\ge c\,d(u)^p$ with $c>0$ and $0<p<4$
	holds throughout a neighborhood of $a$.
	If $\pi/3<\eta<\pi/2$, no choice of the two penalties makes $a$ a
	local minimum of $\mathscr F$. At $\eta=\pi/3$ the real second harmonics
	enter the kernel of the penalized Hessian, in addition to the first
	harmonics and the phase direction.
	\end{corollary}

	\begin{proof}
	Set $\nu=\cos\eta$, $y=2a\nu x$ and $L=2X$. For real
	$\varepsilon$ consider the perturbation and the Fourier convention
	\[
	u_\varepsilon(x)=a+\varepsilon\ee^{\ii y},
	\quad \widehat w(n)=\frac1L\int_{-X}^X w(x)\ee^{-\ii n y}\,\dd x .
	\]
	Every centered profile in \eqref{eq:periodic-stationary-profile} is even.
	Translation and constant phase preserve the moduli of its Fourier
	coefficients, so every $w$ in the family or its closure satisfies
	$|\widehat w(1)|=|\widehat w(-1)|=:b$. Parseval's identity yields
	\[
	 \|u_\varepsilon-w\|_2^2
	 \ge L\bigl((|\varepsilon|-b)^2+b^2\bigr)
	 \ge \tfrac{L}{2}|\varepsilon|^2 .
	\]
	Since $a$ belongs to the closure, $d(u_\varepsilon)\le
	|\varepsilon|\|\ee^{\ii y}\|_{H^2_{\rm per}}$, hence
	$d(u_\varepsilon)\asymp|\varepsilon|$. Translation by $X$ exchanges
	$u_\varepsilon$ and $u_{-\varepsilon}$, so the action on this path is
	even and analytic. Its quadratic term vanishes because $\ee^{\ii y}$
	is in the endpoint Hessian kernel. The action difference is therefore
	$O(\varepsilon^4)$; for $0<\eta<\pi/3$ the endpoint lemma gives the
	matching lower bound, proving sharpness.

	For the parameter boundary take a real $h=\cos(2y)$ or $\sin(2y)$.
	Both constraint differentials vanish on $h$: its mean is zero and
	the momentum differential vanishes at a constant. For every
	$0<\eta<\pi/2$, substitution in \eqref{eq:tildekappa34} gives the
	real-part Hessian $(\partial_x^2+4a^2)(\partial_x^2+4a^2\nu^2)$
	at $a$ before penalization. Thus, independently of the penalties,
	\[
	 \delta^2\mathscr F(a)[h,h]
	 =48a^4\nu^2(4\nu^2-1)\|h\|_2^2 .
	\]
	For $\nu<1/2$ the coefficient is negative: by stationarity and Taylor's
	formula, $\mathscr F(a+\varepsilon h)<\mathscr F(a)$ for small nonzero
	$\varepsilon$. For $\nu=1/2$ the real Fourier multiplier annihilates
	both second harmonics, so the preceding four-dimensional reduction on
	the phase slice does not apply. Neither statement implies orbital
	instability of the Hirota flow.
	\end{proof}

	\begin{proof}[Proof of Theorem~\ref{thm:complex-interior-orbital-control}]
		Fix $\eta_{1I}\in(0,\frac{\pi}{3})$ and choose $\mu_0,\mu_1$ sufficiently large for Lemma~\ref{lem:periodic-endpoint-coercivity} and for the interior coercivity conditions below. Let $\delta_{\mathrm{end}}>0$ be its neighborhood radius. The endpoint expansion in that lemma makes the set of $\theta$ with $\inf_\varphi\|\tilde u_\theta-a\ee^{\ii\varphi}\|_{H^2_{\mathrm{per}}}\ge\delta_{\mathrm{end}}/2$ compact. Choose $K\Subset(-\frac{\pi}{2},\frac{\pi}{2})$ so that this set lies a positive distance inside $K$. For $\mathbf h\in\mathbb X_{\mathrm{per}}^2\cap(\ker\widetilde{\mathcal L}_4)^\perp$, write $\mathbf h=\mathbf h_{\mathbb Y}+c_0\mathbf z_0^\perp+c_1\mathbf z_1^\perp$ as in Lemma~\ref{lem:fourth-constrained-coercivity}, where $\mathbf h_{\mathbb Y}\in\mathbb Y$ and $\mathbf c=(c_0,c_1)^\top$. Direct calculation gives
		\begin{equation*}
			\langle\mathbf h,\widetilde{\mathcal L}_4\mathbf h\rangle_{L^2}+\mu_0\langle\mathbf h,\iota(\tilde u_\theta)\rangle_{L^2}^2
			+\mu_1\langle\mathbf h,\iota(-\ii\partial_x\tilde u_\theta)\rangle_{L^2}^2=\langle\mathbf h_{\mathbb Y},\widetilde{\mathcal L}_4\mathbf h_{\mathbb Y}\rangle_{L^2}+\mathbf c^\top\left(\mathbf H+\mathbf H
			\operatorname{diag}\left(\mu_0,\mu_1\right)
			\mathbf H\right)\mathbf c.
		\end{equation*}
		By \eqref{eq:exact-periodic-constraint-matrix}, the matrix $\left(\mathbf H+\mathbf H
		\operatorname{diag}(\mu_0,\mu_1)
		\mathbf H\right)$ is positive definite when $\mu_0>40a^3\cos^3\eta_{1I}/\pi$ and $\mu_1>3a(1+\cos^2\eta_{1I})/(\pi\cos\eta_{1I})$. These inequalities hold by the preceding choice of $\mu_0,\mu_1$. Since the coefficients of $\widetilde{\mathcal L}_4$ and the orthogonal projections defining $\mathbb Y$ depend continuously on $\theta$, Lemma~\ref{lem:fourth-constrained-coercivity} and compactness of $K$ give uniform coercivity on $\mathbb Y$. Hence, for some $c_K>0$,
		\begin{equation}\label{eq:full-complex-penalized-coercivity}
			2\delta^2\mathscr F(\tilde u_\theta)[v,v]=\langle\iota(v),\widetilde{\mathcal L}_4\iota(v)\rangle_{L^2} +\mu_0\langle\iota(v),\iota(\tilde u_\theta)\rangle_{L^2}^2 +\mu_1\langle\iota(v),\iota(-\ii\partial_x\tilde u_\theta)\rangle_{L^2}^2
			\ge c_K\|\iota(v)\|_{\mathbb X_{\mathrm{per}}^2}^2,
		\end{equation}
		for $v\in H^2_{\mathrm{per}}$ and $\iota(v)\in(\ker\widetilde{\mathcal L}_4)^\perp$.
		
		Fix $\theta_0$ in the compact reference set inside $K$ and set
		$v=\ee^{-\ii\varphi}\mathcal T(-\gamma)u-\tilde u_\theta$.
		The three equations $\iota(v)\perp\ker\widetilde{\mathcal L}_4$
		are $C^1$ in $H^2_{\mathrm{per}}\times\R^3$: derivatives of
		translations can be transferred to the smooth kernel vectors.
		At $(u,\gamma,\varphi,\theta)=(\tilde u_{\theta_0},0,0,\theta_0)$,
		$\partial_{\gamma,\varphi,\theta}v=
		(\partial_x\tilde u_{\theta_0},-\ii\tilde u_{\theta_0},
		-\partial_\theta\tilde u_{\theta_0})$, so the parameter Jacobian
		is the kernel Gram matrix with its last two columns negated.
		It is invertible by Lemma~\ref{lem:fourth-kernel-morse-index}.
		The implicit-function theorem gives locally unique modulation
		parameters. Compactness gives a uniform radius on the reference
		set; phase--translation invariance extends it along the orbits,
		and the distance to $\partial K$ ensures $\theta(u)\in K$.
		Since $\mathscr F=\mathscr F'=0$ on the wave family,
		Taylor expansion gives, uniformly on $K$,
		\begin{equation*}
			\mathscr F\left(u\right)=\mathscr F\left(\tilde u_\theta+v\right)
			=\frac12\delta^2\mathscr F(\tilde u_\theta)[v,v] +\mathcal O\left(\|v\|_{H^2_{\mathrm{per}}}^3\right).
		\end{equation*}
		Smoothness of $\mathscr F$ and compactness of $K$ make the remainder uniform. Thus, on a smaller neighborhood, \eqref{eq:full-complex-penalized-coercivity} and a uniform Hessian upper bound give
		\begin{equation}\label{eq:full-complex-lyapunov-comparison}
			c_1\|v\|_{H^2_{\mathrm{per}}}^2
			\le\mathscr F\left(u\right)\le C_1\|v\|_{H^2_{\mathrm{per}}}^2.
		\end{equation}
		
		Phase--translation invariance gives $d^2_{\mathrm{per}}(u,\mathcal M_{\mathrm{Pw}}^{(\eta_{1I})})\le\|v\|_{H^2_{\mathrm{per}}}$. The wave orbit has compact $H^2_{\mathrm{per}}$ closure
		\begin{equation*}
			\overline{\mathcal M_{\mathrm{Pw}}^{\left(\eta_{1I}\right)}}^{H^2_{\mathrm{per}}}
			=\mathcal M_{\mathrm{Pw}}^{\left(\eta_{1I}\right)}\cup
			\left\{a\ee^{\ii\varphi}:\varphi\in\R/\left(2\pi\mathbb Z\right)\right\}.
		\end{equation*}
		The phase and translation parameters range over compact tori,
		and the profile map extends continuously to the two endpoints in
		\(H^2_{\mathrm{per}}\). Consequently
		\(\overline{\mathcal M}_{\mathrm{Pw}}^{(\eta_{1I})}\) is compact.
		The endpoint neighborhood and finitely many interior modulation
		neighborhoods form an open cover of this compact set. Shrinking
		their radii if necessary gives a single \(\delta_*>0\) such that
		its \(\delta_*\)-neighborhood is contained in their union.
		The local quartic endpoint bound and quadratic interior bounds,
		with distances smaller than one, then give one uniform quartic
		lower bound throughout this neighborhood: for some \(c_*>0\),
		\[
		\mathscr F(u)\ge c_*\bigl(d^2_{\mathrm{per}}(u,\mathcal M_{\mathrm{Pw}}^{(\eta_{1I})})\bigr)^4,
		\quad d^2_{\mathrm{per}}(u,\mathcal M_{\mathrm{Pw}}^{(\eta_{1I})})<\delta_*.
		\]
		Moreover, every \(u\) has an \(H^2\)-nearest point \(w\) in the
		compact closure, and the distance to the closure equals the distance
		to the original family. Since \(\mathscr F(w)=\mathscr F'(w)=0\)
		and \(\mathscr F''\) is bounded uniformly on a fixed bounded
		\(H^2\)-neighborhood of this compact set, Taylor's formula gives
		\(\mathscr F(u)\le C\|u-w\|_{H^2}^2
		=C\bigl(d^2_{\mathrm{per}}(u,\mathcal M_{\mathrm{Pw}}^{(\eta_{1I})})\bigr)^2\)
		with one constant \(C\).

		All constants in the endpoint and patching estimates are chosen
		for fixed \(a\), \(\eta_{1I}\in(0,\pi/3)\), and \(\mu_0,\mu_1\).
		Their uniformity concerns \(\rho\to0\), equivalently the two
		\(\theta\)-endpoints of the wave family; no uniformity as
		\(\eta_{1I}\downarrow0\) or \(\eta_{1I}\uparrow\pi/3\) is asserted.
		
		Given $\varepsilon>0$, choose $0<\varepsilon_0<\min\{\varepsilon/2,\delta_*/2\}$. Then choose $\delta\in(0,\varepsilon_0)$ such that $C\delta^2<c_*\varepsilon_0^4$ and the Taylor bound is valid. If $d^2_{\mathrm{per}}(u_0,\mathcal M_{\mathrm{Pw}}^{(\eta_{1I})})<\delta$, conservation of $\mathscr F$ rules out any first positive- or negative-time equality $d^2_{\mathrm{per}}(u(t),\mathcal M_{\mathrm{Pw}}^{(\eta_{1I})})=\varepsilon_0$. Global existence follows from Proposition~\ref{prop:periodic-cauchy-flow}, and $\sup_{t\in\R}d^2_{\mathrm{per}}(u(t),\mathcal M_{\mathrm{Pw}}^{(\eta_{1I})})\le\varepsilon_0<\varepsilon$.
	\end{proof}
	
	\section*{Acknowledgements}
	Liming Ling was supported by the National Natural Science Foundation of China (No. 12471236), the Guangzhou Municipal Science and Technology Project (Guangzhou Science and Technology Plan, No. 2024A04J6245), the Guangdong Natural Science Foundation (No. 2025A1515011868), and the Key Project of the Natural Science Foundation of Inner Mongolia Autonomous Region, China (No. 2026ZD036). Q. P. Liu was supported by the National Natural Science Foundation of China (Nos. 12571272 and 12171474).

	\appendix
	\renewcommand{\thesection}{\Alph{section}}
\titleformat{\section}{\centering\LARGE\bfseries}{Appendix \thesection}{1em}{}
	
	\section{Essential spectra of hierarchy Hessians for W-shaped solitons}\label{app:hierarchy-variational-calculations}
	\renewcommand{\theequation}{A.\arabic{equation}}
	\setcounter{equation}{0}
	
	Expanding $k^{2N+1}$ and $\Lambda k^{2N+1}$ at infinity on the sheet $k\sim\Lambda$
	in the normalization of \eqref{eq:variational-coefficients} gives
	\begin{equation}\label{eq:kappa-ij}
	\begin{aligned}
	\kappa_{2N+1,2n+1}&=-\binom{N+\tfrac12}{N-n}(2a)^{2(N-n)}, &&0\le n\le N,\\
	\kappa_{2N+2,2n}&=\binom{N+\tfrac12}{N+1-n}(2a)^{2(N+1-n)}, &&0\le n\le N+1.
	\end{aligned}
	\end{equation}
	The opposite parities vanish; the same formulas at $N=0$ give
	$\kappa_{1,1}=-1$, $\kappa_{2,2}=1$ and $\kappa_{2,0}=2a^2$.
	From the definitions of $\mathcal{L}_{2N+1}$ and $\mathcal{L}_{2N+2}$, we consider $\mathcal{H}_{2n+1}''(a)$ and $\mathcal{H}_{2n}''(a)$. By \eqref{eq:real-line-hierarchy-gradient}, it suffices to consider $\frac{\delta\mathbf{L}_{n}}{\delta\boldsymbol{\mathcal{U}}}(a)$, where $\frac{\delta\mathbf{L}_{0}}{\delta\boldsymbol{\mathcal{U}}}(a)=0$ and $\frac{\delta\mathbf{L}_{1}}{\delta\boldsymbol{\mathcal{U}}}(a)=\ii$. The two lowest Hessians are $\mathcal H_0''(a)v=v$ and $\mathcal H_1''(a)v=-\ii\partial_xv$. For $n\geq2$, we have the following lemma.
	
	\begin{lemma} \label{prop:hierarchy-matrix-limit}
		For the variation $\boldsymbol{\mathcal V}$ defined in \eqref{eq:su2-variation}, we have
		\begin{equation} \label{eq:proplninfty}
			\begin{aligned}
				\frac{\delta\mathbf{L}_{2n+2}}{\delta\boldsymbol{\mathcal{U}}}(a)\boldsymbol{\mathcal{V}}&=\left(
				\begin{array}{cc}
					s_n & z_n\\
					z_n^* & -s_n^*\\
				\end{array} \right),\quad  n\geq0,\\
				\frac{\delta\mathbf{L}_{2n+1}}{\delta\boldsymbol{\mathcal{U}}}(a)\boldsymbol{\mathcal{V}}&=\left(
				\begin{array}{cc}
					r_n & y_n\\
					y_n^* & -r_n^*\\
				\end{array} \right),\quad  n\geq1,
			\end{aligned}
		\end{equation}
		where
		\begin{equation}\label{eq:hierarchy-component-formulas}
			\begin{aligned}
				y_n&=-\ii\left(\frac{\ii}{2}\right)^{2n}\left(\sum_{j=0}^{n-1}2a^2\kappa_{2n,2j+2}\partial_{x}^{2j}\left(v-v^*\right)-\sum_{j=0}^{n}\kappa_{2n+2,2j+2}\partial_{x}^{2j}v\right),\\
				r_n&=-\ii\left(\frac{\ii}{2}\right)^{2n}\sum_{j=0}^{n-1}a\kappa_{2n-1,2j+1}\partial_x^{2j+1}\left(v-v^*\right),\\
				z_n&=-\ii\left(\frac{\ii}{2}\right)^{2n+1}\sum_{j=0}^{n}\kappa_{2n+1,2j+1}\partial_{x}^{2j+1}v,\\
				s_n&=-\ii\left(\frac{\ii}{2}\right)^{2n+1}\sum_{j=0}^{n}a\kappa_{2n+1,2j+1}\partial_x^{2j}\left(v+v^*\right).
			\end{aligned}
		\end{equation}
	\end{lemma}
	
	\begin{proof}
		Eq.~\eqref{eq:ln-matrix} yields the following operator recursions:
		\begin{equation} \label{eq:recursive-relations-delta-ln}
			\begin{aligned}
				\frac{\delta\mathbf{L}_{n+1}^{\mathrm{off}}}{\delta\boldsymbol{\mathcal{U}}}(a)&=\frac{\ii\boldsymbol{\sigma}_{3}}{2}\left(\partial_x\frac{\delta\mathbf{L}_{n}^{\mathrm{off}}}{\delta\boldsymbol{\mathcal{U}}}(a)+\mathrm{ad}_{\mathbf{L}_{n}^{\mathrm{diag}}(a)}-\mathrm{ad}_{\boldsymbol{\mathcal{A}}}\frac{\delta\mathbf{L}_{n}^{\mathrm{diag}}}{\delta\boldsymbol{\mathcal{U}}}(a)\right),\\
				\partial_x\frac{\delta\mathbf{L}_{n+1}^{\mathrm{diag}}}{\delta\boldsymbol{\mathcal{U}}}(a)&=-\mathrm{ad}_{\mathbf{L}_{n+1}^{\mathrm{off}}(a)}+\mathrm{ad}_{\boldsymbol{\mathcal{A}}}\frac{\delta\mathbf{L}_{n+1}^{\mathrm{off}}}{\delta\boldsymbol{\mathcal{U}}}(a),\quad  n\geq1.
			\end{aligned}
		\end{equation}
		Expanding \eqref{eq:background-formal-resolvent} gives
		\begin{equation*}
			\mathbf L^{[0]}(\Lambda)
			=\frac{\Lambda\boldsymbol\sigma_3+\ii\boldsymbol{\mathcal A}} {\sqrt{\Lambda^2+a^2}}=\boldsymbol\sigma_3\sum_{n=0}^{\infty}\left(-1\right)^n\ell_{2n}a^{2n}\Lambda^{-2n} +\ii\boldsymbol{\mathcal A}\sum_{n=0}^{\infty}\left(-1\right)^n\ell_{2n}a^{2n}\Lambda^{-\left(2n+1\right)},
		\end{equation*}
		where
		\begin{equation*}
			\ell_{2n}:=\binom{2n}{n}\frac{1}{4^n},\quad n\ge0.
		\end{equation*}
		Comparing coefficients with $\mathbf L^{[0]}(\Lambda)=\sum_{j=0}^{\infty}\mathbf L_j(a)\Lambda^{-j}$ yields
		\begin{equation}\label{eq:li-infty}
			\mathbf L_{2n}(a) =\ell_{2n}\boldsymbol\sigma_3\boldsymbol{\mathcal A}^{2n},
			\quad
			\mathbf L_{2n+1}(a) =\ell_{2n}\ii\boldsymbol{\mathcal A}^{2n+1},
			\quad n\ge0,
		\end{equation}
		since $\boldsymbol{\mathcal A}^{2n}=(-1)^na^{2n}\mathbb I$ and $\boldsymbol{\mathcal A}^{2n+1}=(-1)^na^{2n}\boldsymbol{\mathcal A}$.
		
		The explicit coefficients in \eqref{eq:kappa-ij} give the following relations:
		\begin{equation}\label{eq:kappa-induction-identities}
			\begin{aligned}
				\kappa_{2n+2,2j+2}&=-\kappa_{2n+1,2j+1},&&0\le j\le n,\\
				\kappa_{2n+4,2j+2}&=\kappa_{2n+2,2j}+4a^2\kappa_{2n+2,2j+2},&&0\le j\le n+1,\\
				\kappa_{2n+2,0}&=2^{2n+2}\ell_{2n+2}a^{2n+2},&&n\ge0,
			\end{aligned}
		\end{equation}
		where coefficients outside their prescribed ranges are understood to be zero.
		
		We first establish the identities for $v\in C_c^\infty(\R;\C)$. Taking the lowest-order terms in \eqref{eq:ln-matrix} and using the notation in \eqref{eq:proplninfty} give $s_0=-a(v+v^*)/2$ and
		$z_0=-\partial_xv/2$. Assume that the formulas for $s_n$ and $z_n$ hold. Substitution of \eqref{eq:li-infty} into the two recursions in \eqref{eq:recursive-relations-delta-ln} gives the four component identities
		\begin{equation}\label{eq:four-component-induction}
			\begin{aligned}
				y_{n+1}
				&=\frac{\ii}{2}\partial_xz_n+\ii a s_n
				+\ii\left(-1\right)^{n+1}\ell_{2n+2}a^{2n+2}v,\\
				\partial_xr_{n+1}
				&=a\left(y_{n+1}+y_{n+1}^*\right)
				-\ii\left(-1\right)^{n+1}\ell_{2n+2}a^{2n+3}\left(v-v^*\right),\\
				z_{n+1}
				&=\frac{\ii}{2}\partial_xy_{n+1}+\ii a r_{n+1},\\
				\partial_xs_{n+1}
				&=a\left(z_{n+1}+z_{n+1}^*\right).
			\end{aligned}
		\end{equation}
		The first identity in \eqref{eq:four-component-induction}, together with \eqref{eq:kappa-induction-identities} and the formulas for $s_n$ and $z_n$ in \eqref{eq:hierarchy-component-formulas}, gives
		\begin{equation*}
			\begin{aligned}
				y_{n+1}
				&=-\ii\left(\frac{\ii}{2}\right)^{2n+2}
				\left(
				\sum_{j=0}^{n}\kappa_{2n+1,2j+1}\partial_x^{2j+2}v
				+2a^2\sum_{j=0}^{n}\kappa_{2n+1,2j+1}\partial_x^{2j}\left(v+v^*\right) -2^{2n+2}\ell_{2n+2}a^{2n+2}v
				\right)\\
				&=-\ii\left(\frac{\ii}{2}\right)^{2n+2}
				\left(
				\sum_{j=0}^{n}2a^2\kappa_{2n+2,2j+2}\partial_x^{2j}\left(v-v^*\right)
				-\sum_{j=0}^{n+1}\kappa_{2n+4,2j+2}\partial_x^{2j}v
				\right).
			\end{aligned}
		\end{equation*}
		Because $-\ii(\ii/2)^{2n+2}$ is purely imaginary and the coefficients $\kappa_{m,j}$ are real, we have
		\begin{equation*}
			y_{n+1}+y_{n+1}^* =\ii\left(\frac{\ii}{2}\right)^{2n+2}
			\sum_{j=0}^{n+1}\kappa_{2n+2,2j}
			\partial_x^{2j}\left(v-v^*\right),
		\end{equation*}
		where the $j=0$ term satisfies
		\begin{equation*}
			\ii a\left(\frac{\ii}{2}\right)^{2n+2}
			\kappa_{2n+2,0}\left(v-v^*\right)
			=\ii\left(-1\right)^{n+1}\ell_{2n+2}a^{2n+3}\left(v-v^*\right),
		\end{equation*}
		and therefore cancels the last term in the second identity of \eqref{eq:four-component-induction}. Reindexing the remaining terms and using the first relation in \eqref{eq:kappa-induction-identities} gives
		\begin{equation*}
			\partial_xr_{n+1}
			=-\ii\left(\frac{\ii}{2}\right)^{2n+2}a
			\sum_{j=0}^{n}\kappa_{2n+1,2j+1}
			\partial_x^{2j+2}\left(v-v^*\right).
		\end{equation*}
		The right-hand side is the derivative of the formula for $r_n$ in \eqref{eq:hierarchy-component-formulas} with $n$ replaced by $n+1$. The difference between this expression and $r_{n+1}$ is independent of $x$. Both are $L^2$ functions when $v\in C_c^\infty(\R;\C)$, since the coefficients $\mathbf L_j$ are local differential polynomials, so this constant is zero.
		
		Substituting the formulas for $y_{n+1}$ and $r_{n+1}$ from \eqref{eq:hierarchy-component-formulas} into the third identity in \eqref{eq:four-component-induction}, the terms containing $2a^2\kappa_{2n+2,2j+2}$ cancel by the first relation in \eqref{eq:kappa-induction-identities}. Using the same relation with $n$ replaced by $n+1$ gives precisely the formula for $z_n$ in \eqref{eq:hierarchy-component-formulas} with $n$ replaced by $n+1$. Finally, the last identity in \eqref{eq:four-component-induction} gives
		\begin{equation*}
			\partial_xs_{n+1}
			=-\ii\left(\frac{\ii}{2}\right)^{2n+3}a
			\sum_{j=0}^{n+1}\kappa_{2n+3,2j+1}
			\partial_x^{2j+1}\left(v+v^*\right).
		\end{equation*}
		The formula for $s_n$ in \eqref{eq:hierarchy-component-formulas} with $n$ replaced by $n+1$ is an $L^2$ primitive of this expression. The difference between any two such primitives is an $L^2$ constant and therefore vanishes. This closes the induction. Since both sides are constant-coefficient differential expressions, density extends the first identity in \eqref{eq:proplninfty} to $v\in H^{2n+1}(\R;\C)$ and the second to $v\in H^{2n}(\R;\C)$.
	\end{proof}
	
	\begin{proof}[Proof of Theorem~\ref{thm:w-shaped-hierarchy-criticality}]
		From \eqref{eq:real-line-hierarchy-gradient}, we get
		\begin{align*}
			\mathcal{H}_{2n+1}''\left(a\right)v&=2^{2n+1}\ii z_n,\quad  n\geq0,\\
			\mathcal{H}_{2n}''\left(a\right)v&=-2^{2n}\ii y_n,\quad  n\geq1.
		\end{align*}
		Substituting \eqref{eq:hierarchy-component-formulas} into the definitions of the combined Hessians, the required coefficient sums reduce, by \eqref{eq:kappa-ij}, to
		\begin{equation*}
			\begin{aligned}
				\sum_{n=j}^{N}(-1)^{n-j}\kappa_{2N+1,2n+1}\kappa_{2n+1,2j+1}&=\delta_{j,N}, &&0\leq j\leq N,\\
				\sum_{n=j}^{N+1}(-1)^{n-j}\kappa_{2N+2,2n}\kappa_{2n+2,2j+2}&=\delta_{j,N+1}-4a^2\delta_{j,N}, &&0\leq j\leq N+1,\\
				\sum_{n=j+1}^{N+1}(-1)^{n-j}\kappa_{2N+2,2n}\kappa_{2n,2j+2}&=-\delta_{j,N}, &&0\leq j\leq N.
			\end{aligned}
		\end{equation*}
		Here $\Gamma(\cdot)$ is the Gamma function and $\delta_{i,j}$ is the Kronecker delta.
		Indeed, the first identity follows from
		\begin{equation*}
			\sum_{n=j}^{N}(-1)^{n-j}\kappa_{2N+1,2n+1}\kappa_{2n+1,2j+1}=\frac{\Gamma\left(N+\frac{3}{2}\right)}{\Gamma\left(j+\frac{3}{2}\right)}
			\left(2a\right)^{2(N-j)}
			\sum_{r=0}^{N-j}\frac{(-1)^r}{r!(N-j-r)!}
			=\delta_{j,N}.
		\end{equation*}
		The remaining two identities follow in the same way from the binomial sums
		\begin{equation*}
			\sum_{r=0}^{m}\frac{(-1)^r}{r!(m-r)!}=\delta_{m,0},\quad
			\sum_{r=0}^{m}\frac{(-1)^r r}{r!(m-r)!}=-\delta_{m,1}.
		\end{equation*}
		Set $D=\ii\partial_x$. Exchanging the finite sums and using
		$\ii^{2n+1}\partial_x^{2j+1}=(-1)^{n-j}D^{2j+1}$, the first identity
		leaves only $D^{2N+1}v$ in the odd combination. In the even combination
		the second identity gives $(D^{2N+2}-4a^2D^{2N})v$ and the third gives
		$2a^2D^{2N}(v-v^*)$. Lifting these expressions gives
		\begin{equation} \label{eq:l-infty}
			\begin{aligned}
				\mathcal{L}_{2N+1,\infty}&=\left(
				\begin{array}{cc}
					\left(\ii\partial_{x}\right)^{2N+1} & 0\\
					0 & \left(-\ii\partial_{x}\right)^{2N+1}\\
				\end{array} \right),\\
				\mathcal{L}_{2N+2,\infty}&=\left(
				\begin{array}{cc}
					\left(\ii\partial_{x}\right)^{2N+2}-2a^2\left(\ii\partial_{x}\right)^{2N} & -2a^2\left(\ii\partial_{x}\right)^{2N}\\
					-2a^2\left(\ii\partial_{x}\right)^{2N} & \left(\ii\partial_{x}\right)^{2N+2}-2a^2\left(\ii\partial_{x}\right)^{2N}\\
				\end{array} \right).
			\end{aligned}
		\end{equation}
		It remains to relate these limiting operators to the full Hessians. The difference $\mathcal L_n-\mathcal L_{n,\infty}$ is a differential operator of order at most $n-1$ whose smooth bounded coefficients tend to zero as $|x|\to\infty$. By the Rellich compactness theorem on bounded intervals and the uniform vanishing of its coefficients at infinity, this difference is compact from $H^n(\R;\C^2)$ to $L^2(\R;\C^2)$. Sobolev interpolation also gives relative bound zero with respect to $\mathcal L_{n,\infty}$. Since the Fourier symbols in \eqref{eq:l-infty} are Hermitian, the limiting operators are self-adjoint on $H^n$. As a real second variation, the Hessian is symmetric on compactly supported tests. Its lift preserves the real form $\mathbb X$; complexification and density give symmetry on $H^n(\R;\C^2)$. The Kato--Rellich theorem then gives self-adjointness of $\mathcal L_n$ on the same domain. Weyl's theorem therefore preserves the essential spectrum under this relatively compact perturbation. The Fourier branches of the odd-order operator are $\pm\xi^{2N+1}$. For the even-order operator, writing $y=\xi^2$ gives the branches $y^{N+1}$ and $y^N(y-4a^2)$. The second attains its minimum at $y=4a^2N/(N+1)$, which gives the lower edge in \eqref{eq:hierarchy-essential-spectra} and completes the proof.
	\end{proof}
	
	\section{Well-posedness of the unweighted and weighted affine flows} \label{app:affine-flow-results}
	\renewcommand{\theequation}{B.\arabic{equation}}
	\setcounter{equation}{0}
	
	The proof uses the regularization and energy-estimate framework for generalized Korteweg--de Vries equations and a Bona--Smith smoothing argument for continuous dependence \cite{Kato1983GKdV,BonaSmith1975}. We derive common unweighted estimates for Proposition~\ref{prop:unweighted-fixed-profile-flow} and then add the moment estimates required for Proposition~\ref{prop:verified-weighted-flow}.
	
	\begin{proof}[Proofs of Propositions~\ref{prop:unweighted-fixed-profile-flow} and~\ref{prop:verified-weighted-flow}]
		Fix $U=\check u_\theta$ with $|\theta|<\frac{\pi}{2}$ and $\gamma_0\in\R$, and set $v=\mathcal T(-\gamma_0)u-U$. Translation invariance of \eqref{eq:hirota-comoving} and the stationary equation for $U$ give
		\begin{equation} \label{eq:expanded-fixed-fiber-equation}
			v_t=-v_{xxx}+\mathcal N(v),\quad \mathcal N(v):=-6\mathscr A_U(v)v_x-6\mathscr B_U(v)U_x,
		\end{equation}
		where
		\begin{equation*}
			\mathscr A_U(v):=|U+v|^2-a^2,\quad
			\mathscr A_{U,0}:=|U|^2-a^2,\quad
			\mathscr B_U(v):=\mathscr A_U(v)-\mathscr A_{U,0}.
		\end{equation*}
		\noindent\textbullet\ \textbf{A priori energy and difference estimates.}

We first establish the common unweighted estimates and then the additional weighted estimates. For weighted data, fixed translations are bounded isomorphisms of $H^{s,2}$ because $\langle x\pm\gamma_0\rangle^2\le2\langle\gamma_0\rangle^2\langle x\rangle^2$.

		For $0\le j\le s$, apply $\partial_x^j$ to \eqref{eq:expanded-fixed-fiber-equation} and take the real $L^2$ pairing with $\partial_x^jv$. The Airy term vanishes, and the reality of $\mathscr A_U(v)$ gives the key top-order identity
		\begin{equation*}
			\operatorname{Re}\int_\R \mathscr A_U(v)\partial_x^{j+1}v\,\partial_x^jv^*\dd x
			=-\frac12\int_\R \partial_x\mathscr A_U(v)|\partial_x^jv|^2\dd x.
		\end{equation*}
		The one-dimensional Moser estimates, $H^s(\R)\hookrightarrow W^{2,\infty}(\R)$, and the decay of $U_x$ control the commutators and the term $\mathscr B_U(v)U_x$. Summing over $0\le j\le s$ gives
		\begin{equation} \label{eq:unweighted-high-regularity-estimate}
			\frac{\dd}{\dd t}\|v\|_{H^s}^2
			\le C_U\left(1+\|v\|_{H^s}\right)^4\|v\|_{H^s}^2.
		\end{equation}

		Write $W=1+x^2$, $W_L=1+x^2/(1+x^2/L^2)$ ($L\ge1$), and let $Q=W_L$ or $W$.
		Uniformly in $L$, $|Q'|^2+|(Q^2)''|\le CQ$ and $|Q''|+|Q'''|\le C$.
		For $b=(Q')^2$ we also have $|b|+|b'|\le CQ$, $|b''|\le C$.
		Integrating $\int b|g'|^2$ once and $\int b|g''|^2$ twice by parts
		(the latter equals $\operatorname{Re}\int g^*(bg^{(4)}+2b'g'''+b''g'')$) gives
		$\|Q'g'\|_2+\|Q'g''\|_2\le C(\|g\|_{H^4}+\|Qg\|_2)$.
		In particular, for $Q=W$,
		\begin{equation}\label{eq:weighted-interpolation}
		  \|\langle x\rangle g'\|_2+\|\langle x\rangle g''\|_2
		  \le C(\|g\|_{H^4}+\|Wg\|_2).
		\end{equation}
		The computation for compactly supported smooth $g$ extends by cutoff and mollification in $H^{4,2}$.
		
		A single weighted estimate will be used at all derivative levels. Suppose
		$g_t=-\epsilon g^{(4)}-g'''-6Ag'+F$, with real $A\in W^{1,\infty}$ and $0\le\epsilon\le1$.
		With $z=Qg$ and $C_Qg=3Q'g''+3Q''g'+Q'''g$, the real $L^2$ pairing gives
		\begin{equation}\label{eq:weighted-energy-identity}
		  \tfrac12\partial_t\|z\|_2^2+\epsilon D_Q(g)
		  =3\int A'|z|^2+\langle C_Qg+6AQ'g+QF,z\rangle_{L^2},
		\end{equation}
		where two integrations by parts give
		\begin{equation}\label{eq:weighted-parabolic-identity}
		  D_Q(g):=\operatorname{Re}\int Q^2 g^*g^{(4)}
		  =\|Qg''\|_2^2+4\langle Q'g',Qg''\rangle_{L^2}
		    +\operatorname{Re}\int (Q^2)''g^*g'' .
		\end{equation}
		By the preceding interpolation bound and Young's inequality,
		\begin{equation}\label{eq:weighted-parabolic-lower-bound}
		  D_Q(g)\ge\tfrac12\|Qg''\|_2^2-C(\|g\|_{H^4}^2+\|Qg\|_2^2).
		\end{equation}
		These identities are applied first with the bounded weight $W_L$; no persistence of moments is assumed.
		Since $\|C_Qg\|_2\le C(\|g\|_{H^4}+\|Qg\|_2)$ and $|Q'|\le CQ$, they imply
		\begin{equation}\label{eq:weighted-energy-estimate}
		  \partial_t\|Qg\|_2^2+\epsilon\|Qg''\|_2^2
		  \le C(1+\|A\|_{W^{1,\infty}})(\|g\|_{H^4}^2+\|Qg\|_2^2)
		    +2\|QF\|_2\|Qg\|_2 .
		\end{equation}
		
		We next derive the difference bounds needed for approximation and uniqueness. Let $v,\widetilde v$ be smooth weighted solutions on $[-\tau,\tau]$, with $\sup_{|t|\le\tau}(\|v(t)\|_{H^s}+\|\widetilde v(t)\|_{H^s})\le R$. Set $d=v-\widetilde v$ and $F=\mathscr A_U(v)-\mathscr A_U(\widetilde v)$. Since $F=2\operatorname{Re}((U+\widetilde v)^*d)+|d|^2$, their difference equation is
		\begin{equation*}
			d_t+d_{xxx}+6\mathscr A_U(v)d_x=-6F\left(\widetilde v_x+U_x\right).
		\end{equation*}
		All homogeneous comparison estimates below hold in both time directions on their common interval. Sobolev product and commutator estimates give $\|F\|_{H^{s-1}}\le C_{R,U}\|d\|_{H^{s-1}}$ and $\left|\frac{\dd}{\dd t}\|d\|_{H^{s-1}}^2\right|\le C_{R,U}\|d\|_{H^{s-1}}^2$; hence Gronwall's inequality gives
		\begin{equation} \label{eq:lower-topology-difference-bound}
			\sup_{t\in[-\tau,\tau]}\|d(t)\|_{H^{s-1}}
			\le C_{R,U,\tau}\|d(0)\|_{H^{s-1}}.
		\end{equation}
		
			At order $s$, the homogeneous terms are bounded by $C_{R,U}\|d\|_{H^s}$, while the forcing has the standard one-derivative loss $C_{R,U}(1+\|\widetilde v\|_{H^{s+1}})\|d\|_{H^{s-1}}$. Combining the resulting differential inequality with \eqref{eq:lower-topology-difference-bound} gives
		\begin{equation} \label{eq:top-topology-difference-bound}
			\sup_{t\in[-\tau,\tau]}\|d(t)\|_{H^s}
			\le C_{R,U,\tau}\left(
			\|d(0)\|_{H^s}
			+\|d(0)\|_{H^{s-1}}\int_{-\tau}^{\tau} \left(1+\|\widetilde v(t)\|_{H^{s+1}}\right)\dd t\right).
		\end{equation}
		For the weighted comparison, use \eqref{eq:weighted-energy-estimate}
		with $g=d$, $\epsilon=0$, and source $-6F(\widetilde v_x+U_x)$, bounded after multiplication
		by $W_L$ in $L^2$ by $C_{R,U}\|W_Ld\|_2$ since $|F|\le C_{R,U}|d|$.
		For $\epsilon=0$, the same pairing bounds the absolute time derivative,
		so Gronwall in either direction and $W_L\uparrow W$ give
		\begin{equation} \label{eq:weighted-difference-integral-bound}
			\sup_{t\in[-\tau,\tau]}\|Wd(t)\|_2^2
			\le C_{R,U,\tau}\left(\|Wd(0)\|_2^2+
			\int_{-\tau}^{\tau}\|d(t)\|_{H^s}^2\dd t\right).
		\end{equation}
		
		For the viscous approximations, suppose that the difference equation has an additional forcing $\mathcal R$ and that $\sup_{0\le t\le\tau}(\|v(t)\|_{H^m}+\|\widetilde v(t)\|_{H^{m+1}})\le M$ for some integer $m\ge s$. With $\mathscr D_m(t)=(\|d(t)\|_{H^m}^2+\|Wd(t)\|_2^2)^{1/2}$, the preceding pairings and Gronwall's inequality give
		\begin{equation} \label{eq:forced-smooth-difference-estimate}
			\sup_{0\le t\le\tau}\mathscr D_m(t)
			\le C_{m,M,U,\tau}\left(
			\mathscr D_m(0)+\int_0^\tau
			\left(\|\mathcal R\left(r\right)\|_{H^m}+\|W\mathcal R\left(r\right)\|_2\right)\dd r\right).
		\end{equation}

		\noindent\textbullet\ \textbf{Regularized solutions and uniform weighted estimates.}

		For $v_0\in H^{s,2}$, take $f_{\mathsf N}=J_{\mathsf N}v_0$ with Fourier multiplier
		$\varkappa(\xi/\mathsf N)$, where $0\le\varkappa\le1$ is smooth, real, and even, equals one
		on $[-1,1]$ and vanishes off $[-2,2]$. Fourier differentiation gives
		$W\partial_x^jf_{\mathsf N}\in L^2$ for every $j$ at fixed $\mathsf N$, and
		$\sup_{\mathsf N}\|f_{\mathsf N}\|_{H^{s,2}}\le R$ for some $R$ depending only on $\|v_0\|_{H^{s,2}}$.
		With this initial value, add $-\epsilon\partial_x^4v^\epsilon$ to
		\eqref{eq:expanded-fixed-fiber-equation}, $0<\epsilon\le1$.
		For $0<t\le1$, the corresponding linear semigroup maps $H^{m-1}$ to $H^m$ with norm
		$\le C_\epsilon t^{-1/4}$ and is a strongly continuous contraction on $H^m$.
		Since $\mathcal N:H^m\to H^{m-1}$ is locally Lipschitz for $m\ge s$, the Duhamel map
		is a contraction in $C([0,t_0];H^m)$ on a ball about its linear solution for sufficiently small $t_0$.
		This gives the strong initial trace, the $H^m$ continuation criterion, and consistency in $m$ by uniqueness.
		
		Set $Y_L=\|v^\epsilon\|_{H^s}^2+\|W_Lv^\epsilon\|_2^2$.
		The extra term in \eqref{eq:unweighted-high-regularity-estimate} is dissipative:
		\begin{equation}\label{eq:regularized-unweighted-energy-estimate}
		  \partial_t\|v^\epsilon\|_{H^s}^2+2\epsilon\|v^\epsilon_{xx}\|_{H^s}^2
		  \le C_U(1+\|v^\epsilon\|_{H^s})^4\|v^\epsilon\|_{H^s}^2.
		\end{equation}
		In \eqref{eq:weighted-energy-estimate} take $g=v^\epsilon$, $A=\mathscr A_U(g)$,
		$F=-6\mathscr B_U(g)U_x$; then $\|W_LF\|_2\le C_U(1+\|g\|_\infty)\|W_Lg\|_2$.
		Adding the two estimates gives
		\begin{equation}\label{eq:regularized-weighted-energy-estimate}
		  \partial_tY_L+\epsilon(\|v^\epsilon_{xx}\|_{H^s}^2+\|W_Lv^\epsilon_{xx}\|_2^2)
		  \le C_U(1+\sqrt{Y_L})^4Y_L .
		\end{equation}
		Since $Y_L(0)\le R^2$, a first-exit argument gives $Y_L\le2R^2$ up to $T=T_{R,U}>0$
		or the end of the $H^m$ lifespan, whichever occurs first. On this interval the same
		tame product estimates at order $m\ge s$ give
		$\partial_t\|v^\epsilon\|_{H^m}^2\le C_{m,R,U}(1+\|v^\epsilon\|_{H^m}^2)$:
		the coefficients of the top derivatives are controlled by the level-$s$ bound.
		Gronwall and continuation therefore give existence through $T$ at every order.
		Integrating \eqref{eq:regularized-weighted-energy-estimate} and letting $L\to\infty$
		by monotone convergence yields the level-$s$ and zeroth-moment bounds on $[0,T]$ uniformly
		in $\mathsf N,\epsilon$; higher Sobolev bounds are uniform in $\epsilon$ only for fixed $\mathsf N$.

		\noindent\textbullet\ \textbf{Passage to the limit and well-posedness for weighted data.}

		Fix $\mathsf N,r$ and abbreviate $g_j=\partial_x^jv^\epsilon$,
		$E_{r,L}^\epsilon=\sum_{j=0}^r\|W_Lg_j\|_2^2$, $A=\mathscr A_U(v^\epsilon)$,
		$B=\mathscr B_U(v^\epsilon)$. The preceding \emph{unweighted} bounds at order
		$\max\{s,r+4\}$ give $\|v^\epsilon\|_{H^{\max\{s,r+4\}}}\le M_r$
		on $[0,T]$, independently of $L,\epsilon$ but not necessarily of $\mathsf N$.
		Differentiating the equation, $g_j$ satisfies the equation of \eqref{eq:weighted-energy-identity} with source
		\[
		  F_j=-6\sum_{k=1}^j\binom jk(\partial_x^k A)g_{j+1-k}
		      -6\sum_{k=0}^j\binom jk(\partial_x^k B)\partial_x^{j+1-k}U .
		\]
		In the first sum, $j+1-k\le j$ and $\|\partial_x^k A\|_\infty\le C_{r,M_r,U}$.
		In the second, expand $B=2\operatorname{Re}(U^*v^\epsilon)+|v^\epsilon|^2$ by Leibniz's rule:
		every product contains some $g_\ell$ or its conjugate with $\ell\le k$.
		Placing the weight on this factor and bounding the remaining factors in $L^\infty$ gives
		$\|W_L F_j\|_2\le C_{r,M_r,U}\sum_{\ell=0}^j\|W_Lg_\ell\|_2$.
		Thus the estimate closes at order $r$: summing \eqref{eq:weighted-energy-estimate} for $g=g_j$,
		using $\|g_j\|_{H^4}\le M_r$, gives
		\[
		  \partial_t E_{r,L}^\epsilon+\tfrac\epsilon2\sum_{j=0}^r\|W_Lg_j''\|_2^2
		  \le C_{r,M_r,U}(1+E_{r,L}^\epsilon).
		\]
		Since $E_{r,L}^\epsilon(0)\le\sum_{j=0}^r\|W\partial_x^jf_{\mathsf N}\|_2^2$,
		Gronwall and monotone convergence give, with $E_r^\epsilon=\sum_{j=0}^r\|Wg_j\|_2^2$,
		\begin{equation}\label{eq:higher-weighted-uniform-bound}
		  \sup_{0\le t\le T}E_r^\epsilon(t)
		  +\tfrac\epsilon2\int_0^T\sum_{j=0}^r\|Wg_j''\|_2^2\,\dd t
		  \le C_{r,\mathsf N,R,U,T}.
		\end{equation}
		At $r=4$, the equation now gives $Wv_t^\epsilon\in L^\infty([0,T];L^2)$.
		Hence $Wv^\epsilon$ has a strongly continuous $L^2$ representative; testing against
		compactly supported smooth functions identifies its initial value as $Wf_{\mathsf N}$
		by the unweighted trace.

		For two viscosities at the same $\mathsf N$, the difference forcing is
		$\mathcal R=-\epsilon\partial_x^4v^\epsilon+\eta\partial_x^4v^\eta$.
		The fixed-$\mathsf N$ bounds at orders $m+4$ (unweighted) and $4$ (weighted) give
		$\|\mathcal R\|_{H^m}+\|W\mathcal R\|_2\le C_{m,\mathsf N,R,U,T}(\epsilon+\eta)$.
		By \eqref{eq:forced-smooth-difference-estimate} this makes the solutions Cauchy in
		$C([0,T];H^m\cap L^2(W^2\dd x))$ for each $m\ge s$. Passing to the integrated equation
		gives the inviscid solution $v_{\mathsf N}$ with trace $f_{\mathsf N}$. Applying the
		same dissipative regularization to the time-reversed equation yields the negative-time solution.
		Uniformly on $[-T,T]$, the low-order bound and the tame estimate at $s+1$ give
		$\|v_{\mathsf N}\|_{H^{s,2}}\le C_{R,U,T}$ and $\|v_{\mathsf N}\|_{H^{s+1}}\le C_{R,U,T}\mathsf N$.
		
		To remove the cutoff, let $e_{\mathsf N}(f)=\|\mathbf1_{|\xi|\ge\mathsf N}\langle\xi\rangle^s\widehat f\|_2$
		and $b_{\mathsf N}(f)=\|W(J_{\mathsf N}-I)f\|_2$. For $\mathsf M\ge\mathsf N$,
		\[
		  \|(J_{\mathsf M}-J_{\mathsf N})f\|_{H^s}
		  +\mathsf N\|(J_{\mathsf M}-J_{\mathsf N})f\|_{H^{s-1}}\le C e_{\mathsf N}(f).
		\]
		Also $b_{\mathsf N}(f)\le\|(J_{\mathsf N}-I)Wf\|_2+
		C(\mathsf N^{-1}\|xf\|_2+\mathsf N^{-2}\|f\|_2)$ by differentiating the Fourier multiplier twice.
		Both errors tend to zero. In \eqref{eq:top-topology-difference-bound} take
		$\widetilde v=v_{\mathsf N}$, $v=v_{\mathsf M}$: the factor $\mathsf N$ from
		$\|\widetilde v\|_{H^{s+1}}$ cancels the gain at $s-1$, so
		$\sup_{|t|\le T}\|v_{\mathsf M}-v_{\mathsf N}\|_{H^s}\le C_{R,U,T}e_{\mathsf N}(v_0)$.
		Using \eqref{eq:weighted-difference-integral-bound} and
		$\|W(f_{\mathsf M}-f_{\mathsf N})\|_2\le b_{\mathsf M}(v_0)+b_{\mathsf N}(v_0)$
		gives convergence in $C([-T,T];H^{s,2})$. The integrated equation yields
		$v(0)=v_0$ and $v\in C^1([-T,T];H^{s-3})$.
		
		The real $L^2$ difference pairing gives $|\partial_t\|d\|_2^2|\le C_{R,U}\|d\|_2^2$ and hence
		uniqueness. For $f_n\to f$ in $H^{s,2}$, the two cutoff errors vanish uniformly on the compact
		set $\{f,f_1,f_2,\ldots\}$. At fixed cutoff, \eqref{eq:top-topology-difference-bound}
		and \eqref{eq:weighted-difference-integral-bound} give continuous dependence, which passes
		to the full flow by the triangle inequality. Restarting with the common local time on bounded sets
		gives the maximal interval, continuity on its compact subintervals, and
		\eqref{eq:weighted-blowup-alternative}. Undoing the fixed translation yields
		Proposition~\ref{prop:verified-weighted-flow}; omitting all moment terms throughout gives
		the same construction and continuation criterion in $H^s$, as asserted in
		Proposition~\ref{prop:unweighted-fixed-profile-flow}.
	\end{proof}
	
	\section[Periodic Evans multiplicity and variational coefficients]{Periodic Evans multiplicity and variational coefficients}\label{app:periodic-calculations}
	\renewcommand{\theequation}{C.\arabic{equation}}
	\setcounter{equation}{0}

	\begin{proof}[Proof of Lemma~\ref{lem:periodic-evans-multiplicity}]
	Identify $F=L^2(\mathbb T;\C^2)$ with $L^2(0,T;\C^2)$ by restriction
	to one period. For the initial-value problem use the interval space
	$E=H^4((0,T);\C^2)$ with no endpoint conditions; the periodic domain
	$\mathcal D(A)$ consists of those $u\in E$ whose traces of orders $0$ through $3$
	agree at $0$ and $T$. Periodic
	interpolation and invertibility of $A_4$ give
	$\|u\|_{H^4}\le C(\|Au\|_2+\|u\|_2)$ on $\mathcal D(A)$,
	so the graph norm is equivalent to the $H^4$ norm and $A$ is closed.
	For $A_{\rm p}=A_4\partial_x^4$, choose $|\zeta|=1$ off the rays
	through $\sigma(A_4)$. Continuity for bounded $q\ge0$ and
	factorization for large $q$ give
	$\|(qA_4-\zeta\mathbb I_2)^{-1}\|\le C/(1+q)$.
	The periodic Fourier multipliers thus satisfy
	$\|(A_{\rm p}-r\zeta)^{-1}\|_{F\to H^j}\le Cr^{j/4-1}$
	for $r\ge1$, $0\le j\le4$. The lower-order perturbation composed
	with this inverse is $O(r^{-1/4})$ on $F$. A Neumann series
	gives a resolvent $F\to H^4_{\rm per}$, compact into $F$.

	Write $\gamma_xu=(u,u_x,u_{xx},u_{xxx})^\top(x)$ and
	$\mathcal B=\gamma_0-\gamma_T$, so $\mathcal D(A)=\ker\mathcal B$ in $E$.
	Variation of constants for the first-order system gives
	\begin{equation}\label{eq:evans-initial-value-reduction}
	 (\mathscr A-\lambda)u=f,\quad\gamma_0u=c
	 \quad\Longleftrightarrow\quad u=R(\lambda)f+S(\lambda)c .
	\end{equation}
	The Volterra series is locally uniform in $\lambda$ on $[0,T]$,
	and the equation controls the fourth derivative in $F$; hence
	$R:F\to E$ and $S:\C^8\to E$ are entire. As
	$\mathcal BS(\lambda)=\mathbb I_8-M(\lambda)$, periodicity
	requires $(\mathbb I_8-M)c=-\mathcal BRf$.
	For $D\ne0$, this gives a bounded periodic inverse; for $D=0$
	any nonzero vector in the boundary kernel gives an eigenfunction.
	Thus $D$ is entire and has precisely the claimed zeros; the
	resolvent point constructed above shows $D\not\equiv0$.

	At a zero $\lambda_0$, put
	$t=\lambda-\lambda_0$, $\mathcal R_k=\C[t]/(t^k)$ and
	$C(t)=\mathbb I_8-M(\lambda_0+t)$. The initial trace induces a bijection
	\begin{equation}\label{eq:evans-chain-jet-bijection}
	 \ker(A-\lambda_0)^k\ \simeq\
	 \ker\big(C(t):\mathcal R_k^8\to\mathcal R_k^8\big).
	\end{equation}
	Indeed, $v$ in the iterated domain defines the jet
	$U(t)=\sum_{j=0}^{k-1}t^j(A-\lambda_0)^{k-1-j}v$ of periodic
	coefficients, solving $(\mathscr A-\lambda_0-t)U=0\bmod t^k$.
	By \eqref{eq:evans-initial-value-reduction},
	$U=S(\lambda_0+t)\gamma_0U\bmod t^k$, with $C(t)\gamma_0U=0\bmod t^k$.
	Conversely, the first $k$ coefficients of $S(\lambda_0+t)c(t)$
	for a boundary null jet are periodic and obey
	$(A-\lambda_0)u_0=0$, $(A-\lambda_0)u_j=u_{j-1}$.
	Thus $u_{k-1}$ lies in the iterated domain and inverts the construction.

	Locally $C(t)$ reduces by invertible analytic row
	and column operations to $\operatorname{diag}(t^{r_1},\ldots,t^{r_8})$:
	select an entry of smallest order, remove its unit, clear its
	row and column by divisibility, and iterate ($D\not\equiv0$).
	These operations are invertible over $\mathcal R_k$. Hence the dimension
	in \eqref{eq:evans-chain-jet-bijection} is $\sum_j\min(k,r_j)$.
	The nested kernels stabilize at $\sum_jr_j=\operatorname{ord}_{\lambda_0}D$
	for $k\ge\max_jr_j$, proving \eqref{eq:periodic-evans-algebraic-multiplicity}.
	\end{proof}

		For the constraint block \eqref{eq:exact-periodic-constraint-matrix}, we need four scalar averages. Write
		$A_0=A_\theta$, $B_0=B_\theta$ and $d=A_0^2-\kappa^2$.
		The subscript $\mathrm{av}$ denotes the spatial mean over one basic period
		$2X=\pi/\kappa$:
		\[
		\langle g\rangle_{\rm av}:=\frac{1}{2X}\int_{-X}^{X}g(x)\,\dd x
		=\frac{\kappa}{\pi}\int_{\mathbb T_1}g(x)\,\dd x.
		\]
		From $w=-2\kappa^2/(A_0-\sqrt d\cos(2\kappa x))$ one obtains
		\[
		 \langle w^{-1}\rangle_{\rm av}=-\frac{A_0}{2\kappa^2},\quad
		 \langle w\rangle_{\rm av}=-2\kappa,\quad
		 \langle w^2\rangle_{\rm av}=4\kappa A_0,\quad
		 \langle w^3\rangle_{\rm av}=-4\kappa(3A_0^2-\kappa^2).
		\]
		For the last two identities, differentiate the period average
		$(s^2-r^2)^{-1/2}$ of $(s-r\cos(2\kappa x))^{-1}$ in $s$ at fixed
		$r$, and then take $(s,r)=(A_0,\sqrt d)$. Substitution of $f_0,g_1$
		and \eqref{eq:periodic-w-first-integrals} gives
		$\langle W f_0\rangle_{\rm av}=-1/(80\kappa^2)$ and
		$-\langle w_xg_1\rangle_{\rm av}=-\kappa^2/\big(6(a^2+\kappa^2)\big)$;
		the mixed term vanishes by parity. Multiplying by $2\pi/\kappa$
		for the lifted pairing yields precisely \eqref{eq:exact-periodic-constraint-matrix}.

	Use the notation of Lemma~\ref{lem:periodic-endpoint-coercivity},
	set $U=u/a$, $q=|U|^2-1$, and write $\langle\cdot\rangle$ for the average
	in $y$ over $[0,2\pi]$. Substitution of the conserved densities, with
	the terms linear in $q$ canceling, gives
	\[
	\begin{aligned}
	 \frac{\nu}{\pi a^5}\mathscr F(u)
	 &=\left\langle 8\nu^4(|U_{yy}|^2-|U_y|^2)
	     -12\nu^2q|U_y|^2-2\nu^2q_y^2+2\nu^2q^2+q^3\right\rangle\\
	 &\quad+\frac{\mu_0\pi}{4a^3\nu}\langle q\rangle^2
	    +\frac{\mu_1\pi\nu}{a}(\operatorname{Im}\langle U^*U_y\rangle)^2 .
	\end{aligned}
	\]
	Write $U=1+\varepsilon z+\varepsilon^2w$ with
	\[
	 z=\ee^{\ii\vartheta}(r\cos y+\ii\tau\sin y),\quad
	 w=-(r^2+\tau^2)/4+b_0+b_1\cos2y+b_2\sin2y,
	\]
	where $b_0\in\R$, $b_1,b_2\in\C$. The first three coefficients of $q$
	are $2\operatorname{Re}z$, $|z|^2+2\operatorname{Re}w$ and
	$2\operatorname{Re}(z^*w)$; their first two means are $0,2b_0$,
	and $\operatorname{Im}\langle z^*z_y\rangle=r\tau$. For clarity, set
	$h=2\operatorname{Re}z$ and $g=|z|^2+2\operatorname{Re}w$. Since
	$h_{yy}=-h$, the third coefficient $k=2\operatorname{Re}(z^*w)$
	drops out: $\langle hk-h_y k_y\rangle=0$. The coefficient to be
	minimized before completing squares is thus
	\[
	\begin{aligned}
	\frac{\nu}{\pi a^5}[\varepsilon^4]\mathscr F(aU)
	={}&8\nu^4\langle |w_{yy}|^2-|w_y|^2\rangle
	-12\nu^2\langle g|z_y|^2+2h\operatorname{Re}(z_y^*w_y)\rangle\\
	&+2\nu^2\langle g^2-g_y^2\rangle+3\langle h^2g\rangle
	+\frac{\mu_0\pi}{a^3\nu}b_0^2+\frac{\mu_1\pi\nu}{a}r^2\tau^2 .
	\end{aligned}
	\]
	Taking the constant Fourier coefficient in each average and completing squares gives
	\begin{equation}\label{eq:endpoint-completed-squares}
	 \frac{\nu}{\pi a^5}[\varepsilon^4]\mathscr F(aU)
	  =\frac{D}{a^3\nu}(b_0-m_0)^2+
	    \sum_{j=1}^2q_\nu(b_j-m_j)+\lambda_0 S^2+\lambda_1 r^2\tau^2 ,
	\end{equation}
	where $\lambda_0$ and $\lambda_1$ are the coefficients of the reduced quartic
	form $\mathcal Q_\mu$ in the proof of Lemma~\ref{lem:periodic-endpoint-coercivity}, and
	\[
	\begin{aligned}
	 m_0&=-6a^3\nu S/D,\quad
	 m_1=\frac{\ee^{\ii\vartheta}(r^2\cos\vartheta+\ii\tau^2\sin\vartheta)}{4\nu^2},
	 \quad m_2=\frac{\ii r\tau\ee^{2\ii\vartheta}}{4\nu^2},\\
	 q_\nu(b)&=12\nu^2(4\nu^2-1)(\operatorname{Re}b)^2+
	                 48\nu^4(\operatorname{Im}b)^2.
	\end{aligned}
	\]
	All three complementary forms are positive since $\nu>1/2$ and $D>0$;
	thus the displayed centers uniquely minimize this coefficient.
	
	\section*{Conflict of interest}
	The authors have no competing interests to declare that are relevant to the content of this article.
	
	\section*{Data availability}
	The data which supports the findings of this study is available within the article.

	\phantomsection
	\addcontentsline{toc}{section}{References}
	\raggedbottom
	\bibliographystyle{plain}
	\bibliography{references}
	
\end{document}